%% file: main.tex
\documentclass[10pt,a4paper,twocolumn]{article}
\usepackage[margin=20mm,columnsep=7mm]{geometry}
\usepackage[T1]{fontenc}
\usepackage{lmodern,microtype}
\usepackage{graphicx,amsmath,amsfonts,amssymb}
\usepackage{booktabs,makecell,multirow,array,colortbl,dcolumn,stfloats}
\usepackage{xspace,xstring,footmisc}
\usepackage[svgnames,dvipsnames]{xcolor}
\usepackage[hidelinks]{hyperref}
\allowdisplaybreaks

\usepackage[numbers,sort&compress]{natbib}

\newsavebox{\submissiontablebox}
\newcommand{\FitTable}[1]{%
  \sbox{\submissiontablebox}{#1}%
  \ifdim\wd\submissiontablebox>\linewidth
    \resizebox{\linewidth}{!}{\usebox{\submissiontablebox}}%
  \else\usebox{\submissiontablebox}\fi}

\usepackage{siunitx}
\usepackage{chngcntr}
\usepackage{xcolor}

\usepackage{tikz}
\usepackage{threeparttable}
\usetikzlibrary{patterns}
\usepackage{float}
\usepackage{placeins} 
\usepackage{xurl}
\usepackage{pgfplots} 
\pgfplotsset{compat=1.17}
\usepgfplotslibrary{groupplots}
\usepgfplotslibrary{statistics} 
\pgfplotsset{
  mybox/.style={
    boxplot/draw direction=y,
    boxplot/box extend=0.35,
    boxplot/every whisker/.append style={draw=black, very thin},
    boxplot/every median/.append style={draw=black, semithick},
    boxplot/every box/.append style={draw=black, very thin},
  },
  myboxfill/.style 2 args={
    mybox,
    boxplot/every box/.append style={fill=#1, fill opacity=#2},
  }
}

\newcommand{\mr}[1]{\mathrm{#1}}

\newcommand{\ucOne}{\textit{U-Channel-1}}
\newcommand{\ucTwo}{\textit{U-Channel-2}}
\newcommand{\ucThree}{\textit{U-Channel-3}}
\newcommand{\ucFour}{\textit{U-Channel-4}}

\definecolor{uvnet_orange}{RGB}{230,126,34}
\definecolor{dg_blue}{RGB}{0,70,180}
\definecolor{loopzero}{RGB}{95,141,211}   
\definecolor{loopone}{RGB}{255,204,0}     
\definecolor{looptwo}{RGB}{255,0,204}     
\definecolor{color_uc_one}{rgb}{0, 0.447, 0.698} 
\definecolor{color_uc_two}{rgb}{0.835, 0.369, 0} 
\definecolor{color_uc_three}{rgb}{0.8, 0.475, 0.655} 
\definecolor{color_uc_four}{rgb}{0, 0.620, 0.451} 

\DeclareRobustCommand\uvnetline{
  \tikz[baseline=-0.6ex]\draw[uvnet_orange, thick, dash dot] (0,0)--(0.54,0);
}
\DeclareRobustCommand\drawabilitygnnline{
  \tikz[baseline=-0.6ex]\draw[dg_blue, thick, dashed] (0,0)--(0.5,0);
}

\hypersetup{hypertexnames=false}

\title{Does Finer Supervision Help? Global, Face-Wise and Multi-Task Graph Learning for CAD-Based Drawability Prediction}
\author{Philipp Stocker$^{1,*}$, Tobias Lehrer$^2$, Fabian Duddeck$^2$, Marcus Wagner$^1$}
\date{Preprint}

\makeatletter
\newenvironment{inlinefigure}{\par\noindent\begin{minipage}{\linewidth}\def\@captype{figure}\centering}{\end{minipage}\par}
\makeatother

\begin{document}
\twocolumn[{\begin{@twocolumnfalse}
\maketitle
\begin{center}\small
$^1$Laboratory Finite-Element-Method, Faculty of Mechanical Engineering, OTH Regensburg,\\
Galgenbergstr. 30, 93053 Regensburg, Bavaria, Germany\\[0.4em]
$^2$Computational Solid Mechanics, TUM School of Engineering and Design, Technical University of Munich,\\
Arcisstr. 21, 80333 Munich, Bavaria, Germany\\[0.4em]
$^*$Corresponding author: \href{mailto:philipp.stocker@oth-regensburg.de}{philipp.stocker@oth-regensburg.de}\\[0.4em]
ORCID: Stocker: 0009-0001-2439-0571; Lehrer: 0000-0002-0192-9108;\\
Duddeck: 0000-0001-8077-5014; Wagner: 0000-0002-7740-1967
\end{center}
\begin{abstract}
Graph neural network (GNN) surrogates can be trained with a single graph-level target, node-level targets, or both. Whether finer supervision improves graph-level prediction is difficult to isolate, because the two target types usually come from different sources. We study this question for drawability prediction of sheet-metal components from boundary-representation computer-aided design (CAD) models, where repeated finite-element simulations are costly. We use 2,570 parametric geometries from four structurally distinct U-Channel part classes and drawability targets derived from low-fidelity inverse-forming simulations. Because the global target is an exact element-weighted aggregation of the face-wise targets, direct global, face-wise, global-from-face-wise, and joint multi-task supervision can be compared without changing the predicted quantity. We evaluate UV-Net alongside Drawability-GNN, a lightweight, task-adapted architecture combining face-adjacency graph embeddings with global geometric descriptors. In mixed-class cross-validation, Drawability-GNN achieves $R^2 = 0.871$ for direct global regression at the part level and $R^2 = 0.900$ for face-wise regression at the face level, evaluated on their respective prediction domains. Aggregating face-wise predictions does not improve part-level accuracy over direct global regression. The best observed multi-task weighting reduces the mixed-class global validation root mean squared error (RMSE) of Drawability-GNN by approximately $5\,\%$ relative to direct global single-task training. Leave-one-class-out evaluations reveal limited generalization to unseen CAD part classes. Thus, finer supervision helps part-level prediction only as an auxiliary objective, not as a replacement for direct global regression; face-wise regression remains valuable for CAD-aligned spatial feedback.
\end{abstract}
\vspace{1.5em}
\end{@twocolumnfalse}}]
\section{Introduction} \label{sec:introduction}

Deep drawing is a key manufacturing process for structural sheet metal components in the automotive industry \citep{birkert2013}. During product development, engineers must assess whether a candidate geometry can be formed without the occurrence of cracks or wrinkles. This assessment, commonly referred to as drawability, is especially critical in early design stages, when geometric decisions constrain subsequent tooling and process design. Later changes to the geometry can then require costly redesigns.

In industrial practice, drawability is typically evaluated using finite element (FE) simulations of the forming process \citep{banabic2000, wagner2026}. High-fidelity (HF) simulations provide detailed stress and strain predictions, but they require substantial computational resources and sufficiently specified material, tooling, contact, and process parameters. Low-fidelity (LF) inverse forming approaches reduce this cost considerably and are therefore useful during early-stage assessment. Nevertheless, even LF simulation workflows introduce non-negligible latency when a large number of geometry variants must be evaluated, for example during design-space exploration, optimization, or computer-aided design (CAD)-driven design iteration.

At the same time, shorter product development cycles increase the demand for rapid drawability feedback early in the design process. Conventional mesh-based simulation workflows require geometry discretization, solver execution, and often a back-transfer of results into the CAD environment for design modification \citep{ghouati2006}. This mesh–CAD separation introduces additional preprocessing effort and limits seamless integration into CAD-driven development pipelines. Isogeometric analysis can reduce the CAD–mesh mismatch, but is not yet widely adopted in industrial sheet metal forming workflows due to computational and implementation challenges \citep{hollweck2026}. Consequently, even advanced simulation methods struggle to provide the responsiveness required for large-scale geometry iteration.

These limitations motivate machine learning (ML) surrogates that enable fast, geometry-driven drawability prediction directly from the CAD model. Recent advances in geometric deep learning have demonstrated that graph-based representations of boundary-representation (B-Rep) CAD models effectively capture geometric and topological structure \citep{hou2023, xu2024c, wu2024}. In particular, face-adjacency graphs enriched with local surface encodings have shown promising results for drawability prediction within a single parametric CAD part class\footnote{Throughout this work, a part class denotes a family of geometry variants generated from a common underlying CAD construction.}~\citep{stocker2025}. Because such representations preserve CAD faces as graph entities, they provide a suitable basis for CAD-aligned local prediction.

Despite these advances, selecting the supervision granularity, i.e., the spatial level at which targets are defined, for a CAD-based drawability surrogate remains an unresolved design choice. In the present study, we distinguish between \textbf{global supervision}, which assigns a single drawability target to the complete part and is aligned with rapid screening or ranking, and \textbf{face-wise supervision}, which assigns targets to individual faces of the B-Rep CAD model and provides spatial feedback on editable CAD entities.

Element-wise supervision on the FE mesh is a related approach for spatially resolved forming prediction, but it is not part of this work. It operates on a different prediction domain and would require a mesh-based representation rather than the common CAD face-adjacency graph used here.

The choice between the two investigated supervision levels affects both the output available to the user and the learning objective used to train the surrogate. Face-wise supervision may justify its additional target construction by providing CAD-aligned spatial feedback. It may also improve part-level prediction, data efficiency, or generalization if learning local drawability patterns helps the model construct a more informative representation of the geometry. Conversely, global supervision may already capture the information required for accurate part-level assessment without requiring face-wise targets.

Face-adjacency graphs enable this comparison within a common geometric representation. CAD faces serve as nodes for face-wise prediction, while their learned embeddings can be aggregated through a graph-level readout for global prediction. The selected supervision objective may therefore influence whether the learned representation emphasizes part-level geometric descriptors or spatially structured face embeddings.

Because the simulation results are mapped to CAD faces of the final geometry, face-wise predictions should be interpreted as CAD-aligned summaries of final-state drawability risk. They do not necessarily identify the location where a defect originated or the geometric feature causally responsible for it. For example, a crack observed on a slant may be associated with restricted material flow through an adjacent draw radius.

Beyond its role as an output format, face-wise supervision can also be used as an additional training objective alongside direct global prediction. Multi-task learning combines global and face-wise objectives and provides a way to test whether the face-wise objective supplies information beyond direct global supervision. If spatial variation in final-state drawability measures is informative for part-level drawability, joint supervision may improve the shared representation and, in turn, global prediction. If not, direct global supervision remains the simpler formulation for part-level assessment.

Prior work has investigated global regression and locally resolved prediction largely as separate modeling problems. However, it remains insufficiently understood how supervision granularity affects CAD-based graph models when global and face-wise targets are derived from the same underlying drawability measure. In particular, it is unclear whether face-wise supervision reduces global prediction error, improves data efficiency, or enhances generalization to held-out parametric CAD part classes. 
Here, cross-class generalization refers to the ability of a model to retain prediction quality on part classes not observed during training, whereas data efficiency describes how this quality changes as the amount of available training data is varied.

The question extends beyond sheet metal forming. Whether node-level supervision improves graph-level prediction is a general design choice in graph representation learning, and multi-task learning is often motivated by the assumption that auxiliary, more fine-grained targets yield better shared representations. In most published settings, however, node-level and graph-level labels describe different quantities or originate from different annotation processes, so that an observed benefit or penalty cannot be attributed to the supervision granularity alone. Simulation-derived drawability labels offer an unusual opportunity to remove this confound: both target levels can be computed from the same element-wise quantity, and the graph-level target is an exact aggregation of the node-level targets.

This observation leads to the central research question (RQ) of this work:

\begin{quote}
\emph{How does the granularity of supervision affect CAD-based drawability prediction from face-adjacency graph representations?}
\end{quote}

We address this central question through the following sub-research questions:
\begin{enumerate}
    \item[\textbf{RQ1}] \emph{How does global prediction obtained from face-wise supervision and aggregation compare with direct global supervision?}
    \item[\textbf{RQ2}] \emph{Can face-wise supervision improve direct global prediction when used as an additional training objective in a multi-task formulation?}
    \item[\textbf{RQ3}] \emph{How does supervision granularity affect generalization to structurally distinct CAD part classes not observed during training?}
\end{enumerate}
Resolving these questions is important for the design of CAD-based drawability surrogates. If face-wise supervision improves part-level accuracy, data efficiency, or generalization, its more detailed target construction is justified in addition to yielding spatial feedback. If it does not, direct global supervision provides a simpler formulation for rapid part-level drawability assessment.

To isolate this design choice, we compare supervision formulations using a common face-adjacency graph representation and global and face-wise targets derived from the same underlying drawability measure. The global target is defined as an element-weighted aggregation of the face-wise targets, allowing the effect of supervision granularity to be assessed without changing the physical quantity being predicted.

This work makes the following contributions:

\begin{itemize}
    \item We formulate a controlled experimental setting for supervision granularity in graph learning, in which graph-level targets are exact aggregations of node-level targets. For CAD-based drawability prediction, we construct hierarchically linked global and face-wise targets from an inverse-forming-based measure, so that supervision granularity can be varied without changing the predicted quantity.

    \item Within this setting, we provide a like-for-like comparison of direct global, face-wise, global-from-face-wise, and joint multi-task supervision on a common face-adjacency graph representation, for two architectures. Compared with our earlier work on face-wise drawability classification within a single part class~\citep{stocker2025}, the present study addresses regression across four structurally distinct part classes and analyzes how the supervision level interacts with the global objective.

    \item We introduce Drawability-GNN, a lightweight task-adapted graph neural network (GNN) architecture that combines face-adjacency graph embeddings with global geometric descriptors and supports graph-level, face-level, and multi-task regression.

    \item We show empirically that finer supervision does not improve graph-level accuracy when used as a replacement for the global objective, since aggregated face-wise predictions do not outperform direct global regression, but can reduce global validation error when used as a weighted auxiliary objective. We further quantify its effect on data efficiency and leave-one-class-out generalization and derive guidance for selecting a surrogate formulation according to the intended design task.
\end{itemize}

The remainder of this paper is organized as follows. Section~\ref{sec:related_work} reviews related work. Section~\ref{sec:ucsm_dataset} describes the U-Channel sheet metal (UCSM) dataset used for the experiments. Section~\ref{sec:drawability_assessment} defines the drawability assessment methodology and target measures. Section~\ref{sec:geometry_representation} presents the CAD-based geometry representations. Section~\ref{sec:ml_models} introduces the regression formulations and ML models. Section~\ref{sec:results} reports the experimental results, and Section~\ref{sec:conclusion} concludes the paper with a summary and directions for future research.

\section{Related Work} \label{sec:related_work}
\subsection{ML-based Drawability Prediction} \label{subsec:ml_drawability}
ML-based surrogate models are increasingly applied to sheet metal forming to approximate forming responses such as thinning, strain, stress, deformation, and defect occurrence. Depending on the chosen representation and target definition, these models provide either global part-level predictions or spatially resolved estimates of local forming behavior. This distinction is central for drawability prediction, where both rapid part-level assessment and localization of critical regions may be relevant.

Early approaches rely primarily on low-dimensional feature representations derived from FE simulations, process parameters, or compact geometry descriptors. \citet{dib2020} employ single and ensemble classifiers to predict defect occurrence under parameter variability using scalar descriptors of material and process characteristics. \citet{lehrer2023a} combine LF and HF simulations in a classification--regression pipeline for drawability assessment. In a related study, \citet{lehrer2023} compare low- and high-dimensional geometry representations and show that compact scalar models can outperform more expressive representations in limited-data regimes. While computationally efficient and data-efficient, such models are primarily suited to global part-level assessment and do not directly provide CAD-aligned localization of forming-critical regions.

In contrast, locally resolved surrogate models based on image or grid representations have been proposed. \citet{attar2021a} and \citet{attar2021} demonstrate convolutional neural network (CNN)-based prediction of deformation and thinning fields for hot forming, while \citet{zhu2023} apply CNNs for springback prediction in cold stamping. \citet{zhou2025a} integrate image-based surrogate modeling into blank shape optimization pipelines. These approaches naturally support spatial supervision and full-field prediction. However, they require discretization of the underlying geometry and typically assume a fixed input or output resolution. As a result, their predictions are not directly aligned with editable CAD entities, which may limit their integration into CAD-based design workflows and their flexibility across different shape classes and scales.

To better represent non-uniform geometric domains, recent research increasingly adopts GNNs. \citet{lehrer2026} investigate global data-driven drawability assessment under sparse-data conditions. \citet{gassler2025} propose a GNN-based method for generating stamped bipolar plate geometries from tooling surfaces. \citet{zhao2025} introduce a GNN for deformation prediction in hot stamping of battery box geometries. \citet{zhou2025} propose a hierarchical graph-based surrogate model incorporating multi-level convolution and edge-weighting mechanisms. Compared to grid-based approaches, graph-based models preserve irregular connectivity, support permutation-equivariant local feature learning, and can produce permutation-invariant graph-level predictions through suitable readout operations.

Most graph-based forming surrogates, however, operate on mesh elements or generic graph nodes and do not explicitly align predictions with editable CAD entities. Addressing this limitation, \citet{stocker2025} introduce face-wise supervision on face-adjacency graphs, enabling spatially structured drawability prediction directly aligned with the underlying CAD representation. However, that work focuses on face-wise prediction itself and does not compare face-wise, global, global-from-face-wise, and multi-task supervision strategies.

Beyond direct prediction, forming surrogates have also been integrated into optimization and closed-loop design frameworks for geometry adaptation, tool compensation, and automated process design \citep{attar2022, attar2024, hohmann2025}.
Overall, existing ML-based forming surrogates have substantially advanced rapid drawability and forming-response prediction, but they typically adopt a fixed supervision scale, such as a global part-level target, a mesh-level field, or a local nodal/element-wise target. Consequently, they do not establish whether face-wise supervision provides benefits beyond direct global supervision when the input representation and underlying drawability quantity are held constant. In particular, it remains unclear how direct global, face-wise, global-from-face-wise, and joint multi-task supervision compare when applied to the same CAD-based graph representation and to hierarchically linked targets derived from the same drawability measure.

Element-wise mesh-level surrogates are therefore considered as an important reference level of supervision, but they are not included as an experimental baseline in this study. Such models require a different computational graph, a different prediction domain, and an additional mapping between FE mesh entities and editable CAD faces. The present work instead isolates the effect of supervision granularity within a fixed face-adjacency graph representation, where global, face-wise, global-from-face-wise, and multi-task formulations can be compared under a common input representation and target definition.

\subsection{Supervision Granularity in Geometric Learning} 
\label{subsec:related_supervision}

Supervision granularity refers to the spatial level at which target labels are defined. In geometric learning, this typically corresponds to global labels for complete objects or graphs and local labels for individual points, mesh elements, edges, nodes, or CAD faces. The chosen granularity determines both the prediction head and the inductive bias imposed on the learned representation during training. Global tasks require aggregation or readout operations, whereas local tasks preserve spatially resolved embeddings and evaluate them before global pooling.

This distinction is common across geometric learning architectures. PointNet \citep{qi2017} combines permutation-invariant pooling for object-level classification with point-wise features for segmentation, while PointNet++ \citep{qi2017a} introduces hierarchical neighborhood aggregation for multi-scale feature learning. MeshCNN \citep{hanocka2019} follows an analogous principle on mesh edges, supporting both shape classification through global aggregation and edge-level segmentation through spatially resolved predictions. These architectures demonstrate that local and global outputs can be derived from shared geometric encoders, but they do not by themselves determine whether local supervision improves global prediction.

Graph-based models provide a natural formulation of this distinction. Message Passing Neural Networks (MPNNs) \citep{gilmer2017} update local node states through neighborhood aggregation and use permutation-invariant readout functions for graph-level outputs. Attention-based variants, including Graph Attention Networks \citep{velickovic2018, brody2022} and graph transformers \citep{dwivedi2021}, replace or augment standard neighborhood aggregation with learned attention weights between neighboring or globally related entities. In all cases, the target granularity determines whether the learned representation is evaluated locally, for example at nodes, edges, or faces, or after global aggregation.

In CAD-based geometric learning, this distinction maps naturally to B-Rep models. Face-adjacency graph architectures construct embeddings for CAD faces and can use them either for face-level tasks or for global shape-level predictions. UV-Net \citep{jayaraman2021}, for example, learns from UV-parameterized CAD faces and edges and supports both face-wise segmentation and global classification. Related B-Rep graph methods such as BRepNet \citep{lambourne2021} and BRepGAT \citep{lee2023} focus on face-level prediction tasks including machining feature recognition and semantic segmentation. These methods establish CAD face graphs as a suitable representation for local and global geometric learning, but their typical tasks differ from drawability regression, where local and global targets are physically linked through aggregation of forming indicators.

These works show that both local and global supervision are established in geometric and CAD-based learning. However, they usually treat local and global tasks as separate objectives or evaluate them in different application contexts. For CAD-based drawability prediction, it therefore remains unclear whether explicit face-level supervision improves global prediction accuracy when aggregated to the part level, acts as a useful auxiliary signal in multi-task learning, enhances generalization across part classes, or primarily provides CAD-aligned spatial interpretability. This motivates the controlled comparison of supervision strategies conducted in this work.

\section{UCSM Dataset} \label{sec:ucsm_dataset}
A systematic analysis of supervision granularity for CAD-based drawability prediction requires a dataset that supports both controlled intra-class variation and evaluation across structurally distinct part classes. In particular, the dataset must provide consistent CAD representations, simulation-derived drawability labels, and sufficient parametric variability to compare global, face-wise, and multi-task supervision strategies.

Following the categorization introduced by \citet{lehrer2025b}, a part class is defined by a fixed underlying CAD modeling structure, including surface definitions, topology-generating operations, and Boolean operations. Geometric variants within a class are obtained by varying a predefined set of independent parameters. Thus, intra-class variation reflects continuous parameter changes within a shared modeling structure, whereas inter-class variation reflects differences in the underlying CAD construction.

In the context of sheet metal forming, particularly deep drawing, several benchmark geometries of varying complexity have been introduced in the literature. Common academic examples include rectangular \citep{heinzelmann2025, dib2020} and circular cups \citep{guo2025}, the Cross-Die \citep{lehrer2023a, lingbeek2008, sotirov2010, goedel2011}, and the S-Rail \citep{lee1996}. While useful for method development, these simplified geometries lack the structural diversity of real-world components. The B-pillar \citep{zhou2025}, while industrially relevant, represents only a single part class and therefore provides limited geometric class variability. The CarHoods10k dataset \citep{ramnath2019, ramnath2020, wollstadt2022} offers a broader range of part classes.
However, its mesh-based representation limits integration into end-to-end CAD-based workflows. In addition, the interior hood geometries are not representative of typical structural components.

The experiments in this work use the parametric CAD component of the UCSM dataset \citep{lehrer2025b}, a benchmark dataset for structural sheet metal components inspired by publicly available FE crash models from the National Highway Traffic Safety Administration \citep{nationalhighwaytrafficsafetyadministrationnhtsa2016}. UCSM is particularly suitable for this study because it combines realistic structural sheet metal cases with a parametric CAD subset that enables controlled sampling. The complete UCSM dataset consists of two main components:
\begin{itemize}
    \item a set of 90 real-world mesh parts,
    \item a set of four parametric CAD models representing distinct U-shaped part classes.
\end{itemize}

Only the latter is used in the present experiments. It enables controlled generation of U-shaped sheet metal geometries within prescribed parameter ranges.
It consists of four parametric U-Channel part classes, denoted \ucOne, \ucTwo, \ucThree, and \ucFour. These classes comprise 17, 20, 16, and 16 independent parameters, respectively, including geometric quantities such as lengths, widths, drawing depths, and angles.
Class-specific Boolean operations further influence both geometry and topology.
Parameter ranges follow the recommendations of the original UCSM dataset description \citep{lehrer2025b}.

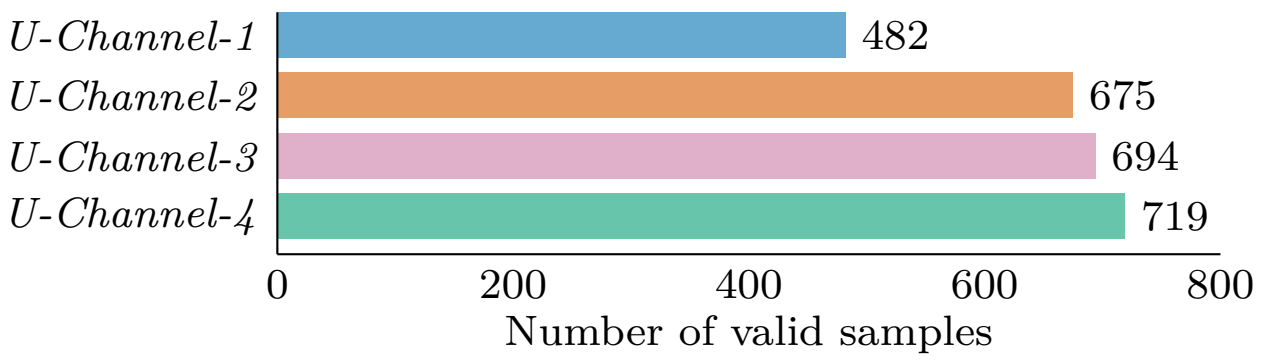
\begin{figure}[htbp]
    \centering
    \footnotesize
    \begin{tikzpicture}[x={(.0078,0)}]
    \foreach  \l/\x/\c[count=\y] in {\ucFour/719/color_uc_four!60, 
    \ucThree/694/color_uc_three!60, 
    \ucTwo/675/color_uc_two!60, 
    \ucOne/482/color_uc_one!60}
    {\node[left] at (0,0.4*\y-0.15) {\l};
    \fill[\c] (0,0.4*\y-.3) rectangle (\x,0.4*\y);
    \node[right] at (\x, 0.4*\y-0.15) {\x};}
    \draw (0,0) -- (800,0);
    \foreach \x in {0,200,400,600,800}
    \node[below] at (\x,0) {\x};
    \draw (0,0) -- (0,4.0*0.4);
    \node[below=0.3cm] at (400,0) {Number of valid samples};
    \end{tikzpicture}
    \caption{Distribution of valid samples across the four U-Channel part classes in the UCSM dataset obtained via oLHS. Variations in sample counts result from class-specific parameter dependencies and subsequent geometry and simulation validation.
    }
    \label{fig:num_parts_per_class}
\end{figure}

To ensure an effective and well-distributed exploration of the design space, we employ optimized Latin Hypercube Sampling (oLHS) \citep{mckay1979, morris1995} for each part class separately. This strategy provides efficient, non-redundant, and space-filling coverage.
For each class, 750 candidate geometries are initially generated. Some candidates are removed because they fail meshing, simulation, or label-validation criteria. After geometry and label validation (see Section~\ref{subsec:drawability_measure}), the final parametric dataset used here comprises 2,570 valid samples.
Due to class-specific parameter dependencies and validation failures, the dataset exhibits a moderate class imbalance, with fewer valid samples for \ucOne~than for the other classes, as illustrated in Fig.~\ref{fig:num_parts_per_class}.

The final dataset represents a moderately sparse sampling regime. The available samples provide sufficient coverage for controlled comparisons under space-filling parametric sampling, but not dense coverage of the continuous design spaces, whose size grows rapidly with the number of independent parameters.
For context, \citet{stocker2025} used 800 training samples from a single \ucOne~class for face-wise drawability classification. The present study instead considers regression across four U-Channel part classes and is therefore broader in inter-class variability but less densely sampled within each class.

\begin{figure}[htbp]
    \centering
    \def\svgwidth{\columnwidth}
    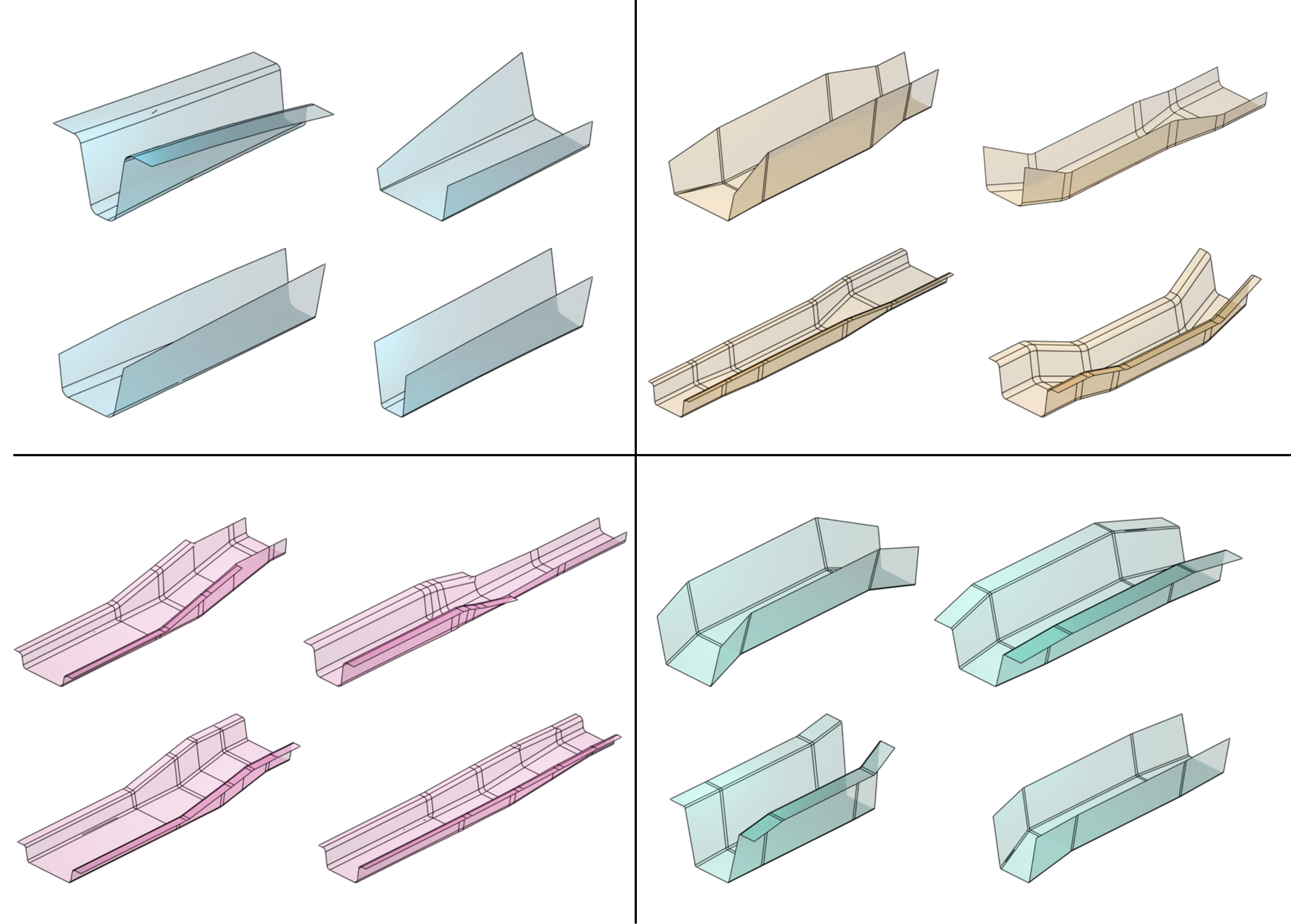
    \caption{
        Representative geometries sampled from the four parametric U-Channel models, illustrating geometric variation within and across part classes.}
    \label{fig:image_grid_cad_samples}
\end{figure}

Figure~\ref{fig:image_grid_cad_samples} shows representative geometries generated from the four parametric U-Channel models. 
The examples illustrate both intra-class and inter-class geometric variation. Within each part class, parameter changes lead to different geometric variants, while across classes, the underlying CAD construction introduces distinct structural characteristics.
Moreover, because each U-Channel model defines a unique set of possible parameter modifications, the degree of geometric variability differs from one class to another.

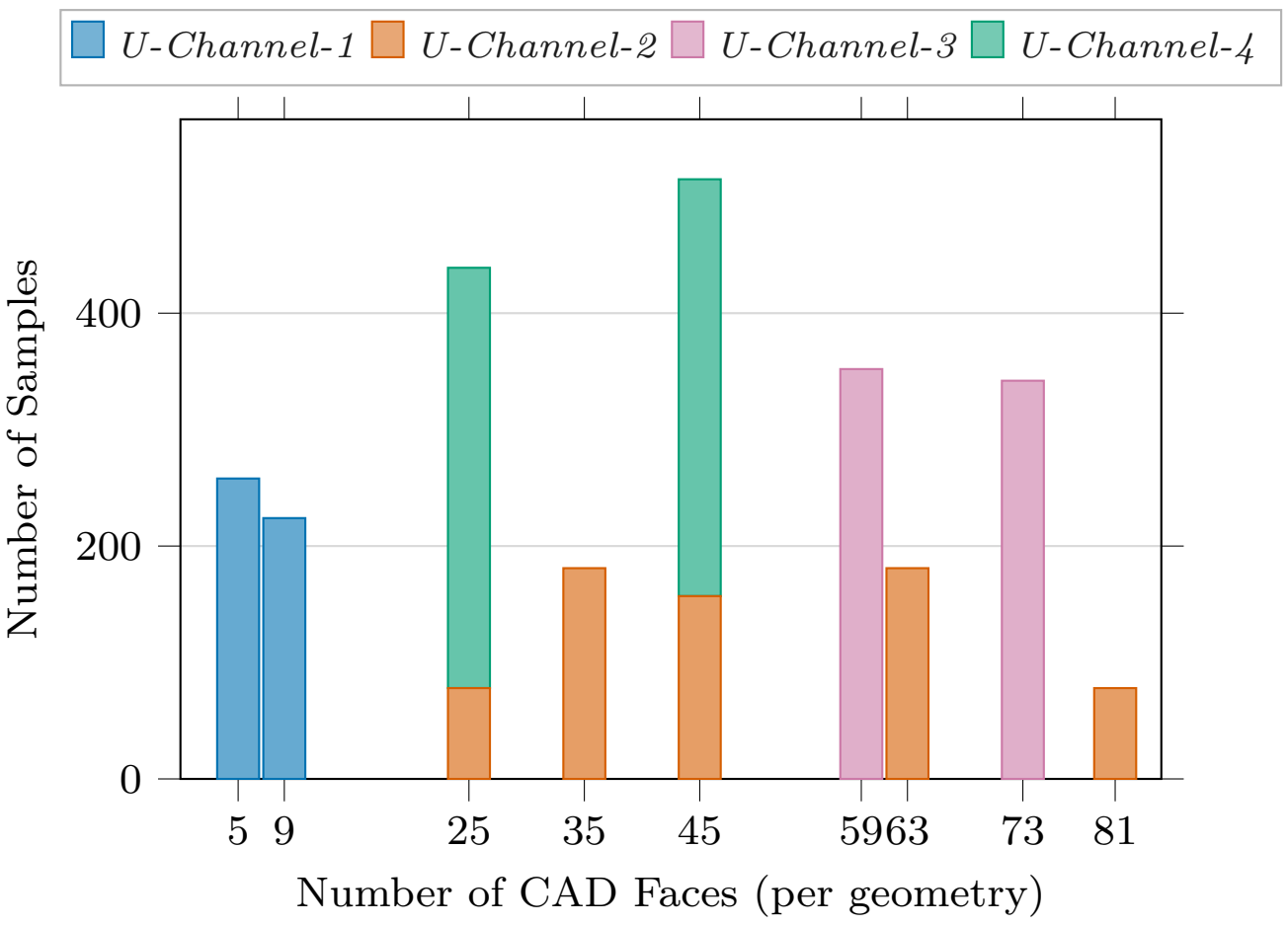
\begin{figure}[htbp]
\centering
\footnotesize
\begin{tikzpicture}
\begin{axis}[
    width=\columnwidth,
    height=6cm,
    ybar stacked,
    bar width=8pt,
    xmin=0, xmax=85,
    xtick={5,9,25,35,45,59,63,73,81},
    xlabel={Number of CAD Faces (per geometry)},
    ylabel={Number of Samples},
    ymin=0,
    ymajorgrids=true,
    grid style={black!15},
    tick align=outside,
    tick style={black},
    axis line style={black},
    legend style={
        at={(0.5,1.05)},
        anchor=south,
        legend columns=4,
        font=\scriptsize,
        draw=black!30,
        fill=white,
        fill opacity=0.9,
        inner sep=2pt,
    },
]

\addplot[draw=color_uc_one, fill=color_uc_one!60] coordinates {
  (5,258) (9,224) (25,0) (35,0) (45,0) (59,0) (63,0) (73,0) (81,0)
};

\addplot[draw=color_uc_two, fill=color_uc_two!60] coordinates {
  (5,0) (9,0) (25,78) (35,181) (45,157) (59,0) (63,181) (73,0) (81,78)
};

\addplot[draw=color_uc_three, fill=color_uc_three!60] coordinates {
  (5,0) (9,0) (25,0) (35,0) (45,0) (59,352) (63,0) (73,342) (81,0)
};

\addplot[draw=color_uc_four, fill=color_uc_four!60] coordinates {
  (5,0) (9,0) (25,361) (35,0) (45,358) (59,0) (63,0) (73,0) (81,0)
};

\legend{\ucOne,\ucTwo,\ucThree,\ucFour}

\end{axis}
\end{tikzpicture}
\caption{Class-specific distribution of CAD face counts across the four UCSM part classes. Bars are stacked by part class at shared face counts. Each class exhibits a characteristic discrete set of face configurations, determined by its underlying parameterization and Boolean operations.
(For interpretation of the references to color in this figure, the reader is referred to the web version of this article.)}
\label{fig:face_count_distribution}
\end{figure}

Although the generated geometries vary continuously through their parameters, the underlying CAD topology varies more discretely. Each U-Channel part class allows only a limited set of face-count configurations determined by its surface definitions and Boolean operations. Figure~\ref{fig:face_count_distribution} shows the observed face-count distributions for the generated dataset. These discrete topology configurations do not encode the continuous geometric variation induced by the model parameters. The learning models are therefore additionally provided with geometric information such as surface shape, curvature, proportions, and local face geometry.

\section{Drawability Assessment}
\label{sec:drawability_assessment}

\subsection{Deep Drawing}
\label{subsec:deep_drawing}

Metal forming comprises a family of manufacturing processes in which materials are plastically deformed between tools to achieve a desired three-dimensional geometry without adding or removing material \citep{din85802022}.
Within this family, sheet metal forming represents a distinct class defined by the use of flat sheet metals whose thickness is small compared to their in-plane dimensions \citep{DIN85842003}.
As a result, the corresponding stress state is predominantly planar, since through-thickness stresses are typically negligible compared with those acting within the sheet plane.

\begin{figure}[htbp]
    \centering
    \def\svgwidth{0.75\columnwidth}
    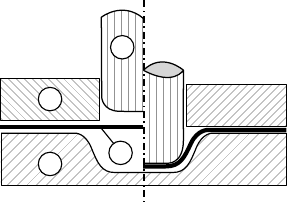
    \caption{Schematic representation of a single-stage deep drawing setup with punch (1), die (2), blankholder (3), and blank (4). During forming, the punch drives the blank into the die cavity while the blankholder regulates material flow.}
    \label{fig:principle_deep_drawing}
\end{figure}

Among the various sheet forming operations, deep drawing is one of the most widely employed processes in the automotive industry. The fundamental principle of deep drawing is illustrated schematically in Fig.~\ref{fig:principle_deep_drawing}.

In the deep drawing process, a flat or pre-formed blank is first positioned between the die and the blankholder. The blankholder applies a controlled force to restrain the blank, while the punch descends and pushes the sheet into the die cavity. This induces a complex state of plastic deformation, transforming the initially flat sheet into a three-dimensional geometry. The flow of material into the cavity is influenced by multiple interacting parameters, including blankholder force, punch velocity, lubrication conditions, drawbead designs, and tribological effects at the tool–sheet interfaces \citep{birkert2013}.

Depending on geometric complexity and parameters such as drawing depth, the forming operation may be carried out in a single stage or through a sequence of progressive drawing steps. Throughout the process, the material experiences significant strain hardening, which alters its local mechanical properties and thickness distribution. If the process parameters, tooling design, or material characteristics are not properly balanced, typical forming defects such as wrinkling, tearing, or earing may occur, ultimately rendering the part non-drawable.
The feasibility of a deep drawing operation is therefore governed by the interaction between geometry, material behavior, and process parameters, which collectively determine the onset of forming-related failure modes.

\subsection{Inverse Forming Analysis}
\label{subsec:inverse_analysis}
FE-based drawability assessment can be performed at different levels of fidelity. In this work, we distinguish between HF forming simulations and LF inverse forming simulations.

HF simulations are typically performed using explicit FE solvers with accurately defined boundary conditions, material models, contact formulations, and process parameters. Such simulations can provide detailed predictions of stress, strain, and thickness distributions and are therefore commonly used for process validation and detailed drawability assessment.

However, achieving the highest levels of simulation fidelity can incur substantial computational cost. For instance, \citet{fleischer2022} report that an HF simulation of a car side panel may require approximately 7--24 hours of wall-clock time on around 300 CPU cores, whereas lower-fidelity configurations can be considerably cheaper.

\begin{figure}[htbp]
\centering
\def\svgwidth{\columnwidth}
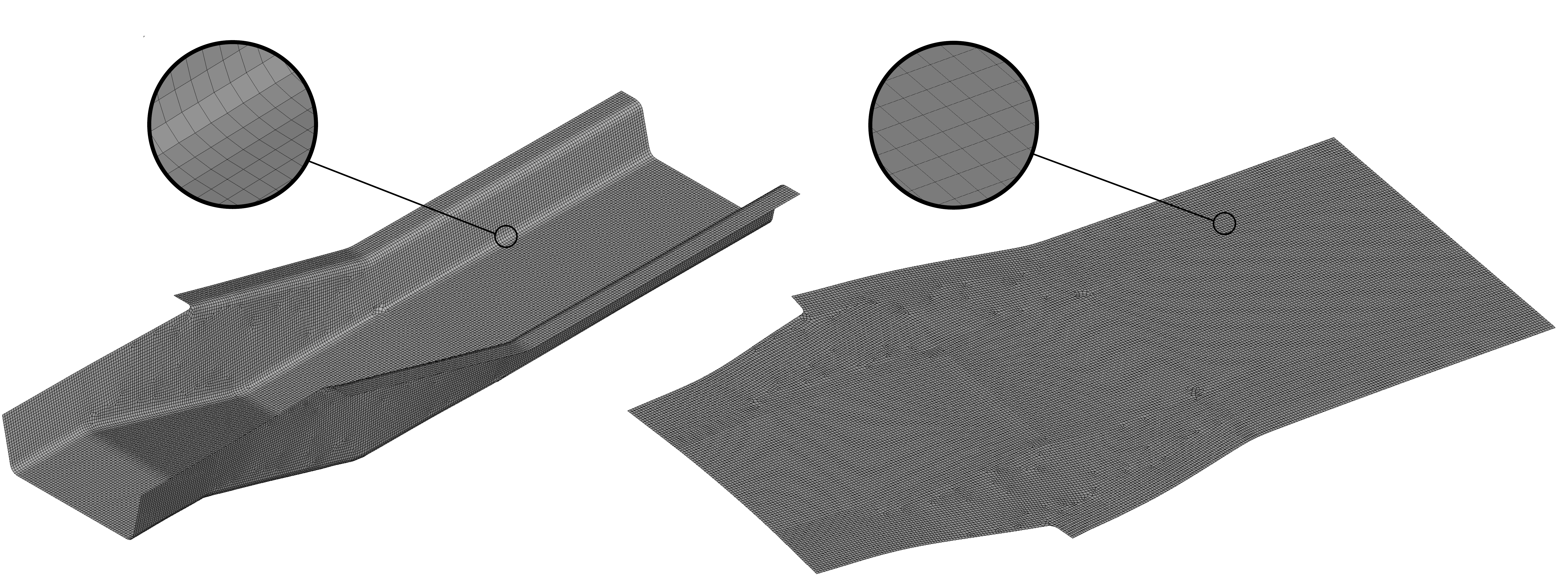
\caption{Comparison of the final formed geometry (left) and the corresponding initial blank (right).}
\label{fig:formed_blank_side_by_side}
\end{figure}

In contrast, LF inverse forming simulations compute a static force equilibrium between internal and external forces. Strain distributions are estimated based on the final part geometry (see Fig.~\ref{fig:formed_blank_side_by_side}, left) and the initial blank shape (see Fig.~\ref{fig:formed_blank_side_by_side}, right). They do not explicitly model contact or the forming path. Consequently, effects that depend strongly on process history, contact conditions, drawbeads, or local bending/unbending cycles cannot be fully resolved. Tooling effects are therefore only approximated. As a result, LF simulations are less accurate for final drawability assessment but highly valuable during early-stage design iterations due to their significantly reduced computational cost. Accordingly, LF inverse forming is widely used for qualitative and comparative drawability assessment in early-stage design, rather than for final process validation.

In this work, LF inverse forming analysis is adopted due to the limited availability of tooling and process information during the early design phase of the U-Channel models, reflecting realistic information availability in early-stage structural design. In addition, its substantially shorter simulation time enables the generation of the large number of labels required for this study.
Inverse forming results are therefore used as a consistent proxy for drawability rather than as experimentally validated ground truth. While less accurate than calibrated HF process simulations, inverse forming provides reproducible and computationally feasible labels for the controlled comparison of supervision strategies conducted in this work.

All simulations use the 3-parameter Barlat material model \citep{barlat1989} to represent the elasto-plastic behavior. The material used is \textit{CR1}, a standard deep-drawing steel \citep{VDA2391002024}, with a sheet thickness of $t=1.0~\mr{mm}$. Material properties are kept constant across all simulations so that the learning task isolates geometry-induced variation in the drawability labels. The workflow itself is not restricted to a single material and can be extended to simulations with different material models or parameters \citep{lehrer2023a}.

Quad-dominant, equidistant shell meshes are generated using the ANSA preprocessing software \citep{ansa2025} with an element size of $e=3~\mr{mm}$ to balance simulation accuracy and computational efficiency. FE simulations are then performed in LS-DYNA \citep{lsdyna2025}.  
An overview of the most relevant simulation settings is provided in Appendix~\ref{app:simulation_settings}.

\subsection{Drawability Measure}
\label{subsec:drawability_measure}
To compare global and face-wise supervision strategies, the simulation results must be converted into target quantities that are defined consistently at both aggregation levels.
The inverse forming simulation provides deformation and strain information, which must be post-processed into scalar target values suitable for supervised learning.

\begin{figure}[htbp]
    \begin{center}
    \footnotesize
    \includegraphics[width=\columnwidth]{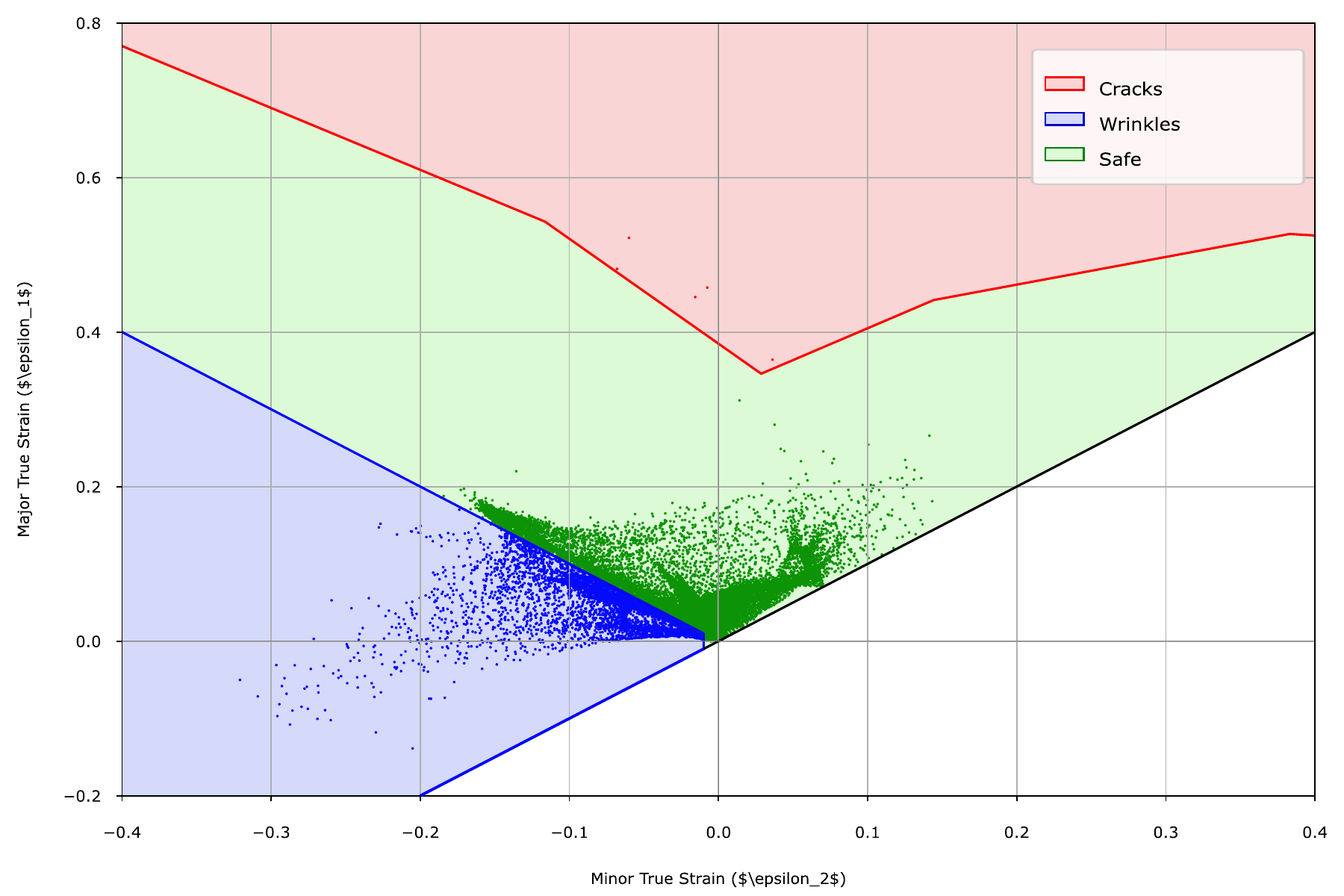}
    \end{center}
    \caption{Schematic forming limit diagram (FLD) illustrating drawable regions and regions associated with cracking and wrinkling. Each point corresponds to an element of the FE mesh.}
    \label{fig:fld_example}
\end{figure}

Several approaches exist to assess drawability, typically based on local thickness changes or strain states after forming.  
A standard method is the Forming Limit Diagram (FLD)~\citep{keeler1961}, which evaluates drawability using the major $\epsilon_1$ and minor $\epsilon_2$ true strains of shell elements~\citep{doege1991}.  
It categorizes each element into regions associated with different failure modes, delimited by the Forming Limit Curve (FLC) for cracks and the Wrinkling Limit Curve (WLC) for wrinkles.
A representative FLD considering only cracks and wrinkles as failure modes is shown in Fig.~\ref{fig:fld_example}.

The classical FLD interpretation is strictly valid for proportional strain paths, for which the ratio $\epsilon_1/\epsilon_2$ remains approximately constant throughout forming.
Since real forming operations rarely exhibit such linear paths, evaluations based on the FLD are approximate.
Furthermore, the FLD assumes a pure membrane state. Bending effects can therefore introduce additional deviations.
More advanced damage-based models exist, but typically require extensive material characterization and are therefore impractical for large-scale early-stage dataset generation.

In this work, we adopt an FLD-based drawability measure due to its relevance for the key failure modes in structural parts, and its proven effectiveness in both ML applications~\citep{lehrer2023a, lehrer2023, lehrer2026} and optimization~\citep{kaps2023}.  
Regardless of the choice of drawability measure, the proposed deep learning approach (see Section~\ref{sec:ml_models}) remains applicable.

Within the FLD framework, multiple drawability metrics have been proposed.
An early distance-based objective function was introduced by \citet{naceur2004}, which penalizes elements whose strain states exceed a safety margin to the forming limit curve.
Building on this concept, \citet{sun2011} introduced an element-wise summation of vertical distances to the FLC.
This formulation was later refined by \citet{lehrer2023a} to incorporate minimum distances, area weighting, and weighting of cracks and wrinkles.
\citet{merten2021} further extended the distance computation by introducing a strain-path-dependent distance metric. \citet{jakumeit2005} proposed a count-based measure that sums and weights elements in infeasible regions normalized by the total number of elements.
For this work, we adopt a normalized count-based drawability measure because it yields bounded target values and admits a consistent definition at both face and part levels.

For face-wise evaluation, each element is first mapped to its corresponding CAD face.
The drawability measure $f_\mr{c,f}$ for each face is then computed based only on the associated elements
\begin{equation}\label{eq:facewise_measure}
    f_\mr{c,f} =
    \frac
        {N_{\mr{c},F} + w_\mr{w} \cdot N_{\mr{w},F}}
        {N_{\mr{E},F}}
\end{equation}
where $N_{\mr{c},F}$ and $N_{\mr{w},F}$ denote the number of cracked and wrinkled elements associated with CAD face~$F$, and $N_{\mr{E},F}$ is the total number of finite elements associated with that face.
The parameter $w_\mr{w}$ is a wrinkle weight that reduces the influence of wrinkles relative to cracks.
Following \citet{lehrer2023a} and \citet{sun2011}, we set $w_\mr{w} = 0.1$.
For details on the mechanical and numerical motivation of the weights and drawability thresholds, we refer to \citet{lehrer2023a}.
A weighting by element area is omitted because the geometries are meshed with a fixed nominal element size.
Samples containing CAD faces without associated finite elements are excluded during validation.

To ensure consistency between global and face-wise quantities, the global drawability measure is defined as the aggregation of all face-wise measures
\begin{equation}\label{eq:global_from_facewise}
    f_\mr{c,g} =
    \frac
        {N_\mr{c} + w_\mr{w} \cdot N_\mr{w}}
        {N_\mr{E}}
    =
    \frac{1}{N_\mr{E}} \sum_{F} \left( N_{\mr{E},F} \, f_\mr{c,f} \right)
\end{equation}
where $N_\mr{E}$ denotes the total number of finite elements in the geometry.
In the present study, the models are trained to predict the continuous measure rather than a thresholded binary label.

This definition makes the global target an element-weighted aggregation of the face-wise targets. Consequently, the global and face-wise labels describe the same underlying forming-risk quantity at different aggregation levels. This consistency is essential for the supervision-granularity comparison in Section~\ref{sec:ml_models}, because the multi-task formulation combines two aggregation levels of the same underlying drawability measure rather than two unrelated prediction tasks.

Because the count-based drawability measure is bounded below by zero and most faces and parts contain few critical finite elements, the resulting target distribution is strongly right-skewed, with a concentration of values near zero and a comparatively long upper tail. To reduce the influence of this upper tail during training, the drawability labels were transformed as
\begin{equation}\label{eq:label_transform}
\tilde{y}_i = \frac{\log\!\left(1 + 100\,y_i\right) - \mu}{\sigma},
\end{equation}
where $y_i$ denotes the raw label for sample $i$, and $\mu$ and $\sigma$
are the empirical mean and standard deviation of $\log(1 + 100y)$ computed over the training set of each split.
The fixed factor 100 rescales the small raw drawability values to a numerically meaningful range before the logarithmic transformation.
The transformation is applied separately to global and face-wise targets, with $\mu$ and $\sigma$ estimated independently from the corresponding global or face-wise training targets of each split.

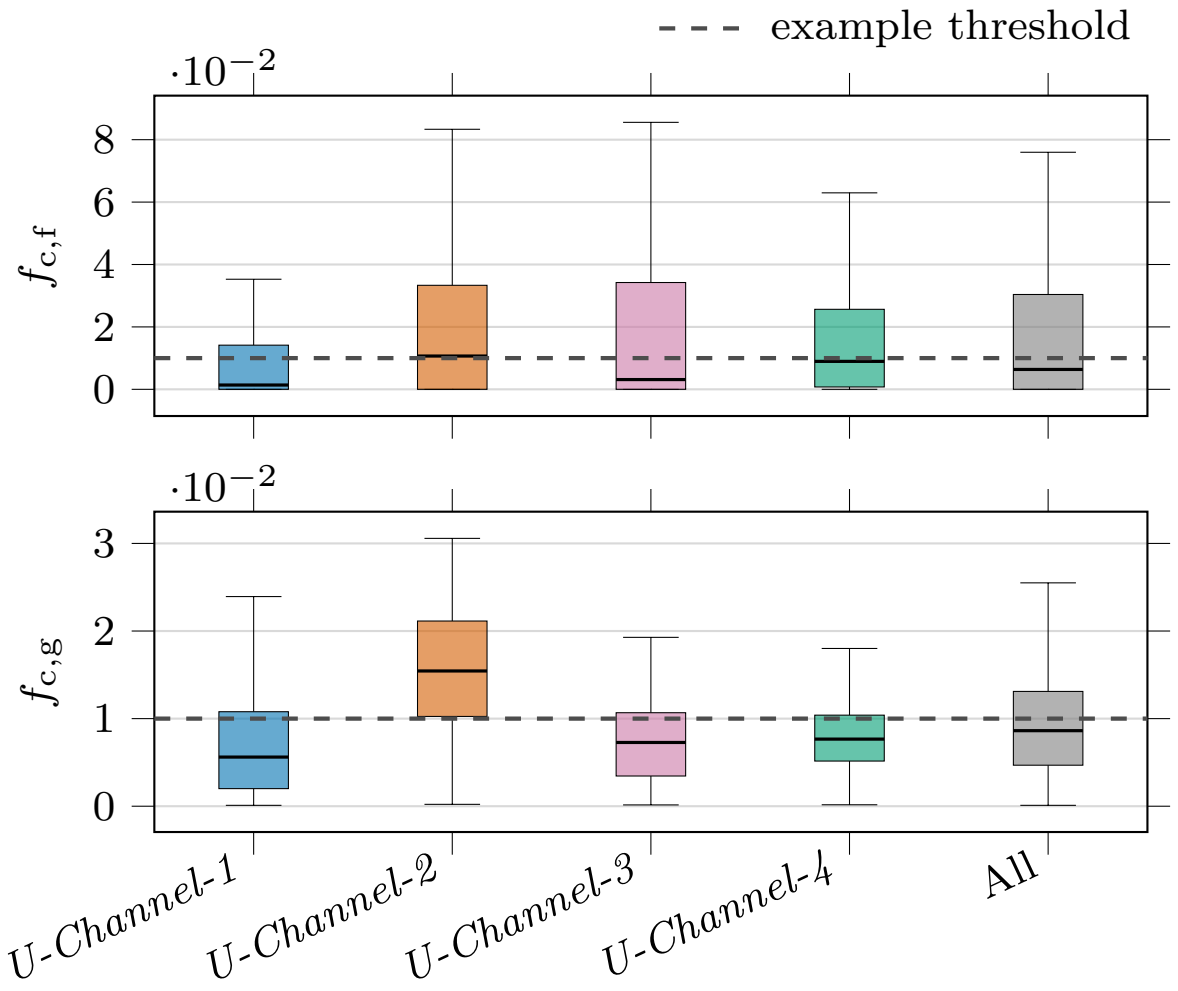
\begin{figure}[htbp]
\centering
\footnotesize

\begin{tikzpicture}

\begin{groupplot}[
    group style={
        group size=1 by 2,
        vertical sep=18pt
    },
    width=\columnwidth,
    height=3.7cm,
    xmin=0.5,
    xmax=5.5,
    ymajorgrids,
    grid style={black!15},
    tick align=outside,
    tick style={black},
    axis line style={black},
]

\nextgroupplot[
    ylabel={$f_{\mathrm{c,f}}$},
    xtick={1,2,3,4,5},
    xticklabels=\empty,
]

\addplot[
    myboxfill={color_uc_one}{0.60},
    boxplot prepared={
        lower whisker=0.0,
        lower quartile=0.0,
        median=0.001377,
        upper quartile=0.014151,
        upper whisker=0.035277
    },
] coordinates {};

\addplot[
    myboxfill={color_uc_two}{0.60},
    boxplot prepared={
        lower whisker=0.0,
        lower quartile=0.0,
        median=0.010667,
        upper quartile=0.033333,
        upper whisker=0.083333
    },
] coordinates {};

\addplot[
    myboxfill={color_uc_three}{0.60},
    boxplot prepared={
        lower whisker=0.0,
        lower quartile=0.0,
        median=0.003125,
        upper quartile=0.034226,
        upper whisker=0.085556
    },
] coordinates {};

\addplot[
    myboxfill={color_uc_four}{0.60},
    boxplot prepared={
        lower whisker=0.0,
        lower quartile=0.000754,
        median=0.008955,
        upper quartile=0.025641,
        upper whisker=0.062963
    },
] coordinates {};

\addplot[
    myboxfill={gray}{0.60},
    boxplot prepared={
        lower whisker=0.0,
        lower quartile=0.0,
        median=0.006370,
        upper quartile=0.030392,
        upper whisker=0.075969
    },
] coordinates {};

\draw[
    dashed,
    thick,
    black!70
]
(axis cs:0.5,0.01) -- (axis cs:5.5,0.01);

\nextgroupplot[
    ylabel={$f_{\mathrm{c,g}}$},
    xtick={1,2,3,4,5},
    xticklabels={
        \ucOne,
        \ucTwo,
        \ucThree,
        \ucFour,
        All
    },
    x tick label style={
        rotate=25,
        anchor=east
    },
]

\addplot[
    myboxfill={color_uc_one}{0.60},
    boxplot prepared={
        lower whisker=0.000102,
        lower quartile=0.002008,
        median=0.005610,
        upper quartile=0.010789,
        upper whisker=0.023933
    },
] coordinates {};

\addplot[
    myboxfill={color_uc_two}{0.60},
    boxplot prepared={
        lower whisker=0.000215,
        lower quartile=0.010250,
        median=0.015440,
        upper quartile=0.021142,
        upper whisker=0.030577
    },
] coordinates {};

\addplot[
    myboxfill={color_uc_three}{0.60},
    boxplot prepared={
        lower whisker=0.000150,
        lower quartile=0.003449,
        median=0.007278,
        upper quartile=0.010674,
        upper whisker=0.019278
    },
] coordinates {};

\addplot[
    myboxfill={color_uc_four}{0.60},
    boxplot prepared={
        lower whisker=0.000166,
        lower quartile=0.005155,
        median=0.007662,
        upper quartile=0.010396,
        upper whisker=0.018009
    },
] coordinates {};

\addplot[
    myboxfill={gray}{0.60},
    boxplot prepared={
        lower whisker=0.000102,
        lower quartile=0.004682,
        median=0.008624,
        upper quartile=0.013106,
        upper whisker=0.025499
    },
] coordinates {};

\draw[
    dashed,
    thick,
    black!70
]
(axis cs:0.5,0.01) -- (axis cs:5.5,0.01);

\end{groupplot}

\node[
    overlay,
    anchor=south east,
    font=\footnotesize
] at ([xshift=0pt,yshift=6pt]group c1r1.north east)
{
    \tikz[baseline=-0.6ex]
        \draw[
            dashed,
            thick,
            black!70
        ] (0,0) -- (0.55,0);
    \hspace{0.25em}example threshold
};

\end{tikzpicture}

\caption{
Comparison of face-wise $f_{\mathrm{c,f}}$ (top) and global
$f_{\mathrm{c,g}}$ (bottom) drawability distributions across the
U-Channel part classes.
The dashed line at $f_\mathrm{c}=0.01$ illustrates an example
drawability threshold.
Values above this threshold would be flagged as potentially non-drawable.
The panels use different y-axis scales to preserve the visibility of the
respective distributions.
}
\label{fig:count_drawability_distribution}

\end{figure}

The resulting target value distributions for all valid samples are shown in Fig.~\ref{fig:count_drawability_distribution}. Both face-wise and global drawability values are positively skewed and bounded below by zero, which follows from the count-based definition. Face-wise values exhibit larger local extremes because they are computed over smaller element subsets associated with individual CAD faces, whereas the global measure averages over the complete geometry and therefore smooths local extremes. 
The dashed line at $f_\mathrm{c}=0.01$ illustrates how the continuous drawability measure can be converted into an acceptance criterion. For a selected application-specific threshold, faces or parts with values above the threshold can be flagged for further review or considered non-drawable. This illustrative threshold is not used for model training or quantitative evaluation.

\section{Geometry Representation}
\label{sec:geometry_representation}

The field of 3D representation learning has advanced rapidly in recent years, driven by applications in computer graphics, virtual reality, robotics, and autonomous systems. A comprehensive overview of commonly used 3D representations and their respective trade-offs is provided by \citet{wang2024}. While representations such as voxel grids, point clouds, and meshes have proven effective in many domains, they exhibit limitations when applied to engineering CAD geometries for drawability prediction.

Voxel grids provide a uniform volumetric representation but are computationally expensive and resolution-limited, which is problematic for thin-walled, non-watertight geometries such as deep-drawn sheet metal parts. Point clouds are lightweight but lack explicit surface structure and connectivity, reducing geometric fidelity and introducing sensitivity to sampling density and noise. Their unordered nature further complicates learning, although architectures such as CurveNet \citep{xiang2021} partially address this issue.

Mesh-based representations encode surface connectivity but often suffer from irregular tessellation, discretization artifacts, and topology that does not faithfully reflect the underlying analytic CAD structure. In addition, mesh-based learning models typically operate on high-dimensional inputs~\citep{pfaff2021, fortunato2022, maurizi2022}, which is undesirable in data-limited regimes such as drawability prediction.

In contrast, engineering CAD models are defined analytically using parametric surfaces together with explicit face--edge topology derived from the B-Rep formalism. This provides a CAD-aligned notion of adjacency between faces and allows predictions to be associated directly with editable CAD entities. Graph-based representations therefore form a structurally aligned abstraction for CAD geometries, as they preserve inherent topological relationships while remaining directly compatible with learning-based methods. Prior work has demonstrated the suitability of face-adjacency graphs for machining feature recognition, CAD classification and retrieval, and intra-part-class drawability prediction~\citep{ansaldi1985, xia2024, wang2023, hou2023, stocker2025}.

In this work, the face-adjacency graph serves as the common geometric backbone for all learning approaches. Local UV-based face and edge encodings provide continuous geometric information on this graph. In addition, global geometric descriptors are used as supplementary shape information for the task-adapted Drawability-GNN introduced in Section~\ref{subsec:drawability_gnn}. Thus, the representation components used in this work are:
\begin{itemize}
    \item \textbf{A face-adjacency graph}, which explicitly encodes the CAD topology and defines the structural domain for face-wise prediction.
    \item \textbf{Local geometric encodings on faces and edges}, obtained via UV-based sampling of CAD surfaces and curves, which attach continuous geometric information to the graph nodes and edges.
    \item \textbf{Global geometric descriptors}, including low-dimensional geometric features and normalized geometric moments, which summarize overall shape characteristics and are used as additional input to the Drawability-GNN.
\end{itemize}

Together, these components span a spectrum from CAD topology to detailed local geometry and compact global shape abstractions. They provide the geometric basis for the prediction models introduced in Section~\ref{sec:ml_models}, while the primary experimental comparison concerns the effect of supervision granularity.

\subsection{Face-Adjacency Graph}
\label{subsec:face_adjacency_graph}

In this work, the CAD geometry is represented using a face-adjacency graph derived directly from the B-Rep model. The graph is defined as
\begin{equation}
G = (V, E),
\end{equation}
where each node $v \in V$ corresponds to a CAD face.
The edge set $E$ consists of two distinct types of edges:
\begin{itemize}
    \item Adjacency edges $(v_i, v_j)$ with $i \neq j$, indicating that the corresponding faces share a common CAD edge.
    \item Boundary self-loops $(v_i, v_i)$, encoding CAD edges that are incident to only a single face.
\end{itemize}

These boundary self-loops encode open sheet metal boundaries and should be distinguished from self-loops that are sometimes added in GNN layers for numerical or normalization purposes.

Because the UCSM geometries represent deep-drawn sheet metal parts, they are not watertight. Consequently, some CAD edges are incident to only a single face and therefore do not induce face-to-face adjacency. To preserve this boundary information in the graph representation, each such boundary edge is encoded as a self-loop on the corresponding face node. The graph is therefore treated as a multigraph in which multiple boundary self-loops may be associated with the same face node. Their multiplicity equals the number of boundary CAD edges incident to that face.

\begin{figure}[htbp]
    \centering
    \includegraphics[width=0.9\columnwidth]{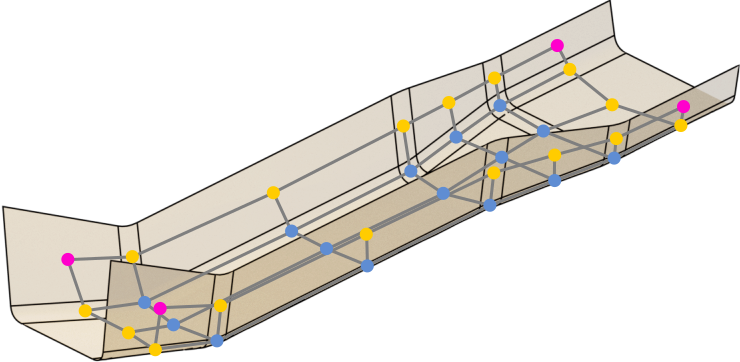}
    \caption{Face-adjacency graph $G$ of an example \ucTwo{} geometry. Node colors indicate the number of boundary CAD edges represented as self-loops for each face: \textcolor{loopzero}{\large\textbullet}~0, \textcolor{loopone}{\large\textbullet}~1, and \textcolor{looptwo}{\large\textbullet}~2 self-loops. (For interpretation of the references to color in this figure, the reader is referred to the web version of this article.)}
    \label{fig:example_graph_uc2}
\end{figure}

Figure~\ref{fig:example_graph_uc2} illustrates a face-adjacency graph for a representative \ucTwo{} geometry. Node colors indicate the number of boundary edges encoded as self-loops.

\begin{figure}[htbp]
    \centering
    \def\svgwidth{\columnwidth}
    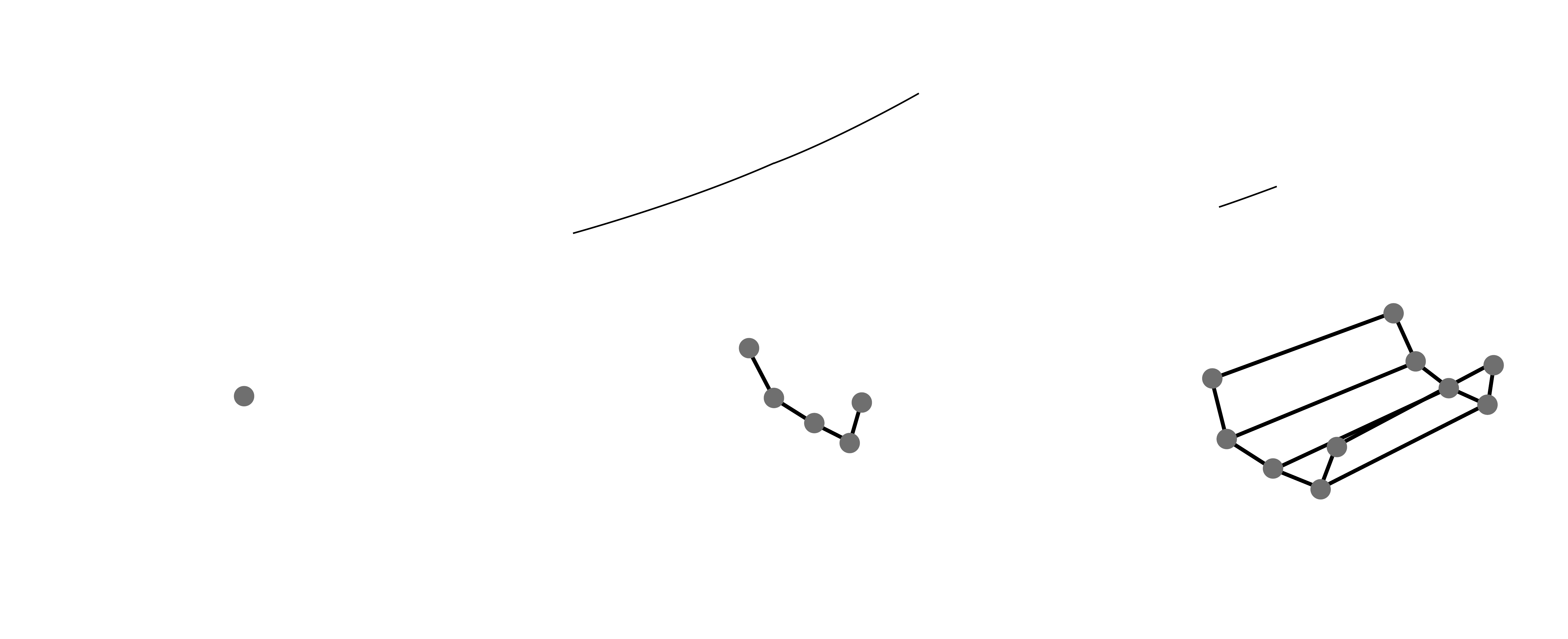
    \caption{Illustration of CAD face ambiguity: identical geometries represented with different face decompositions result in different face-adjacency graphs and therefore different numbers of nodes and edges.}
    \label{fig:face_ambiguity}
\end{figure}

A known limitation of B-Rep--based graphs is that identical geometric shapes may yield different face decompositions and therefore different graph structures, depending on the CAD modeling history or export settings \citep{stocker2025}. This face ambiguity is illustrated in Fig.~\ref{fig:face_ambiguity}. Such ambiguity can introduce inconsistencies in downstream learning tasks because it changes both the graph topology and the spatial support over which face-wise labels are aggregated. It is not a concern in the UCSM dataset, as all geometries originate from a consistent parametric modeling pipeline.

The face-adjacency graph encodes only the topological relationships between faces. While this structure is essential, topology alone does not capture geometric characteristics relevant to forming behavior, such as curvature, local surface orientation, or edge geometry. To enable meaningful drawability prediction, the graph is therefore augmented with local geometric information.

In this work, geometric information is attached at the node and edge levels using UV-based surface and curve parameterizations, following the approach introduced in UV-Net \citep{jayaraman2021}. UV parameterizations provide a canonical and resolution-consistent sampling of CAD entities while preserving their analytic structure. 

For each CAD face, a fixed-resolution UV grid is generated,
\begin{equation}
U_F \in \mathbb{R}^{H \times W \times C},
\end{equation}
where $H$ and $W$ define the sampling resolution in the parametric $u$- and $v$-directions. Each grid location stores a feature vector of dimension $C$, consisting of the 3D coordinates of the sampled point, the corresponding surface normal, and a binary trimming mask indicating whether the point lies inside the trimmed face region. The sampled coordinates are centered and normalized consistently across geometries, while surface normals and trimming masks retain local orientation and validity information.

For each graph edge, including adjacency edges and boundary self-loops, a fixed-resolution sampling of the corresponding CAD edge curve is generated in an analogous manner. This edge representation consists of spatial sample points along the curve and the corresponding tangent vectors, encoding local geometric variation along the edge. The same centering and normalization are applied to the sampled edge-curve coordinates.

Following the ablation study by \citet{stocker2025}, all experiments use a UV-grid resolution of $10 \times 10$ for each face and 10 sampled points per CAD edge. This resolution provides a favorable trade-off between geometric fidelity and computational efficiency for graph-based learning.

\subsection{Global Geometric Descriptors}
\label{subsec:global_descriptors}
In addition to the local, face-wise geometric information encoded in the face-adjacency graph, we consider global geometric descriptors that summarize overall shape characteristics of the CAD geometry. These descriptors provide coarse-to-higher-order abstractions of size, proportions, and geometric complexity, and serve as global context for drawability prediction. In this work, we distinguish between low-dimensional geometric features and normalized geometric moments, which differ in their mathematical formulation and the type of shape information they encode.

Global geometric descriptors are included because prior work has shown that such features can improve intra-class drawability prediction performance \citep{stocker2025}. In this work, they are used as additional global context in the Drawability-GNN. Consequently, comparisons between UV-Net and Drawability-GNN reflect both architectural differences and the effect of late fusion with global descriptors. The primary supervision-granularity comparisons are therefore made within each architecture, where the input representation is kept fixed across supervision strategies.
Additional correlation analyses of the handcrafted global descriptors and their relationship to learned Drawability-GNN embeddings are provided in Appendix~\ref{app:correlation}.

\subsubsection{Low-Dimensional Geometric Features}
\label{subsec:geometric_features}

Low-dimensional geometric features provide computationally efficient global context and have demonstrated predictive capability for drawability assessment under limited data conditions \citep{lehrer2023a, lehrer2023}.
The low-dimensional features consist of six surface-based descriptors motivated by physically relevant aspects of deep drawing.

The total surface area $A$ captures overall part scale and the bounding-box height $B_z$ serves as a proxy for drawing depth. The normalized ratios $B_x/B_z$ and $B_y/B_z$ quantify lateral proportions relative to depth.

To characterize geometric complexity, we include the total Gaussian curvature
\begin{equation}
K_{\mathrm{tot}} =
\sum_{e=1}^{n_e} K_G^{(e)} A_e,
\end{equation}
where $K_G^{(e)}$ denotes the Gaussian curvature and $A_e$ the surface area of element $e$. 

Complementarily, the mean maximum curvature
\begin{equation}
\bar{k}_{\max} =
\frac{1}{N}
\sum_{i=1}^{N}
\max\bigl(k_1^{(i)},\, k_2^{(i)}\bigr)
\end{equation}
is computed by first selecting the larger of the two principal curvatures, $k_1^{(i)}$ and $k_2^{(i)}$, at each evaluated mesh location $i$. The resulting local values are then averaged over all $N$ evaluated locations of the geometry. This descriptor summarizes the predominant local surface curvature across the part.

The descriptors are translation invariant and are evaluated in a consistent part-aligned coordinate frame on the quadrilateral mesh representation. No explicit alignment is required because all CAD variants are generated in the same parametric coordinate system. To reduce scale variation, non-negative scale descriptors are transformed using $x \mapsto \log(1+x)$, while curvature-based descriptors are used without logarithmic transformation. All low-dimensional features are subsequently standardized to zero mean and unit variance using statistics computed on the training set of each split. The normalized feature distributions are provided in Appendix~\ref{app:feature_distributions}.

\subsubsection{Normalized Geometric Moments} \label{subsec:geometric_moments}

While low-dimensional geometric features capture coarse global structure, they do not fully encode higher-order shape characteristics. Normalized geometric moments provide a translation-invariant, size-normalized description of how surface area is distributed relative to the global centroid. They therefore encode asymmetry, depth variation, and localized geometric concentration that are difficult to capture using simple scalar descriptors.

Moment-based shape descriptors were originally introduced by Hu for 2D image analysis \citep{hu1962, hu1962a}. They have since been widely adopted in pattern recognition, CAD retrieval \citep{kaiser2018}, dimensionality reduction \citep{khan2022a}, global sensitivity analysis \citep{khan2022}, generative modeling \citep{khan2023}, and performance prediction on 3D structures \citep{khan2025}.

For the thin-walled sheet metal geometries considered here, moments of order $(p,q,r)$ are computed over the surface domain $\Omega$ assuming constant surface density:
\begin{equation}
    \mu_{pqr} =
    \int_{\Omega}
    (x - X_{cg})^{p}
    (y - Y_{cg})^{q}
    (z - Z_{cg})^{r}
    \, dA,
\end{equation}
where $(X_{cg}, Y_{cg}, Z_{cg})$ denotes the global centroid \citep{melan2003}. 

To reduce the dependence on overall part size, the central moments are normalized by the second-order moments along the three coordinate axes, adapting the dimensionless formulation of \citet{melan2003} and \citet{kaiser2018}. The normalized geometric moments used in this work are defined as
\begin{equation}
\Pi_{pqr} =
\frac{
\mu_{pqr}
}{
\left(\mu_{200}\,\mu_{020}\,\mu_{002}\right)^{(4p - q - r + 2)/10}
}.
\end{equation}

Because the central moments are taken about the global centroid, $\Pi_{pqr}$ is translation-invariant. It is not strictly scale-invariant: under a uniform scaling of the geometry by a factor $s$, $\mu_{pqr}$ scales with $s^{p+q+r+2}$ and the denominator with $s^{6(4p-q-r+2)/5}$, so that a residual size dependence remains. The normalization nevertheless compresses the large differences in magnitude between moments of different order. Residual size information is not detrimental for the present task, since part dimensions influence drawability and are also supplied explicitly through the low-dimensional geometric features. Rotation invariance is not required because all geometries are evaluated in the same part-aligned coordinate frame.

In this work, normalized moments of total order one to five ($1 \leq p+q+r \leq 5$) are computed. The three normalizing moments $\mu_{200}$, $\mu_{020}$, and $\mu_{002}$ are excluded, yielding a 52-dimensional feature vector $\mathbf{\Pi}$. The three first-order central moments vanish analytically about the centroid and are retained only as numerically near-zero entries. The numerical computation on quadrilateral shell elements using Gauss--Legendre integration is described in Appendix~\ref{app:moment_computation}.

Because geometric moments may attain positive and negative values and span several orders of magnitude, a signed logarithmic transformation $x \mapsto \operatorname{sign}(x)\log(1+|x|)$ is applied, followed by robust scaling using the median and interquartile range estimated on the training set of each split. The resulting feature distributions are provided in Appendix~\ref{app:feature_distributions}.

\section{Machine Learning Models}
\label{sec:ml_models}

In this work, drawability prediction is formulated as a supervised regression task. 
Given a CAD geometry represented as described in Section~\ref{sec:geometry_representation}, the objective is to predict a continuous drawability measure defined in Section~\ref{subsec:drawability_measure}. 
The formulations below operationalize the sub-research questions introduced in Section~\ref{sec:introduction}: direct global and global-from-face-wise regression address RQ1, while the multi-task formulation addresses RQ2. Cross-class generalization in RQ3 is evaluated using the direct global, global-from-face-wise, and face-wise formulations under leave-one-class-out splits. Within each architecture, the geometric representation and the underlying drawability measure are kept fixed across formulations, allowing observed differences to be attributed to the supervision strategy rather than to changes in the prediction domain or target definition.

\begin{figure*}
    \centering
    \footnotesize
    \def\svgwidth{\textwidth}
    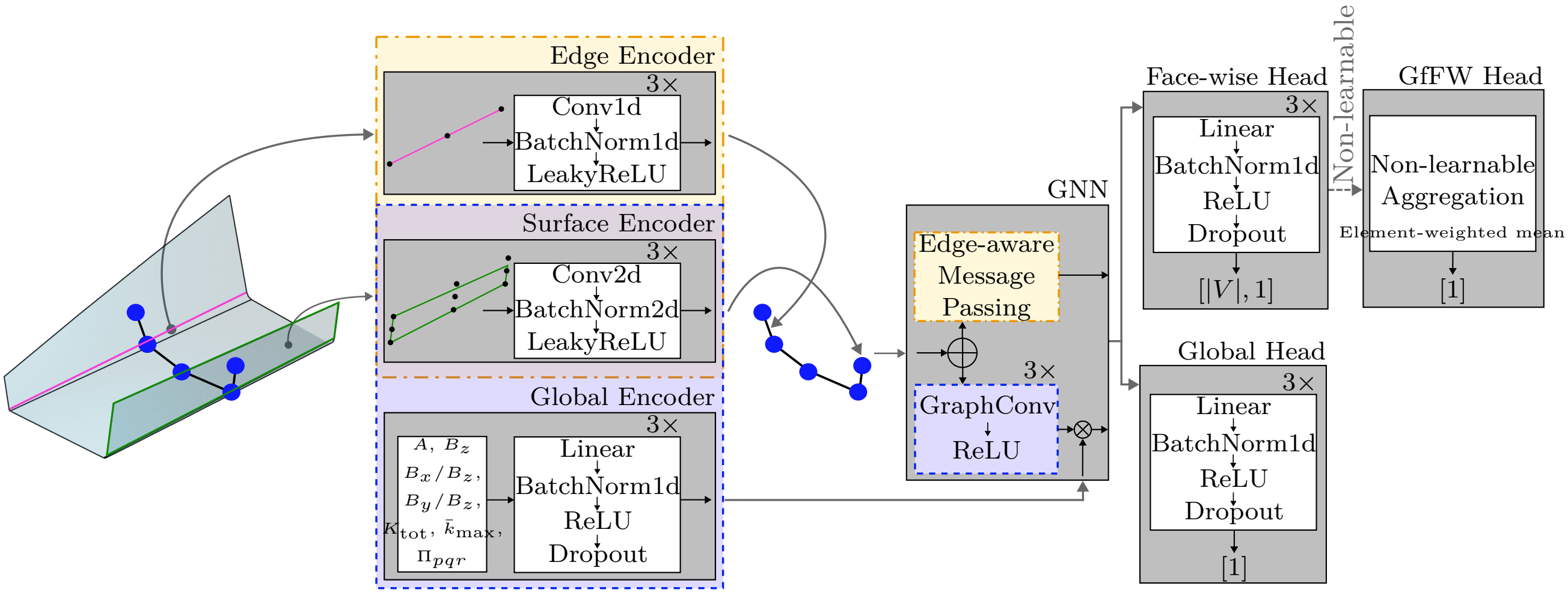
    \caption{
    Overview of the investigated model architectures and prediction heads for drawability prediction, illustrated using an example geometry from the \ucOne{} part class.
    The \uvnetline{} UV-Net pathway comprises the edge encoder, surface encoder, and edge-aware message passing on the face-adjacency graph.
    The \drawabilitygnnline{} Drawability-GNN pathway comprises the surface encoder, global encoder, and GraphConv message passing.
    The right-hand side shows the face-wise and global prediction heads used for single-task and multi-task regression, as well as the global-from-face-wise (GfFW) head, which performs a non-learnable element-weighted aggregation of the face-wise predictions into a single global prediction.
    }
    \label{fig:model_architecture}
\end{figure*}

An overview of the investigated model architectures, their input features, and prediction strategies is shown in Fig.~\ref{fig:model_architecture}. The individual components are described in the following subsections.

\subsection{Learning Task, Outputs, and Metrics}
\label{subsec:learning_task}

Let $G = (V,E)$ denote the face-adjacency graph introduced in Section~\ref{subsec:face_adjacency_graph}, where each node $F \in V$ corresponds to a CAD face.

We consider four supervised regression formulations:

\begin{enumerate}
    \item \textbf{Face-wise regression:}  
    The model predicts a scalar value for each CAD face,
    \[
        \hat{f}_{\mathrm{c,f}}(F), \quad F \in V,
    \]
    approximating the face-wise drawability measure
    $f_{\mathrm{c,f}}(F)$ defined in Section~\ref{subsec:drawability_measure}. This formulation is evaluated at the face level and provides spatially resolved CAD-aligned drawability indicators.

    \item \textbf{Global regression:}  
    The model predicts a single scalar value
    \[
        \hat{f}_{\mathrm{c,g}},
    \]
    approximating the global drawability measure $f_{\mathrm{c,g}}$ directly from the geometry representation.

    \item \textbf{Global-from-face-wise regression:}  
    The model is trained with face-wise supervision but evaluated at the global part level. It first predicts face-wise values $\hat{f}_{\mathrm{c,f}}(F)$ and then aggregates them according to Eq.~(\ref{eq:global_from_facewise}), yielding
    \[
        \hat{f}_{\mathrm{c,g}}^{\mathrm{GfFW}}
        =
        \frac{1}{N_{\mathrm{E}}}
        \sum_F
        N_{\mathrm{E},F}\,\hat{f}_{\mathrm{c,f}}(F).
    \]
    The aggregation step is non-learnable and follows the drawability definition, ensuring structural consistency between the face-wise and global targets. For GfFW evaluation, face-wise predictions are inverse-transformed to the original drawability scale before the element-weighted aggregation is applied.

    \item \textbf{Multi-task global and face-wise regression:}
    The model predicts both a scalar global drawability value $\hat{f}_{\mathrm{c,g}}$ and face-wise drawability values $\hat{f}_{\mathrm{c,f}}(F)$, $F \in V$. Both predictions are generated from a shared geometric encoder, while task-specific regression heads are used for graph-level and face-level outputs. This formulation tests whether face-wise supervision can act as an auxiliary learning signal for the representation used in global drawability prediction.
\end{enumerate}

This setup enables a direct comparison between direct global supervision, face-wise supervision, global predictions obtained from aggregated face-wise outputs, and joint global--face-wise supervision.

For multi-task learning (MTL), the total training loss is defined as
\begin{equation}\label{eq:mtl_loss}
    \mathcal{L}_\mr{MTL}
    =
    \lambda \mathcal{L}_\mr{face}
    +
    (1-\lambda)\mathcal{L}_\mr{global},
\end{equation}
where $\mathcal{L}_\mr{face}$ is the mean squared error averaged over all face-level predictions in the batch, and $\mathcal{L}_\mr{global}$ is the mean squared error averaged over graph-level predictions in the batch. Because both global and face-wise targets are transformed using the same preprocessing pipeline defined in Eq.~(\ref{eq:label_transform}), the two loss terms are brought to comparable numerical scales before weighting.

The weighting parameter $\lambda \in [0,1]$ controls the relative influence of face-wise supervision. 
For $\lambda=0$, the loss reduces to purely global supervision. 
For $\lambda=1$, the loss reduces to purely face-wise supervision. 
Intermediate values $0<\lambda<1$ correspond to joint global--face-wise supervision, where face-wise prediction acts as an auxiliary task while direct global optimization is retained.

In this work, $\lambda$ is not treated solely as a hyperparameter for optimizing validation performance, but as an experimental variable for analyzing the effect of supervision granularity. Low values of $\lambda$ emphasize direct global prediction, whereas higher values increasingly constrain the representation through local face-wise targets. The resulting performance trends indicate whether face-wise supervision supports or competes with the global prediction objective.

For evaluation, we report the coefficient of determination ($R^2$) and the root mean squared error (RMSE). 
Metrics are computed on predictions mapped back to the original label scale by applying the inverse of the transformation defined in Eq.~(\ref{eq:label_transform}).

In addition to global evaluation metrics, we analyze prediction performance with respect to geometric regions of the part. Each CAD face is assigned to one of several geometric segments reflecting typical forming regions in U-Channel geometries (bottom, slant, punch radius, die radius, and flange). These segments correspond to distinct regions in deep drawing and are consistent with the geometric region labels defined in the UCSM dataset \citep{lehrer2025b}.

For face-wise prediction models, we therefore compute segment-wise evaluation metrics by grouping faces according to their segment label and computing RMSE and $R^2$ over all faces belonging to the respective segment:
\begin{equation}
    \mathrm{RMSE}_s = \sqrt{\frac{1}{N_s} \sum_{i \in s}(y_i - \hat{y}_i)^2}.
\end{equation}
\begin{equation}
    R^2_s =
    1 -
    \frac{\sum_{i \in s} (y_i-\hat{y}_i)^2}
         {\sum_{i \in s} (y_i-\bar{y}_s)^2},
\end{equation}

where $s$ denotes the geometric segment, $N_s$ is the number of faces in that segment, and $\bar{y}_s$ is the mean ground-truth value over that segment.
Because face-level metrics are pooled over individual faces, geometries with more CAD faces contribute proportionally more terms to the face-wise evaluation metrics.

Unless stated otherwise, the mixed-class experiments use 5-fold cross-validation over five random training seeds ($r \in \{1,2,3,4,5\}$), resulting in 25 runs per configuration. The folds are constructed at the geometry level and stratified by U-Channel part class; no stratification by drawability target is applied. The fold assignment is fixed across the five seeds. The seeds affect model initialization, minibatch order, and other stochastic training operations, but do not change the data split. All model configurations therefore use identical held-out geometries within each cross-validation fold. Reported metrics correspond to the mean and standard deviation across all runs. Comparability of performance metrics is ensured within each regression formulation, and between global regression and global-from-face-wise regression, which share identical target definitions.

The use of identical held-out geometries enables direct comparison of segment-wise metrics between model configurations within each geometric segment. Comparisons of $R^2_s$ values across different segments should, however, be interpreted with caution because $R^2_s$ depends on both prediction error and the variability of the ground-truth values within the respective segment. Segments with a narrow target distribution or fewer evaluated faces may yield less stable $R^2_s$ values even when the corresponding absolute prediction error is modest. We therefore interpret segment-wise $R^2_s$ together with the corresponding RMSE values.
All models are trained with mean squared error (MSE) loss.
For global regression, the loss is computed between the predicted and ground-truth global drawability values. 
For face-wise regression, the loss is computed as the mean squared error over all face-level predictions in the batch, treating all faces equally. In principle, alternative weighting schemes could emphasize geometrically critical regions (e.g., punch or die radii) to guide the model toward higher local accuracy in areas that are more relevant for forming behavior. However, such weighting introduces additional design choices and may bias learning toward specific geometric configurations. In this work, we therefore employ uniform weighting to maintain a consistent comparison across supervision strategies. This choice weights all face-wise predictions equally. Consequently, geometries with more faces contribute proportionally more face-level terms to the loss.
In the global-from-face-wise formulation, optimization is performed on the face-wise loss, while the aggregated global prediction is used for evaluation.

\subsection{UV-Net Baseline}
\label{subsec:uvnet}

As a structured graph-based baseline, we employ UV-Net~\citep{jayaraman2021}, a neural architecture designed for learning directly from the B-Rep. 
Originally introduced for CAD classification and segmentation tasks, UV-Net combines UV-based geometric encoding with GNN message passing.

The model operates on the face-adjacency graph with UV-based node and edge features as defined in Section~\ref{subsec:face_adjacency_graph}. No additional global geometric descriptors are provided to the UV-Net baseline.

Each CAD face, represented by an $H \times W$ UV grid, is processed by a two-dimensional convolutional encoder followed by adaptive average pooling and a fully connected projection layer, yielding a 64-dimensional face embedding.  
Similarly, each sampled CAD edge curve is processed by a one-dimensional convolutional encoder, producing a 64-dimensional embedding.

The resulting face and edge embeddings initialize the node and edge features of the face-adjacency graph.  
Graph-level reasoning is performed using three alternating message-passing layers that update both node and edge features.

For global regression, node embeddings from all message-passing layers are aggregated via permutation-invariant max pooling across each graph in the batch. 
Layer-wise pooled features are linearly projected and summed to form a 128-dimensional graph embedding $\mathbf{h}_G \in \mathbb{R}^{128}$. 
A three-layer multilayer perceptron (MLP) maps $\mathbf{h}_G$ to the scalar prediction $\hat{f}_{\mathrm{c,g}}$.

For face-wise regression, each node embedding $\mathbf{h}_F$ is concatenated with the corresponding graph embedding $\mathbf{h}_G$ and passed through an MLP with the same architecture as the global regression head but separate parameters to obtain $\hat{f}_{\mathrm{c,f}}(F)$. 
This design allows local predictions to incorporate both face-level geometric information and global structural context.

All training and evaluation details are provided in Appendix~\ref{app:training_details}.
Unless otherwise stated, architectural hyperparameters follow the original UV-Net configuration.

\subsection{Drawability-GNN}
\label{subsec:drawability_gnn}

To complement the UV-Net baseline with a task-adapted architecture that explicitly incorporates global geometric descriptors, we introduce a simplified GNN, termed Drawability-GNN, tailored to the characteristics of the parametric subset of the UCSM dataset.

The proposed Drawability-GNN introduces three key modifications:
\begin{itemize}
    \item[(i)] removal of explicit edge UV encodings,  
    \item[(ii)] replacement of the UV-Net message-passing scheme with a GraphConv-based architecture \citep{morris2019}, and
    \item[(iii)] late fusion of global geometric descriptors with learned graph-level or face-level features.
\end{itemize}

Each CAD face is encoded via a surface encoder identical to the one used in UV-Net. 
In contrast to the baseline, no explicit curve encoder is employed. This design choice reduces model complexity by removing the separate curve encoder and edge-feature updates, which is beneficial in the present limited-data setting.

Because the original UV-Net message-passing scheme relies on edge embeddings, their removal requires a corresponding modification of the graph convolution mechanism. We therefore replace the UV-Net message passing with a GraphConv-based architecture \citep{morris2019}, which operates directly on node embeddings and aggregates information from neighboring faces without requiring explicit edge features. This replacement is motivated by the relatively structured topology of the parametric U-Channel geometries, for which face-level UV encodings and face adjacency are expected to capture the dominant geometric variation.

This modification changes the model from an edge-aware architecture to a node- and adjacency-based one. While this simplification improves parameter efficiency in the present data-limited setting, it also limits the type of geometric information that can be exploited by the model. In particular, GraphConv does not explicitly condition messages on the geometry of the CAD edges, such as edge curvature, sharp transitions, boundary curves, fillets, holes, or local feature interfaces. Consequently, the Drawability-GNN may be less expressive for more general sheet metal geometries with richer topology or stronger edge-driven forming effects. For such settings, especially beyond the U-Channel benchmark considered here, more expressive edge-aware representations may become beneficial.
The resulting face embeddings initialize the node features of the face-adjacency graph.

Feature propagation is performed using three GraphConv layers~\citep{morris2019}, each with 64 hidden channels and ReLU activation. The message-passing depth is set to $K=3$ following the architecture used by \citet{stocker2025}.
Edge features are not updated explicitly. Adjacency relationships are captured solely through graph connectivity.

After $K=3$ GraphConv layers, the final node embeddings are denoted
\begin{equation}
    \mathbf{h}_F^{(K)} \in \mathbb{R}^{d_g},
\end{equation}
where $d_g=64$ denotes the node embedding dimension.

For graph-level regression, node embeddings are aggregated using global mean pooling
\begin{equation}
    \mathbf{h}_G = \frac{1}{|V|} \sum_{F \in V} \mathbf{h}_F^{(K)}.
\end{equation}

Global geometric descriptors (Section~\ref{subsec:global_descriptors}) consist of six low-dimensional scalar features and 52 normalized geometric moments, resulting in a 58-dimensional descriptor vector. This vector is processed by a three-layer MLP with layer dimensions $58 \rightarrow 128 \rightarrow 64 \rightarrow 32$, using batch normalization, ReLU activations, and dropout regularization. The resulting global descriptor embedding is denoted by
\begin{equation}
    \mathbf{a} \in \mathbb{R}^{32}.
\end{equation}

For global prediction, the final feature vector is obtained by late fusion of the graph embedding and the global descriptor embedding:
\begin{equation}
    \mathbf{z}_G = [\mathbf{h}_G \, \| \, \mathbf{a}] \in \mathbb{R}^{96}.
\end{equation}

For face-wise prediction, the global descriptor embedding is broadcast to all face nodes and concatenated with the final node embeddings:
\begin{equation}
    \mathbf{z}_F = [\mathbf{h}_F^{(K)} \, \| \, \mathbf{a}_F] \in \mathbb{R}^{96},
\end{equation}
where $\mathbf{a}_F = \mathbf{a}$ denotes the global descriptor embedding broadcast to each face.

Global descriptors are incorporated in both global and face-wise variants of the Drawability-GNN to ensure consistent comparison across supervision strategies. Their integration provides additional low-dimensional context on overall part scale, proportions, and shape complexity, which is motivated by the assumption that global drawability trends in the parametric U-Channel dataset are partly governed by such overall geometric characteristics. At the same time, this late-fusion design introduces a dataset-specific inductive bias: if the selected descriptors are tailored to U-Channel-like geometries, their benefit may decrease for structurally different sheet metal parts whose drawability is governed more strongly by local features, process conditions, material effects, or edge-level geometric details. The Drawability-GNN should therefore be interpreted as a task-adapted architecture for the present benchmark rather than as a universally optimal CAD representation.

Final predictions are obtained using task-specific non-linear regression heads, each consisting of three fully connected layers with batch normalization, ReLU activations, and dropout regularization with probability $p = 0.3$.
All training and evaluation details, including cross-validation, optimization, early stopping, and hyperparameters, are provided in Appendix~\ref{app:training_details}.

\section{Results}
\label{sec:results}
This section presents the evaluation results for CAD-based drawability prediction and examines the practical consequences of choosing global or face-wise supervision. The analyses assess whether face-wise supervision improves part-level prediction, provides useful CAD-aligned spatial feedback, or supports global prediction through multi-task learning. Comparisons of global predictive performance are restricted to settings with compatible part-level target definitions. Direct global regression and global-from-face-wise (GfFW) regression can therefore be compared directly at the global part level. Face-wise models are additionally evaluated at the face level and, where appropriate, through element-weighted aggregation of their face-wise predictions.

\subsection{Mixed-Class Prediction}
\label{subsec:mixed_class_results}

We first evaluate all models in a mixed-class setting in which each cross-validation split contains samples from all four part classes.
This setting provides an estimate of in-distribution predictive performance under the considered mixed-class data distribution.
The resulting mixed-class prediction performance for the three single-task formulations is reported in Table~\ref{tab:mixed_class_global}.
Representative training and validation loss curves for both architectures are provided in Appendix~\ref{app:mixed_class_loss} (Fig.~\ref{fig:loss_mixed_class}).

\begin{table}[htbp]
\centering

\caption{
Mixed-class prediction performance (mean $\pm$ standard deviation over 5 folds and 5 seeds).
Best performance within each formulation and metric is highlighted in bold.
RMSE values are reported in units of $10^{-3}$.
}
\label{tab:mixed_class_global}

\setlength{\tabcolsep}{3pt}
\renewcommand{\arraystretch}{1.1}

\FitTable{%
\begin{tabular}{
  @{}l l
  S[table-format=2.3(3)]
  S[table-format=1.3(2)]
  @{}
}
\hline
& & \multicolumn{2}{c}{Validation} \\
{Formulation} & {Model}
& {RMSE} & {$R^2$} \\
\hline

\multirow{2}{*}{Global}
& UV-Net
& 2.365(94)
& 0.869(10) \\

& Drawability-GNN
& \bfseries 2.354(45)
& \bfseries 0.871(5) \\

\hline

\multirow{2}{*}{GfFW}
& UV-Net
& \bfseries 2.488(77)
& \bfseries 0.856(9) \\

& Drawability-GNN
& 2.799(84)
& 0.817(11) \\

\hline

\multirow{2}{*}{Face-wise}
& UV-Net
& 10.617(69)
& 0.889(1) \\

& Drawability-GNN
& \bfseries 10.059(73)
& \bfseries 0.900(1) \\

\hline
\end{tabular}
}
\end{table}

Direct global regression achieves the lowest part-level validation errors across both architectures.
UV-Net and Drawability-GNN attain similar accuracy under direct global supervision in the mixed-class setting.
The similar errors of the two models further suggest that the simplified architecture with global descriptor fusion is competitive with the more expressive UV-Net baseline for this in-distribution task.

GfFW regression does not improve part-level prediction accuracy compared with direct global regression.
For both architectures, the part-level RMSE values are larger than those obtained with direct global supervision.
This suggests that deriving the global quantity exclusively from face-wise predictions, without direct optimization of the global prediction error, does not benefit global prediction in this setting.

Face-wise regression achieves high face-level predictive performance for both architectures.
The Drawability-GNN marginally improves face-wise prediction compared with UV-Net.
However, these face-level metrics are not directly comparable to the part-level metrics reported for global and GfFW regression, because they are computed over individual CAD faces rather than complete geometries, as discussed in Section~\ref{subsec:learning_task}.

Overall, all evaluated formulations achieve strong mixed-class predictive performance at their respective aggregation levels.
However, the GfFW results show that face-wise supervision followed by non-learnable aggregation alone does not improve global drawability prediction in this setting.
The main benefit of standalone face-wise regression is instead the availability of spatially resolved final-state drawability indicators aligned with CAD faces.

To further analyze the localized information provided by face-wise supervision, we evaluate its prediction performance separately for characteristic forming regions.
This segment-wise analysis is restricted to the mixed-class setting, where all U-Channel classes are considered jointly and the largest number of face-wise predictions is available.
Faces are segmented according to the labels described in Section~\ref{subsec:learning_task}.
The aim is not to infer causal failure-initiation regions, but to assess whether the models reproduce final-state drawability indicators consistently across these groups of CAD faces.
The resulting segment-wise validation performance of the face-wise prediction models is reported in Table~\ref{tab:mixed_segmentwise_facewise}.

\begin{table}[htbp]
\centering
\caption{
Segment-wise face-wise prediction performance (mean $\pm$ standard deviation over 5 folds and 5 seeds) in the mixed-class setting.
Validation RMSE and $R^2$ are reported for face-wise predictions grouped by geometric segment.
RMSE values are reported in units of $10^{-3}$.
}
\label{tab:mixed_segmentwise_facewise}

\setlength{\tabcolsep}{3pt}
\renewcommand{\arraystretch}{1.3}

\FitTable{%
\begin{tabular}{
  @{}c l
  S[table-format=2.3(3)]
  S[table-format=1.3(3)]
  @{}
}
\hline
& & \multicolumn{2}{c}{Validation} \\
{Model} & {Segment}
& {RMSE} & {$R^2$} \\
\hline

\multirow{5}{*}{\rotatebox[origin=c]{90}{UV-Net}}
& Bottom
& 8.799(105)
& 0.909(2) \\

& Punch radius
& 8.681(76)
& 0.940(1) \\

& Slant
& 7.304(38)
& 0.810(2) \\

& Die radius
& 14.025(97)
& 0.858(2) \\

& Flange
& 14.426(97)
& 0.831(2) \\

\hline

\multirow{5}{*}{\rotatebox[origin=c]{90}{Drawability-GNN}}
& Bottom
& 8.776(67)
& 0.909(1) \\

& Punch radius
& 8.530(54)
& 0.942(1) \\

& Slant
& 7.549(48)
& 0.796(3) \\

& Die radius
& 13.040(171)
& 0.877(3) \\

& Flange
& 12.838(133)
& 0.866(3) \\

\hline
\end{tabular}
}
\end{table}

The segment-wise face-wise prediction results show that performance varies across forming regions.
For both architectures, the highest $R^2$ values are obtained for the bottom and punch-radius regions, whereas lower values are observed for the slant, die-radius, and flange regions.
This indicates that the consistency with which face-wise drawability indicators can be reproduced depends on the geometric segment.
However, the present analysis does not isolate whether these differences are caused by segment-specific target distributions, geometric variability, sample imbalance, or differences in forming-response complexity.

Comparing UV-Net and Drawability-GNN, the validation metrics differ only moderately across all segments.
Drawability-GNN achieves slightly lower RMSE values in most regions, whereas UV-Net performs better in the slant region.

\subsection{Effect of Multi-Task Loss Weighting}
\label{subsec:multitask_results}

To evaluate the interaction between global and face-wise supervision, we train multi-task models with different values of the weighting parameter $\lambda$ defined in Eq.~(\ref{eq:mtl_loss}).
The parameter is varied over $\lambda \in \{0.1,0.2,\ldots,0.9\}$ as an analysis sweep, thereby covering the transition from predominantly global supervision to predominantly face-wise supervision.
The single-task global and face-wise models provide the corresponding endpoint baselines for $\lambda=0$ and $\lambda=1$, respectively.
Unlike the GfFW formulation, the multi-task model retains a direct global prediction head, allowing face-wise supervision to influence the shared representation without replacing direct optimization of the global target.

\begin{figure}[htbp]
\centering

\pgfplotsset{
    lambdaaxis/.style={
        scale only axis,
        width=0.74\linewidth,
        height=3.15cm,
        xmin=0.08,
        xmax=0.92,
        xtick={0.1,0.2,0.3,0.4,0.5,0.6,0.7,0.8,0.9},
        tick align=outside,
        tick style={black},
        axis line style={black},
        ymajorgrids=true,
        xmajorgrids=false,
        grid style={black!12},
        tick label style={font=\footnotesize},
        label style={font=\footnotesize},
        every axis plot/.append style={semithick},
    },
    dgnnstyle/.style={
        draw=orange!90!black,
        mark=square*,
        mark size=1.8pt,
        solid,
        mark options={
            fill=orange!90!black,
            draw=orange!90!black
        },
        error bars/y dir=both,
        error bars/y explicit,
        error bars/error bar style={
            draw=orange!90!black,
            semithick
        },
        error bars/error mark options={
            draw=orange!90!black,
            semithick,
            rotate=90,
            mark size=1.7pt
        },
    },
    uvnetstyle/.style={
        draw=blue!75!black,
        mark=*,
        mark size=1.8pt,
        solid,
        mark options={
            fill=blue!75!black,
            draw=blue!75!black
        },
        error bars/y dir=both,
        error bars/y explicit,
        error bars/error bar style={
            draw=blue!75!black,
            semithick
        },
        error bars/error mark options={
            draw=blue!75!black,
            semithick,
            rotate=90,
            mark size=1.7pt
        },
    },
}

\begin{tikzpicture}

\begin{groupplot}[
    group style={
        group size=1 by 2,
        vertical sep=0.75cm,
        x descriptions at=edge bottom,
    },
    lambdaaxis,
    xlabel={Multi-task weighting parameter $\lambda$},
    legend columns=2,
    legend style={
        at={(0.5,1.18)},
        anchor=south,
        draw=none,
        font=\footnotesize,
        /tikz/every even column/.append style={
            column sep=1.0em
        },
    },
]

\nextgroupplot[
    ylabel={RMSE ($\times 10^{-3}$)},
    ymin=2.15,
    ymax=2.38,
    ytick={2.16,2.20,2.24,2.28,2.32,2.36},
]

\addplot[dgnnstyle]
coordinates {
    (0.1,2.290) +- (0,0.079)
    (0.2,2.268) +- (0,0.063)
    (0.3,2.292) +- (0,0.021)
    (0.4,2.301) +- (0,0.059)
    (0.5,2.266) +- (0,0.088)
    (0.6,2.275) +- (0,0.029)
    (0.7,2.236) +- (0,0.024)
    (0.8,2.256) +- (0,0.033)
    (0.9,2.298) +- (0,0.050)
};
\addlegendentry{Drawability-GNN}

\addplot[uvnetstyle]
coordinates {
    (0.1,2.288) +- (0,0.041)
    (0.2,2.258) +- (0,0.035)
    (0.3,2.251) +- (0,0.063)
    (0.4,2.225) +- (0,0.022)
    (0.5,2.215) +- (0,0.040)
    (0.6,2.207) +- (0,0.038)
    (0.7,2.199) +- (0,0.022)
    (0.8,2.206) +- (0,0.025)
    (0.9,2.243) +- (0,0.033)
};
\addlegendentry{UV-Net}

\nextgroupplot[
    ylabel={RMSE ($\times 10^{-3}$)},
    ymin=9.6,
    ymax=13.8,
    ytick={10,11,12,13},
]

\addplot[dgnnstyle]
coordinates {
    (0.1,11.476) +- (0,0.056)
    (0.2,10.915) +- (0,0.092)
    (0.3,10.603) +- (0,0.075)
    (0.4,10.400) +- (0,0.053)
    (0.5,10.280) +- (0,0.078)
    (0.6,10.191) +- (0,0.037)
    (0.7,10.139) +- (0,0.032)
    (0.8,10.098) +- (0,0.056)
    (0.9,10.027) +- (0,0.070)
};

\addplot[uvnetstyle]
coordinates {
    (0.1,13.138) +- (0,0.345)
    (0.2,11.644) +- (0,0.189)
    (0.3,11.228) +- (0,0.265)
    (0.4,10.913) +- (0,0.070)
    (0.5,10.761) +- (0,0.049)
    (0.6,10.715) +- (0,0.080)
    (0.7,10.659) +- (0,0.046)
    (0.8,10.545) +- (0,0.083)
    (0.9,10.515) +- (0,0.060)
};

\end{groupplot}

\node[
    anchor=south,
    font=\footnotesize
] at ([yshift=2pt]group c1r1.north) {(a) Global};

\node[
    anchor=south,
    font=\footnotesize
] at ([yshift=2pt]group c1r2.north) {(b) Face-wise};

\end{tikzpicture}

\caption{
Effect of the multi-task weighting parameter $\lambda$ on mixed-class
validation RMSE for (a) global and (b) face-wise prediction.
Points show the mean over five cross-validation folds and five random
seeds; error bars indicate one standard deviation.
Increasing $\lambda$ increases the contribution of the face-wise objective
in the multi-task formulation.
}
\label{fig:lambda_sweep_rmse}

\end{figure}
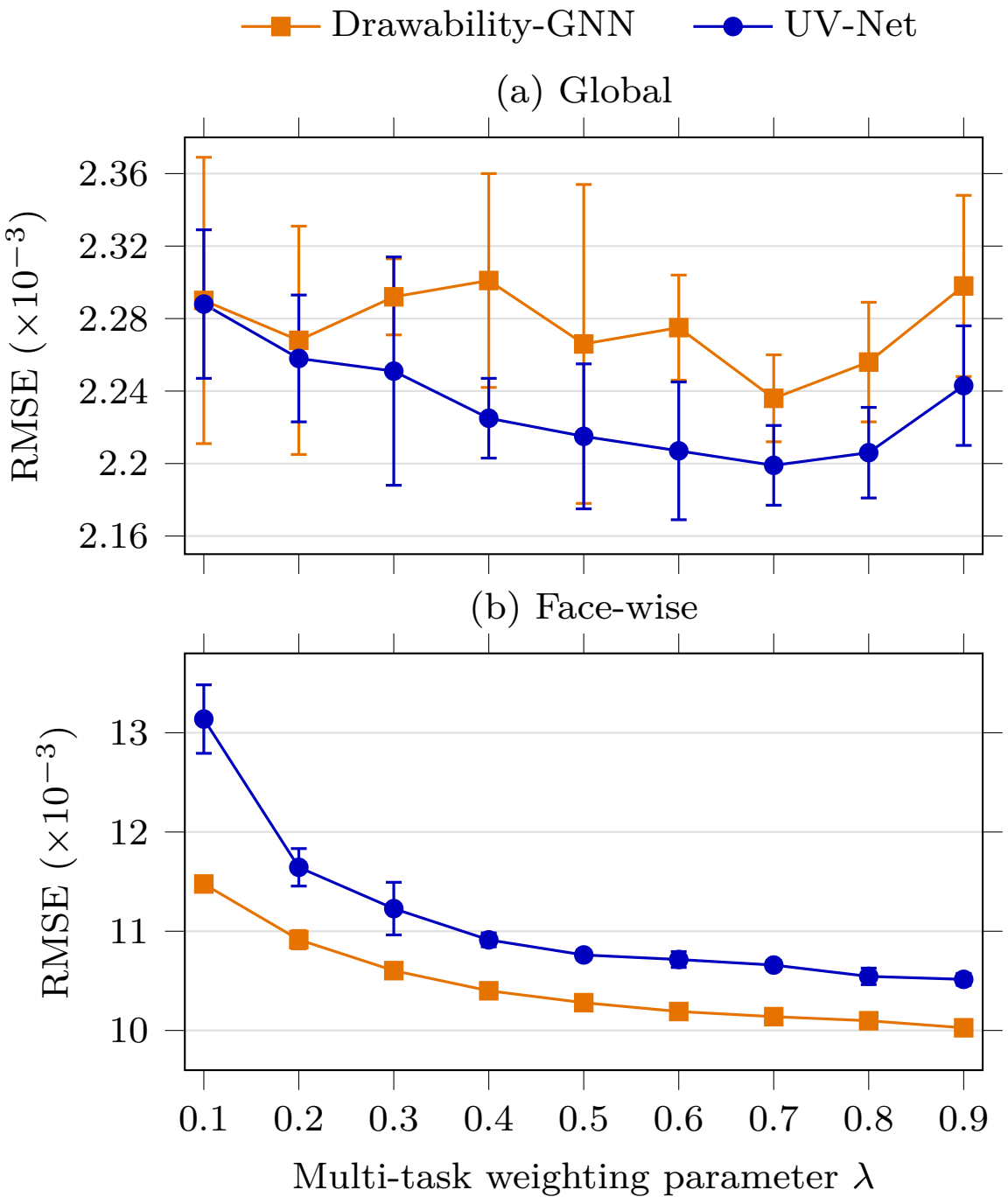

Figure~\ref{fig:lambda_sweep_rmse} shows the mixed-class validation RMSE as a function of $\lambda$.
For global prediction, both architectures achieve their lowest RMSE at $\lambda=0.7$.
Compared with direct single-task global regression, this corresponds to an RMSE reduction of approximately $7.0~\%$ for UV-Net and $5.0~\%$ for Drawability-GNN.
This indicates that face-wise supervision can improve global prediction when used as an auxiliary signal while the global objective remains directly optimized.

For face-wise prediction, RMSE decreases as $\lambda$ increases.
This trend is expected because larger values of $\lambda$ increase the contribution of the face-wise objective during training.

Overall, the validation sweep shows that a suitably weighted multi-task objective can reduce global validation error relative to direct global single-task training.
Appendix~\ref{app:lambda_sweep} reports $R^2$ for the same $\lambda$-sweep and runs.

\subsection{Leave-One-Class-Out Generalization}
\label{subsec:inter_class_results}

To evaluate structural generalization across part classes, we perform leave-one-class-out (LOCO) experiments.
For each experiment, one part class is held out completely for final evaluation. The remaining three classes are used for training and validation, including learning-rate scheduling and early stopping, so the held-out class does not influence model selection.
In contrast to the mixed-class cross-validation setting above, LOCO explicitly probes distribution shift between CAD part classes.

Table~\ref{tab:loco_summary} reports LOCO prediction performance for the three single-task formulations and both model architectures.
Negative $R^2$ values indicate that the model performs worse than a constant mean predictor on the unseen class.

\begin{table*}[t]
\centering
\caption{
Leave-one-class-out (LOCO) prediction performance (mean $\pm$ standard deviation over five random seeds).
Models are trained on three part classes and evaluated on the unseen class to investigate class generalization.
RMSE values are reported in units of $10^{-3}$.
}
\label{tab:loco_summary}

\setlength{\tabcolsep}{5pt}
\renewcommand{\arraystretch}{1.1}

\FitTable{%
\begin{tabular}{
  @{}l@{\hspace{3pt}}l
  @{\hspace{4pt}}
  S[table-format=2.3(3)]
  S[table-format=-1.3(3)]
  @{}
}
\hline
Test Class & Model
& \multicolumn{2}{c}{Test} \\
& & {RMSE} & {$R^2$} \\
\hline

\multicolumn{4}{@{}l}{\textbf{Global}} \\
\hline

\ucOne
& UV-Net
& 7.369(321) & -0.092(96) \\

& Drawability-GNN
& 8.135(311) & -0.330(100) \\

\cline{1-4}

\ucTwo
& UV-Net
& 4.991(353) & 0.464(75) \\

& Drawability-GNN
& 4.626(324) & 0.540(63) \\

\cline{1-4}

\ucThree
& UV-Net
& 1.894(156) & 0.805(32) \\

& Drawability-GNN
& 2.147(147) & 0.750(33) \\

\cline{1-4}

\ucFour
& UV-Net
& 3.827(496) & 0.088(243) \\

& Drawability-GNN
& 3.631(342) & 0.184(149) \\

\midrule

\multicolumn{4}{@{}l}{\textbf{GfFW}} \\
\hline

\ucOne
& UV-Net
& 7.980(563) & -0.283(185) \\

& Drawability-GNN
& 7.603(113) & -0.160(35) \\

\cline{1-4}

\ucTwo
& UV-Net
& 7.070(1637) & -0.117(546) \\

& Drawability-GNN
& 7.748(1911) & -0.349(633) \\

\cline{1-4}

\ucThree
& UV-Net
& 3.074(422) & 0.482(147) \\

& Drawability-GNN
& 4.077(1106) & 0.050(499) \\

\cline{1-4}

\ucFour
& UV-Net
& 6.378(1284) & -1.581(1070) \\

& Drawability-GNN
& 6.139(414) & -1.325(318) \\

\midrule

\multicolumn{4}{@{}l}{\textbf{Face-wise}} \\
\hline

\ucOne
& UV-Net
& 17.841(427) & -0.045(50) \\

& Drawability-GNN
& 18.580(205) & -0.133(25) \\

\cline{1-4}

\ucTwo
& UV-Net
& 29.952(1616) & 0.100(99) \\

& Drawability-GNN
& 32.941(1488) & -0.088(98) \\

\cline{1-4}

\ucThree
& UV-Net
& 29.669(1903) & 0.178(106) \\

& Drawability-GNN
& 31.734(1357) & 0.061(81) \\

\cline{1-4}

\ucFour
& UV-Net
& 33.040(252) & -0.100(17) \\

& Drawability-GNN
& 29.897(1682) & 0.097(101) \\

\hline

\end{tabular}
}
\end{table*}

Prediction performance decreases substantially in the LOCO setting compared with the mixed-class setting, indicating limited structural generalization across U-Channel part classes.
Models trained on three part classes do not reliably extrapolate to the unseen fourth class, even though all classes belong to the same broader U-Channel geometry family.
This suggests that the distribution shift associated with changes in CAD construction, topology, and class-specific parameterization is a major challenge in this benchmark.

Generalization performance varies strongly across held-out classes.
Some classes can be predicted with moderate performance, whereas others yield low or negative $R^2$ values.
Across the reported experiments, neither GfFW nor face-wise supervision provides a consistent advantage for LOCO generalization.
Differences between UV-Net and Drawability-GNN are similarly class-dependent, with neither architecture consistently dominating.
Thus, supervision granularity alone does not resolve structural distribution shift between CAD part classes.

\subsection{Intra-Class Prediction}
\label{subsec:intra_class_results}

In the intra-class setting, models are trained and evaluated separately within each part class using random geometry-level splits.
This experiment isolates predictive performance within homogeneous CAD part classes, where training and validation samples share the same underlying CAD construction but vary in their continuous design parameters.
In contrast to the mixed-class and LOCO settings, the intra-class experiment therefore evaluates interpolation within a single parametric part family.

Table~\ref{tab:intra_class} reports intra-class prediction performance for the three single-task formulations and all part classes.

\begin{table*}[t]
\centering
\caption{
Intra-class prediction performance (mean $\pm$ standard deviation over 5 folds and 5 seeds).
Models are trained and evaluated separately within each part class.
Best performance within each supervision formulation, part class and metric is highlighted in bold.
RMSE values are reported in units of $10^{-3}$.
}
\label{tab:intra_class}

\setlength{\tabcolsep}{3pt}
\renewcommand{\arraystretch}{1.1}

\FitTable{%
\begin{tabular}{
  @{}l l
  S[table-format=2.3(3), detect-weight=true]
  S[table-format=1.3(3), detect-weight=true]
  @{}
}
\hline
Part Class & Model
& \multicolumn{2}{c}{Validation} \\
& & {RMSE} & {$R^2$} \\
\hline

\multicolumn{4}{@{}l}{\textbf{Global}} \\
\hline

\ucOne
& UV-Net
& \bfseries 5.119(246) & \bfseries 0.456(55) \\

& Drawability-GNN
& 5.634(431) & 0.343(100) \\

\cline{1-4}

\ucTwo
& UV-Net
& 1.924(36) & 0.918(3) \\

& Drawability-GNN
& \bfseries 1.621(50) & \bfseries 0.942(4) \\

\cline{1-4}

\ucThree
& UV-Net
& 1.695(208) & 0.838(38) \\

& Drawability-GNN
& \bfseries 1.022(22) & \bfseries 0.943(3) \\

\cline{1-4}

\ucFour
& UV-Net
& 1.810(108) & 0.795(25) \\

& Drawability-GNN
& \bfseries 1.627(26) & \bfseries 0.835(5) \\

\midrule

\multicolumn{4}{@{}l}{\textbf{GfFW}} \\
\hline

\ucOne
& UV-Net
& \bfseries 3.777(171) & \bfseries 0.700(24) \\

& Drawability-GNN
& 4.615(210) & 0.559(39) \\

\cline{1-4}

\ucTwo
& UV-Net
& 2.370(96) & 0.876(9) \\

& Drawability-GNN
& \bfseries 2.042(45) & \bfseries 0.908(5) \\

\cline{1-4}

\ucThree
& UV-Net
& 1.252(26) & 0.886(2) \\

& Drawability-GNN
& \bfseries 1.177(32) & \bfseries 0.924(4) \\

\cline{1-4}

\ucFour
& UV-Net
& \bfseries 1.978(56) & \bfseries 0.755(13) \\

& Drawability-GNN
& 2.024(16) & 0.744(4) \\

\midrule

\multicolumn{4}{@{}l}{\textbf{Face-wise}} \\
\hline

\ucOne
& UV-Net
& \bfseries 8.956(224) & \bfseries 0.735(13) \\

& Drawability-GNN
& 9.815(210) & 0.682(13) \\

\cline{1-4}

\ucTwo
& UV-Net
& 12.875(81) & 0.834(2) \\

& Drawability-GNN
& \bfseries 10.687(107) & \bfseries 0.885(2) \\

\cline{1-4}

\ucThree
& UV-Net
& 11.070(72) & 0.886(2) \\

& Drawability-GNN
& \bfseries 10.094(59) & \bfseries 0.905(1) \\

\cline{1-4}

\ucFour
& UV-Net
& 8.925(25) & 0.920(1) \\

& Drawability-GNN
& \bfseries 8.215(47) & \bfseries 0.932(1) \\

\hline

\end{tabular}
}
\end{table*}

Prediction accuracy varies substantially across part classes.
\ucTwo, \ucThree, and \ucFour{} achieve consistently high validation accuracy for part-level prediction, whereas \ucOne{} is considerably more challenging across all formulations.
\ucOne~has the lowest number of valid samples and exhibits pronounced geometric variability, which likely contributes to reduced accuracy.

The relative ranking of supervision strategies and architectures is class-dependent.
For example, GfFW regression improves part-level prediction for some classes but not consistently across all classes and architectures.
Similarly, Drawability-GNN performs strongly for several classes, particularly \ucTwo{} and \ucThree{}, whereas UV-Net performs better for \ucOne{} in the global setting.
Overall, the intra-class results indicate that prediction performance varies across homogeneous CAD part classes, and that neither supervision granularity nor architecture provides a uniform advantage across all part classes.

\subsection{Dataset Size Study}
\label{subsec:dataset_size_results}

\begin{figure}[htbp]
\centering

\pgfplotsset{
    datasetaxis/.style={
        scale only axis,
        width=0.74\linewidth,
        height=3.15cm,
        xmin=12,
        xmax=103,
        xtick={15,30,45,60,75,90,100},
        tick align=outside,
        tick style={black},
        axis line style={black},
        ymajorgrids=true,
        xmajorgrids=false,
        grid style={black!12},
        tick label style={font=\footnotesize},
        label style={font=\footnotesize},
        every axis plot/.append style={semithick},
    },
    dgnnstyle/.style={
        draw=orange!90!black,
        mark=square*,
        mark size=1.8pt,
        solid,
        mark options={
            fill=orange!90!black,
            draw=orange!90!black
        },
        error bars/y dir=both,
        error bars/y explicit,
        error bars/error bar style={
            draw=orange!90!black,
            semithick
        },
        error bars/error mark options={
            draw=orange!90!black,
            semithick,
            rotate=90,
            mark size=1.7pt
        },
    },
    uvnetstyle/.style={
        draw=blue!75!black,
        mark=*,
        mark size=1.8pt,
        solid,
        mark options={
            fill=blue!75!black,
            draw=blue!75!black
        },
        error bars/y dir=both,
        error bars/y explicit,
        error bars/error bar style={
            draw=blue!75!black,
            semithick
        },
        error bars/error mark options={
            draw=blue!75!black,
            semithick,
            rotate=90,
            mark size=1.7pt
        },
    },
}

\begin{tikzpicture}

\begin{groupplot}[
    group style={
        group size=1 by 2,
        vertical sep=0.75cm,
        x descriptions at=edge bottom,
    },
    datasetaxis,
    xlabel={Dataset size (\%)},
    legend columns=2,
    legend style={
        at={(0.5,1.18)},
        anchor=south,
        draw=none,
        font=\footnotesize,
        /tikz/every even column/.append style={
            column sep=1.0em
        },
    },
]

\nextgroupplot[
    ylabel={RMSE ($\times 10^{-3}$)},
    ymin=1.9,
    ymax=3.25,
    ytick={2.0,2.4,2.8,3.2},
]

\addplot[dgnnstyle]
coordinates {
    (15,2.113) +- (0,0.141)
    (30,2.479) +- (0,0.166)
    (45,3.008) +- (0,0.154)
    (60,2.942) +- (0,0.108)
    (75,2.696) +- (0,0.142)
    (90,2.426) +- (0,0.154)
    (100,2.354) +- (0,0.045)
};
\addlegendentry{Drawability-GNN}

\addplot[uvnetstyle]
coordinates {
    (15,2.467) +- (0,0.181)
    (30,2.500) +- (0,0.201)
    (45,2.992) +- (0,0.213)
    (60,2.912) +- (0,0.095)
    (75,2.614) +- (0,0.102)
    (90,2.430) +- (0,0.093)
    (100,2.365) +- (0,0.094)
};
\addlegendentry{UV-Net}

\nextgroupplot[
    ylabel={RMSE ($\times 10^{-3}$)},
    ymin=9.5,
    ymax=18.8,
    ytick={10,12,14,16,18},
]

\addplot[dgnnstyle]
coordinates {
    (15,13.436) +- (0,0.141)
    (30,11.952) +- (0,0.070)
    (45,11.241) +- (0,0.123)
    (60,10.879) +- (0,0.092)
    (75,10.511) +- (0,0.089)
    (90,10.203) +- (0,0.028)
    (100,10.059) +- (0,0.073)
};

\addplot[uvnetstyle]
coordinates {
    (15,16.086) +- (0,0.284)
    (30,13.841) +- (0,0.076)
    (45,12.439) +- (0,0.059)
    (60,11.816) +- (0,0.142)
    (75,11.277) +- (0,0.112)
    (90,10.787) +- (0,0.044)
    (100,10.617) +- (0,0.069)
};

\end{groupplot}

\node[
    anchor=south,
    font=\footnotesize
] at ([yshift=2pt]group c1r1.north) {(a) Global};

\node[
    anchor=south,
    font=\footnotesize
] at ([yshift=2pt]group c1r2.north) {(b) Face-wise};

\end{tikzpicture}

\caption{
Effect of training-set size on validation RMSE for
(a) global and (b) face-wise prediction.
Training subsets are sampled in a class-stratified manner.
Points show the mean over 5 cross-validation folds and 5 random
seeds. Error bars indicate one standard deviation.
}
\label{fig:dataset_size_ablation_rmse}

\end{figure}
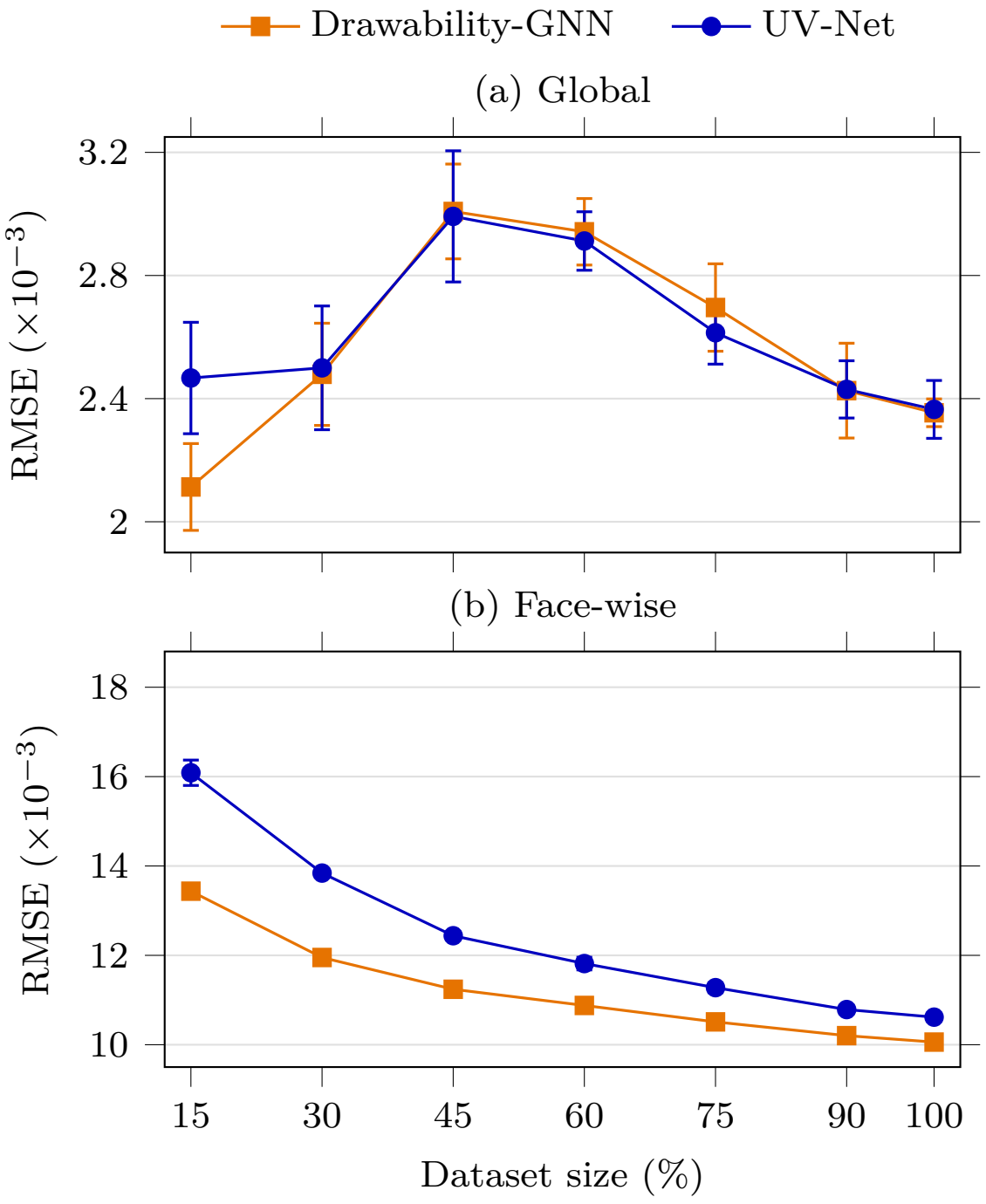

To analyze data efficiency, we train models on progressively reduced subsets of the training data.
Within each cross-validation fold and random training seed, the reduced training subsets are sampled in a class-stratified and nested manner, such that each smaller subset is contained in the next larger subset. The nested subset sequence is resampled independently for each random seed. Evaluation follows the same five-fold cross-validation protocol over five random training seeds as in the mixed-class experiments.
Figure~\ref{fig:dataset_size_ablation_rmse} reports the validation RMSE as a function of training dataset size.
Appendix~\ref{app:dataset_size_ablation} reports $R^2$ for the same runs and sampled training subsets.

The dataset-size study shows different trends for global and face-wise prediction.
For face-wise prediction, RMSE decreases consistently as the training subset size increases, indicating a clear benefit from additional training data.
This trend is observed for both architectures, with Drawability-GNN maintaining lower face-wise RMSE than UV-Net across all subset sizes.

For global prediction, the trend is less monotonic.
Although the subsets are stratified by part class and evaluated over five cross-validation folds and five random seeds, reduced training subsets can still differ in their coverage of the continuous design space and drawability-target distribution.
This is particularly relevant for global prediction, where each geometry contributes only one supervised target.
Consequently, the global dataset-size curves reflect not only the number of training geometries but also the coverage of the continuous design space and drawability-target distribution provided by each sampled subset.

Overall, the results indicate that face-wise prediction benefits more consistently from increasing dataset size, whereas global prediction is more sensitive to the specific composition of the sampled training geometries.

\subsection{Computational Cost}
\label{subsec:computational_cost}

Table~\ref{tab:training_time_summary} summarizes the average training time per fold in the mixed-class setting.

\begin{table}[htbp]
\centering
\caption{
Average training time per fold in the mixed-class setting.
Times correspond to wall-clock runtime including early stopping.
}
\label{tab:training_time_summary}

\setlength{\tabcolsep}{6pt}
\renewcommand{\arraystretch}{1.1}

\FitTable{%
\begin{tabular}{l l c}
\hline
Model & Formulation & Time (min) \\
\hline

\multirow{3}{*}{UV-Net}
& Global & 26.66 \\
& Face-wise / GfFW & 25.24 \\
& Multi-task & 34.81 \\

\hline

\multirow{3}{*}{Drawability-GNN}
& Global & 5.62 \\
& Face-wise / GfFW & 6.31 \\
& Multi-task & 7.81 \\

\hline
\end{tabular}
}
\end{table}

The Drawability-GNN requires approximately 6--8 minutes per fold, whereas UV-Net requires approximately 25--35 minutes.
The lower runtime of the Drawability-GNN is mainly attributable to its lightweight task-adapted architecture, which omits explicit edge encodings and the associated curve encoder and edge-feature updates.
Face-wise regression and the GfFW formulation use identical forward passes and therefore exhibit nearly identical runtimes, while multi-task training is moderately more expensive because both global and face-wise prediction heads are optimized jointly.

Overall, both architectures can be trained within minutes on a single GPU.
The training cost is therefore small relative to the cost of generating simulation labels (see Table~\ref{tab:simulation_settings}), while the trained models enable repeated drawability evaluation without running a new inverse forming simulation for each candidate geometry.

\section{Conclusion and Outlook}
\label{sec:conclusion}

This work compares how supervision granularity affects CAD-based drawability prediction from face-adjacency graph representations.
In the mixed-class setting, four regression formulations were evaluated: direct global regression, face-wise regression, global-from-face-wise (GfFW) regression, and joint multi-task global--face-wise regression. The three single-task formulations were additionally examined in the leave-one-class-out and intra-class settings.
Using UV-Net as a structured B-Rep graph baseline and a task-adapted Drawability-GNN with explicit global descriptor fusion, the study compares these formulations in the mixed-class setting across the four U-Channel part classes of the UCSM dataset.
Global and face-wise drawability labels were derived consistently from the same inverse forming measure, allowing the effect of the learning objective to be assessed without changing the underlying forming-risk quantity.

The results show that supervision granularity should be selected according to the intended use case of the drawability surrogate.
If the primary objective is part-level screening or ranking of candidate geometries, direct global supervision is an effective and simple baseline in the mixed-class setting.
Aggregating face-wise predictions into a global value through the GfFW formulation does not improve part-level prediction compared with direct global regression.
Thus, face-wise supervision should not be interpreted as an inherently superior route to global drawability prediction.

At the same time, the multi-task experiments show that face-wise supervision can be beneficial even when face-wise predictions are not required as the final output.
For the best observed weighting, using face-wise supervision as an auxiliary learning signal while retaining direct optimization of the global objective reduces mixed-class validation error relative to direct global single-task training for both evaluated architectures.
These validation results indicate that local face-wise targets can provide useful auxiliary supervision when the global objective remains explicitly optimized.
Accordingly, the mixed-class results support multi-task learning as a useful strategy when face-wise labels are available, even if the intended application ultimately uses only the global drawability output.

The value of face-wise prediction as an output lies in its spatial resolution.
It provides CAD-aligned indicators of final-state drawability risk.
This makes the model output directly compatible with the entities that engineers inspect and modify, such as walls, flanges, radii, and locally critical face regions.
These indicators should be interpreted as localized summaries of final-state risk rather than as causal explanations of defect origin.
In a multi-task formulation, global screening can be followed by face-wise inspection to identify where unfavorable drawability indicators are located on the CAD geometry.
In this sense, face-wise prediction provides spatially resolved diagnostic feedback, even when face-wise supervision alone does not improve part-level accuracy.

The leave-one-class-out experiments demonstrate that structural generalization across U-Channel part classes remains limited.
Performance drops substantially compared with mixed-class prediction, and neither supervision granularity nor architecture consistently resolves the distribution shift induced by unseen part classes.
The intra-class experiments similarly show that prediction accuracy depends strongly on class-specific dataset characteristics.
These results indicate that restricted geometric diversity is an additional limitation beyond the choice of supervision granularity.

The dataset-size study provides an additional perspective on the role of supervision granularity.
Face-wise prediction benefits more consistently from increasing training data, whereas global prediction is more sensitive to the representativeness of the sampled geometries.
This behavior may partly reflect the fact that each geometry contributes only one global target but multiple face-wise targets, although face-wise targets within a geometry are not statistically independent.

Overall, the study provides both a comparison and practical guidance for choosing supervision granularity in CAD-based drawability prediction.
For the mixed-class setting investigated here, direct global supervision is the simpler choice when only part-level drawability assessment is required and no auxiliary face-wise labels are used.
A suitably weighted multi-task formulation can provide lower global validation error when face-wise labels are available as an additional source of supervision.
Face-wise prediction is the appropriate formulation when spatially resolved, CAD-aligned feedback is needed for diagnostic inspection or targeted geometry modification.
The comparison therefore provides practical guidance for selecting supervision strategies in related CAD-driven design workflows.
More generally, the results indicate that, even when node-level targets are exact constituents of the graph-level target, finer supervision is not a substitute for optimizing the graph-level objective directly, but can act as a useful auxiliary signal. This distinction is relevant to other graph-based surrogate models in which spatially resolved simulation fields are aggregated into scalar design criteria.

Future work should investigate whether the observed effects of supervision granularity generalize beyond the present simulation setting.
The labels used in this study are derived from low-fidelity inverse forming simulations and should be interpreted as consistent simulation-based proxies rather than experimentally validated ground truth.
Evaluating the same supervision strategies with calibrated high-fidelity forming simulations and, where available, experimental forming data would help determine how robust the conclusions are with respect to label fidelity.

Another limitation concerns the weighting of face-wise loss terms.
The present study weights all CAD faces uniformly, which preserves a simple and architecture-independent comparison but may bias training toward geometries or regions with more faces.
Alternative element-count-weighted, area-weighted, or region-specific loss formulations should therefore be investigated in future work.

Future work should also address the robustness of face-wise prediction with respect to CAD representation variability.
Face-wise prediction depends on the face decomposition of the underlying B-Rep model.
Therefore, modeling-history-induced topology changes, CAD export settings, and face ambiguity can affect the spatial support on which labels and predictions are defined.
Studying these effects is necessary before applying face-wise drawability prediction to less controlled industrial CAD data.

\appendix

\counterwithin{equation}{section}
\counterwithin{figure}{section}
\counterwithin{table}{section}

\section{Simulation Settings}
\label{app:simulation_settings}

All simulation settings are kept fixed across generated geometries so that variations in the target labels arise from geometry-dependent forming behavior rather than from changes in solver configuration. The simulation settings are summarized in Table~\ref{tab:simulation_settings}.

\begin{table}[htbp]
\centering
\caption{
Simulation settings and mesh information for the inverse forming simulations performed in LS-DYNA.
Further details on the solver parameters are provided in the LS-DYNA manual~\citep{lsdynamanual2024}.
}
\label{tab:simulation_settings}

\setlength{\tabcolsep}{6pt}
\renewcommand{\arraystretch}{1.1}

\FitTable{%
\begin{tabular}{ll}
\hline
\multicolumn{2}{l}{\textbf{Element Information}} \\
\hline
Element size $e$ & $3\,\text{mm}$ \\
\texttt{ELFORM} & 16 \\
\texttt{NIP} & 5 \\

\hline
\multicolumn{2}{l}{\textbf{Solver Settings}} \\
\hline
\texttt{IAUTO} & 0 \\
\texttt{DT0} & 0.3 \\
\texttt{ENDTIM} & 1.0 \\
\texttt{ILIMIT} & 2 \\
\texttt{NSOLVR} & 12 \\
\texttt{LSOLVR} & 2 \\
\texttt{DCTOL} & 0.01 \\
\texttt{ECTOL} & 1000.0 \\

\hline
\multicolumn{2}{l}{\textbf{Solver Information}} \\
\hline
Version & R13.1 (smp) \\
Precision & double \\
CPU & Intel Core i9-14900K 24-Core \\
Simulation time & $1$--$8\,\text{min}$ per sample \\

\hline
\end{tabular}
}
\end{table}

\section{Numerical Computation of Geometric Moments}
\label{app:moment_computation}
The normalized moments are computed on the quadrilateral shell mesh using Gauss--Legendre integration. Each quadrilateral element is parametrized by a bilinear mapping from the reference square $(\xi,\eta)\in[-1,1]^2$,
\begin{equation}
\mathbf{x}_e(\xi,\eta)=\sum_{k=1}^{4} N_k(\xi,\eta)\mathbf{x}_{e,k},
\end{equation}
with the standard bilinear shape functions
\[
\begin{aligned}
N_1 &= \tfrac14(1-\xi)(1-\eta), &
N_2 &= \tfrac14(1+\xi)(1-\eta), \\
N_3 &= \tfrac14(1+\xi)(1+\eta), &
N_4 &= \tfrac14(1-\xi)(1+\eta).
\end{aligned}
\]

The tangential derivatives of this mapping define the surface Jacobian
\[
J_{s,e}(\xi,\eta) =
\left\|
\frac{\partial \mathbf{x}_e}{\partial \xi}
\times
\frac{\partial \mathbf{x}_e}{\partial \eta}
\right\|,
\]
which provides the differential area scaling. The global centroid $(X_{cg},Y_{cg},Z_{cg})$ is computed as the area-weighted average over all quadrature points.

The discretized central moments are evaluated as
\begin{equation}
\begin{aligned}
\mu_{pqr}
&=
\sum_{\substack{e\\ i,j}} w_i w_j\,
\left(x_{eij}-X_{cg}\right)^{p}
\left(y_{eij}-Y_{cg}\right)^{q} \\
&\quad \times
\left(z_{eij}-Z_{cg}\right)^{r}
J_{s,e}(\xi_i,\eta_j),
\end{aligned}
\end{equation}
where
\[
x_{eij} = x_e(\xi_i,\eta_j), \quad
y_{eij} = y_e(\xi_i,\eta_j), \quad
z_{eij} = z_e(\xi_i,\eta_j),
\]
and $(\xi_i,\eta_j)$ with weights $w_i w_j$ denote the Gauss points and associated quadrature weights on the reference square.

This formulation follows the same surface-integration principle used for moment computation on analytic CAD surfaces~\citep{krishnamurthy2011}.

\section{Correlation Analysis of Geometric Descriptors and Learned Representations}
\label{app:correlation}

To better understand the relationships between the handcrafted geometric descriptors, we analyze the low-dimensional geometric features and normalized moment features described in Sections~\ref{subsec:geometric_features} and~\ref{subsec:geometric_moments}.
The objective is not to enforce strict statistical independence, but to assess potential redundancy and complementarity between descriptor groups.
All correlation analyses in this appendix should be interpreted as descriptive diagnostics rather than as evidence of statistical independence or causal relevance of individual descriptor or embedding dimensions.
Pearson correlation is used for pairwise relationships among the low-dimensional geometric features, whereas Spearman rank correlation is used for analyses involving normalized moment features and learned embeddings as a more robust measure of monotonic association.

\subsection{Correlation of Geometric Descriptors}
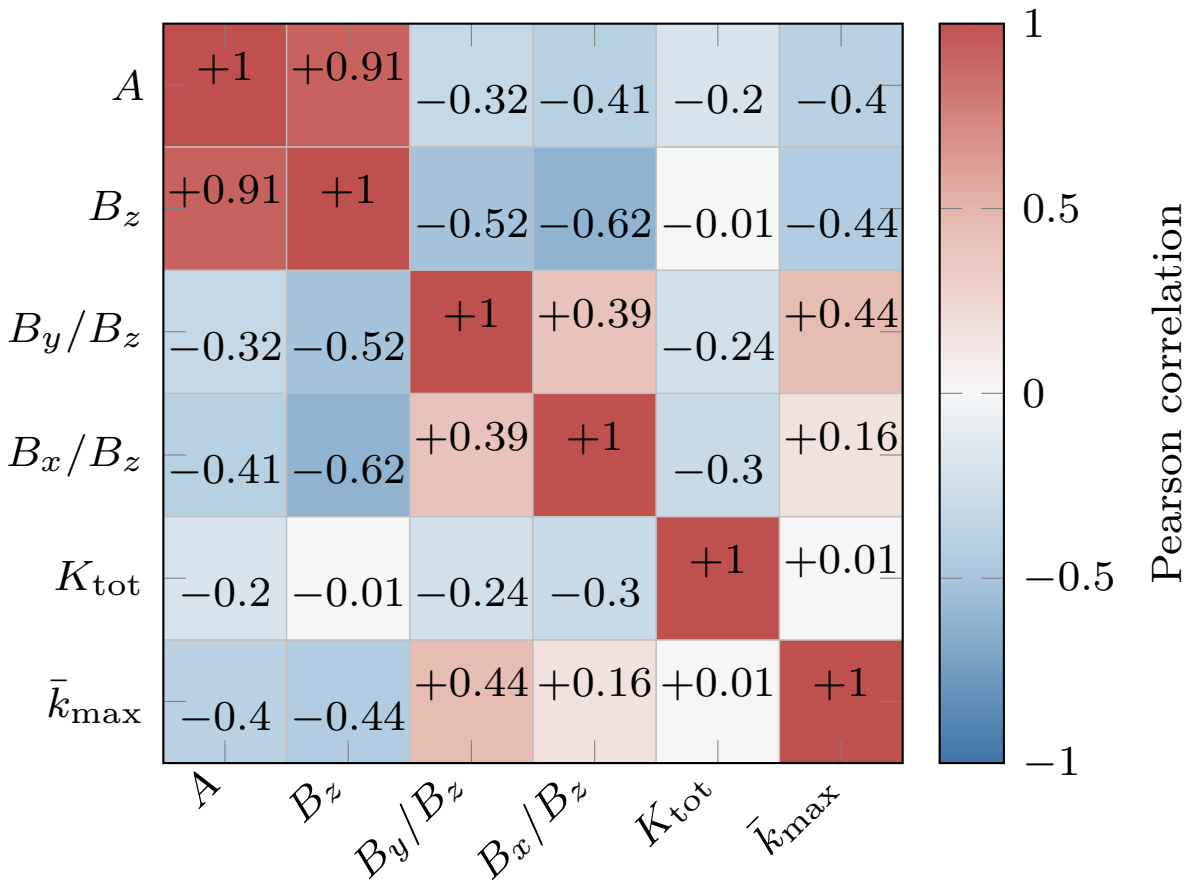
\begin{figure}[htbp]
    \centering
    \begin{tikzpicture}
        \begin{axis}[
            width=0.6\columnwidth,
            height=0.6\columnwidth,
            scale only axis,
            axis equal image,
            xmin=0.5, xmax=6.5,
            ymin=0.5, ymax=6.5,
            xtick={1,...,6},
            ytick={1,...,6},
            xticklabels={$A$,$B_z$,$B_y/B_z$,$B_x/B_z$,$K_{\mathrm{tot}}$,$\bar{k}_{\max}$},
            yticklabels={$\bar{k}_{\max}$,$K_{\mathrm{tot}}$,$B_x/B_z$,$B_y/B_z$,$B_z$,$A$},
            xticklabel style={rotate=45, anchor=east, font=\footnotesize},
            yticklabel style={font=\footnotesize},
            enlargelimits=false,
            axis on top,
            colorbar,
            colorbar style={
                width=0.025\textwidth,
                at={(1.05,0.5)},
                anchor=west,
                ylabel={Pearson correlation},
                ylabel style={font=\footnotesize},
                ticklabel style={font=\footnotesize},
                ytick={-1,-0.5,0,0.5,1},
            },
            point meta min=-1,
            point meta max=1,
            colormap={seaborncorr}{
                rgb255(0cm)=(62,117,166)     
                rgb255(1cm)=(169,199,222)    
                rgb255(2cm)=(247,247,247)    
                rgb255(3cm)=(229,180,170)    
                rgb255(4cm)=(192,80,77)      
            }
        ]
        
        \addplot[
            matrix plot*,
            mesh/cols=6,
            point meta=explicit,
            draw=black!25,
            line width=0.25pt,
            nodes near coords={
                \pgfmathprintnumber[fixed,precision=2,showpos]{\pgfplotspointmeta}
            },
            every node near coord/.append style={
                font=\footnotesize,
                text=black,
                inner sep=0pt
            },
        ] coordinates {
        (1,1) [-0.40] (2,1) [-0.44] (3,1) [0.44] (4,1) [0.16] (5,1) [0.01] (6,1) [1.00]
        (1,2) [-0.20] (2,2) [-0.01] (3,2) [-0.24] (4,2) [-0.30] (5,2) [1.00] (6,2) [0.01]
        (1,3) [-0.41] (2,3) [-0.62] (3,3) [0.39] (4,3) [1.00] (5,3) [-0.30] (6,3) [0.16]
        (1,4) [-0.32] (2,4) [-0.52] (3,4) [1.00] (4,4) [0.39] (5,4) [-0.24] (6,4) [0.44]
        (1,5) [0.91] (2,5) [1.00] (3,5) [-0.52] (4,5) [-0.62] (5,5) [-0.01] (6,5) [-0.44]
        (1,6) [1.00] (2,6) [0.91] (3,6) [-0.32] (4,6) [-0.41] (5,6) [-0.20] (6,6) [-0.40]
        };
        \end{axis}
    \end{tikzpicture}
    \caption{
    Pearson correlation matrix of the low-dimensional geometric features defined in Section~\ref{subsec:geometric_features}.
    Colors and cell annotations indicate the Pearson correlation coefficient $r$.
    }
    \label{fig:low_dim_feature_correlation}
\end{figure}

Figure~\ref{fig:low_dim_feature_correlation} shows the Pearson correlation matrix of the six low-dimensional geometric descriptors.
Moderate correlations occur between several features, which is expected because they represent related geometric properties.
In particular, the surface area $A$ and the bounding-box height $B_z$, which serves as a proxy for drawing depth, show a strong positive correlation.
Similarly, the normalized bounding-box ratios encode relationships between lateral dimensions and drawing depth.

These dependencies are expected and do not by themselves indicate problematic redundancy for the proposed learning framework.
The descriptor set is intentionally small and provides global geometric context rather than serving as a set of statistically independent predictors in a linear model.
Within the neural network architecture, partially redundant signals can be reweighted during training.
The correlation analysis therefore mainly illustrates physical relationships between descriptors.

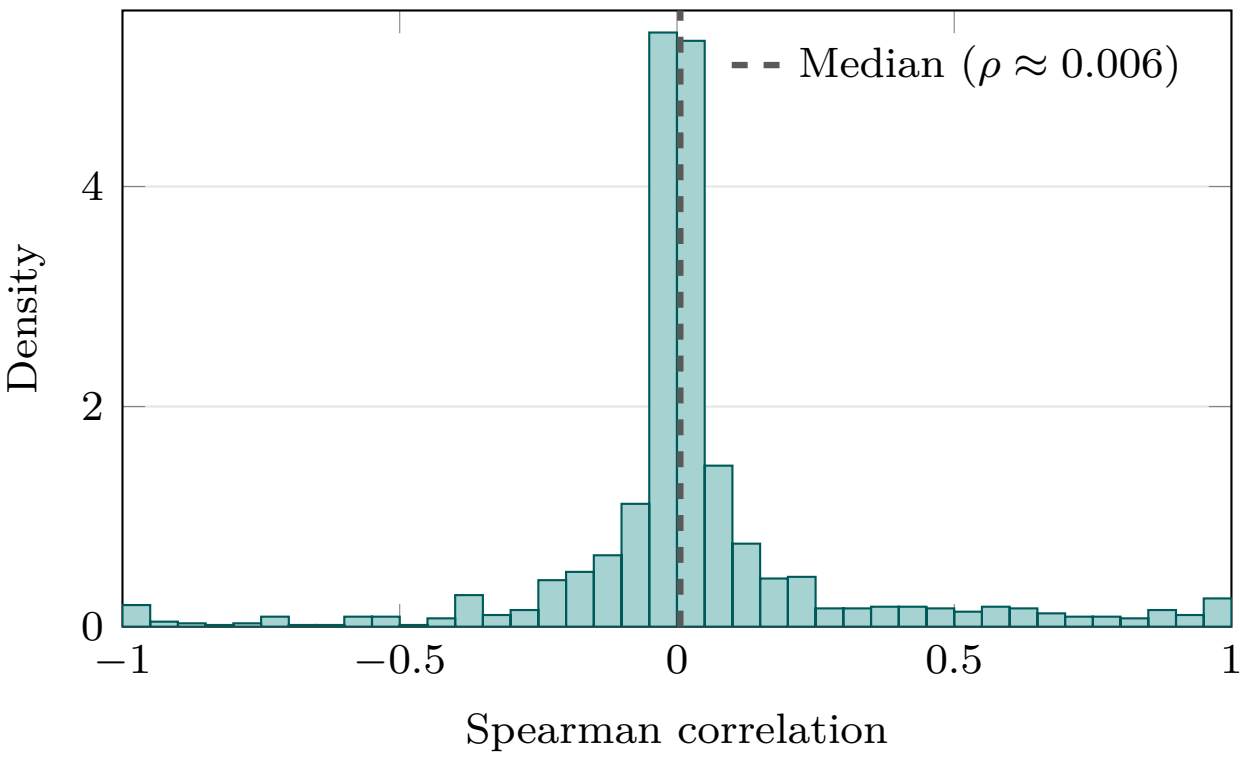
\begin{figure}[htbp]
    \centering
    \begin{tikzpicture}
    \begin{axis}[
        width=0.90\columnwidth,
        height=0.5\columnwidth,
        scale only axis,
        xlabel={Spearman correlation},
        ylabel={Density},
        xmin=-1,
        xmax=1,
        ymin=0,
        ymax=5.6,
        tick label style={font=\footnotesize},
        label style={font=\footnotesize},
        ymajorgrids=true,
        grid style={black!10},
        enlargelimits=false,
        legend style={
            font=\footnotesize,
            draw=none,
            fill=none,
            at={(0.98,0.98)},
            anchor=north east
        },
        legend image code/.code={
            \draw[#1] (0cm,0cm) -- (0.35cm,0cm);
        }
    ]

    \addplot[
        ybar interval,
        fill=teal!35,
        draw=teal!70!black,
        forget plot
    ] coordinates {
        (-1.00,0.196078)
        (-0.95,0.045249)
        (-0.90,0.030166)
        (-0.85,0.015083)
        (-0.80,0.030166)
        (-0.75,0.090498)
        (-0.70,0.015083)
        (-0.65,0.015083)
        (-0.60,0.090498)
        (-0.55,0.090498)
        (-0.50,0.015083)
        (-0.45,0.075415)
        (-0.40,0.286576)
        (-0.35,0.105581)
        (-0.30,0.150830)
        (-0.25,0.422323)
        (-0.20,0.497738)
        (-0.15,0.648567)
        (-0.10,1.116139)
        (-0.05,5.399698)
        (0.00,5.324284)
        (0.05,1.463047)
        (0.10,0.754148)
        (0.15,0.437406)
        (0.20,0.452489)
        (0.25,0.165913)
        (0.30,0.165913)
        (0.35,0.180995)
        (0.40,0.180995)
        (0.45,0.165913)
        (0.50,0.135747)
        (0.55,0.180995)
        (0.60,0.165913)
        (0.65,0.120664)
        (0.70,0.090498)
        (0.75,0.090498)
        (0.80,0.075415)
        (0.85,0.150830)
        (0.90,0.105581)
        (0.95,0.256410)
        (1.00,0)
    };

    \addplot[
        black!65,
        dashed,
        very thick,
        forget plot
    ] coordinates {
        (0.006,0)
        (0.006,5.6)
    };

    \addlegendimage{black!65,dashed,very thick}
    \addlegendentry{Median ($\rho \approx 0.006$)}

    \end{axis}
    \end{tikzpicture}
    \caption{
    Density distribution of pairwise Spearman correlations between normalized moment features.
    The vertical line indicates the median correlation coefficient.
    }
    \label{fig:invariant_moment_correlation_distribution}
\end{figure}

To analyze the correlation structure of the normalized moment features, which form a substantially larger descriptor set, we examine the distribution of pairwise Spearman correlations instead of visualizing the full correlation matrix.
As shown in Figure~\ref{fig:invariant_moment_correlation_distribution}, the distribution is strongly centered around zero with only a few extreme values.
This indicates that most moment descriptors exhibit weak pairwise monotonic association, suggesting limited pairwise redundancy under this correlation measure.

\begin{figure}[htbp]
    \centering
    \begin{tikzpicture}
    \begin{axis}[
       width=0.9\columnwidth,
        height=0.5\columnwidth,
        scale only axis,
        xlabel={Spearman correlation},
        ylabel={Density},
        xmin=-1,
        xmax=1,
        ymin=0,
        ymax=4.6,
        tick label style={font=\footnotesize},
        label style={font=\footnotesize},
        ymajorgrids=true,
        grid style={black!10},
        enlargelimits=false,
        legend style={
            font=\footnotesize,
            draw=none,
            fill=none,
            at={(0.98,0.98)},
            anchor=north east
        },
        legend image code/.code={
            \draw[#1] (0cm,0cm) -- (0.35cm,0cm);
        }
    ]

    \addplot[
        ybar interval,
        fill=teal!35,
        draw=teal!70!black,
        forget plot
    ] coordinates {
        (-1.00,0.000000)
        (-0.95,0.256410)
        (-0.90,0.064103)
        (-0.85,0.000000)
        (-0.80,0.128205)
        (-0.75,0.064103)
        (-0.70,0.000000)
        (-0.65,0.064103)
        (-0.60,0.128205)
        (-0.55,0.320513)
        (-0.50,0.384615)
        (-0.45,0.192308)
        (-0.40,0.384615)
        (-0.35,0.256410)
        (-0.30,0.320513)
        (-0.25,0.512821)
        (-0.20,0.641026)
        (-0.15,0.833333)
        (-0.10,1.025641)
        (-0.05,4.230769)
        (0.00,4.358974)
        (0.05,1.410256)
        (0.10,0.961538)
        (0.15,0.833333)
        (0.20,0.256410)
        (0.25,0.320513)
        (0.30,0.128205)
        (0.35,0.192308)
        (0.40,0.192308)
        (0.45,0.320513)
        (0.50,0.256410)
        (0.55,0.064103)
        (0.60,0.128205)
        (0.65,0.000000)
        (0.70,0.000000)
        (0.75,0.128205)
        (0.80,0.064103)
        (0.85,0.192308)
        (0.90,0.384615)
        (0.95,0.000000)
        (1.00,0)
    };

    \addplot[
        black!65,
        dashed,
        very thick,
        forget plot
    ] coordinates {
        (0.003,0)
        (0.003,4.6)
    };

    \addlegendimage{black!65,dashed,very thick}
    \addlegendentry{Median ($\rho \approx 0.003$)}

    \end{axis}
    \end{tikzpicture}
    \caption{
    Density distribution of Spearman correlations between normalized moment features and low-dimensional geometric features.
    The vertical line indicates the median correlation coefficient.
    }
    \label{fig:invariant_moment_low_dim_feature_correlation_distribution}
\end{figure}
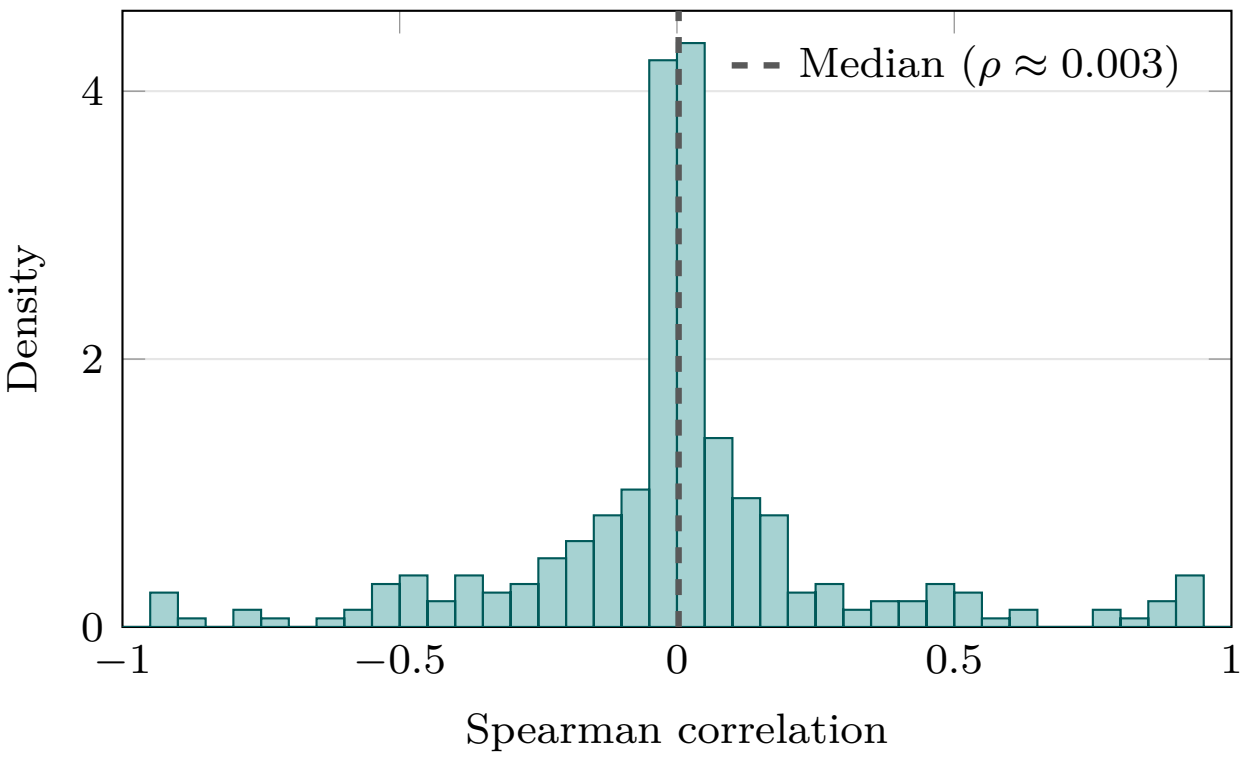

Correlations between normalized moment features and the low-dimensional geometric features are shown in Figure~\ref{fig:invariant_moment_low_dim_feature_correlation_distribution}.
The distribution is again concentrated around zero, suggesting limited pairwise redundancy between the two descriptor groups under this correlation measure.
While the low-dimensional descriptors describe coarse global properties such as scale and proportions, normalized moments encode higher-order spatial structure.
The observed correlations are therefore consistent with limited pairwise redundancy between the two descriptor groups under this analysis.

\subsection{Correlation Between Geometric Descriptors and Learned Representations}

In addition to descriptor--descriptor correlations, we analyze how the handcrafted global descriptors relate to the representations learned by the Drawability-GNN.
For this purpose, we extract the pooled graph embedding $\mathbf{h}_G$ before fusion with the handcrafted descriptor embedding and compute Spearman correlations between each descriptor and each embedding dimension.
This analysis provides a diagnostic of whether global geometric properties are reflected in the graph-based representation learned from local information associated with CAD faces.

We perform this analysis for both the face-wise and global prediction variants of the Drawability-GNN.
In the face-wise model, \(\mathbf{h}_G\) is analyzed as a pooled summary of the learned node embeddings rather than used as an input to the face-wise prediction head. In the global model, \(\mathbf{h}_G\) is fused with the descriptor embedding and used for part-level prediction.
Comparing both variants therefore indicates whether the relation between handcrafted descriptors and learned graph embeddings depends on the supervision granularity.

For each fold and random seed of the five-fold cross-validation experiments, embeddings are extracted from the checkpoint selected by the early-stopping criterion on the validation loss.
Spearman correlations are computed between all handcrafted descriptors and all embedding dimensions, and the resulting values are aggregated across folds and seeds.
This aggregation is interpreted as a robustness analysis over training realizations rather than as an increase in independent samples.

\begin{figure}[htbp]
    \centering
    \begin{tikzpicture}
    \begin{axis}[
        width=0.9\columnwidth,
        height=0.5\columnwidth,
        scale only axis,
        xlabel={Spearman correlation},
        ylabel={Density},
        xmin=-1,
        xmax=1,
        ymin=0,
        ymax=4.6,
        tick label style={font=\footnotesize},
        label style={font=\footnotesize},
        ymajorgrids=true,
        grid style={black!10},
        enlargelimits=false,
        legend style={
            font=\footnotesize,
            draw=none,
            fill=none,
            at={(0.98,0.98)},
            anchor=north east
        },
        legend image code/.code={
            \draw[#1] (0cm,0cm) rectangle (0.35cm,0.16cm);
        }
    ]

    \addplot[
        ybar interval,
        fill=teal!35,
        draw=teal!70!black,
        fill opacity=0.55
    ] coordinates {
        (-1.00,0.000000)
        (-0.95,0.000000)
        (-0.90,0.000000)
        (-0.85,0.000000)
        (-0.80,0.000482)
        (-0.75,0.002892)
        (-0.70,0.008917)
        (-0.65,0.017592)
        (-0.60,0.038076)
        (-0.55,0.065789)
        (-0.50,0.116879)
        (-0.45,0.152063)
        (-0.40,0.193754)
        (-0.35,0.278340)
        (-0.30,0.393532)
        (-0.25,0.527039)
        (-0.20,0.766098)
        (-0.15,1.125169)
        (-0.10,1.863794)
        (-0.05,4.237517)
        (0.00,4.200164)
        (0.05,1.867650)
        (0.10,1.085888)
        (0.15,0.761760)
        (0.20,0.587767)
        (0.25,0.481251)
        (0.30,0.381001)
        (0.35,0.272315)
        (0.40,0.212069)
        (0.45,0.166281)
        (0.50,0.100010)
        (0.55,0.050607)
        (0.60,0.025786)
        (0.65,0.013977)
        (0.70,0.004338)
        (0.75,0.001205)
        (0.80,0.000000)
        (0.85,0.000000)
        (0.90,0.000000)
        (0.95,0.000000)
        (1.00,0)
    };
    \addlegendentry{\shortstack[l]{Normalized\\moments}}

    \addplot[
        ybar interval,
        fill=purple!20,
        draw=purple!70!black,
        pattern=north east lines,
        pattern color=purple!70!black,
        fill opacity=0.55
    ] coordinates {
        (-1.00,0.000000)
        (-0.95,0.000000)
        (-0.90,0.000000)
        (-0.85,0.000000)
        (-0.80,0.004177)
        (-0.75,0.014620)
        (-0.70,0.016708)
        (-0.65,0.075188)
        (-0.60,0.127402)
        (-0.55,0.238095)
        (-0.50,0.367586)
        (-0.45,0.499165)
        (-0.40,0.697577)
        (-0.35,0.908521)
        (-0.30,1.052632)
        (-0.25,1.232247)
        (-0.20,1.217627)
        (-0.15,1.296992)
        (-0.10,1.234336)
        (-0.05,1.299081)
        (0.00,1.299081)
        (0.05,1.238513)
        (0.10,1.134085)
        (0.15,1.086048)
        (0.20,0.916876)
        (0.25,0.908521)
        (0.30,0.730994)
        (0.35,0.678780)
        (0.40,0.540936)
        (0.45,0.392648)
        (0.50,0.311195)
        (0.55,0.227652)
        (0.60,0.137845)
        (0.65,0.077277)
        (0.70,0.031328)
        (0.75,0.004177)
        (0.80,0.002089)
        (0.85,0.000000)
        (0.90,0.000000)
        (0.95,0.000000)
        (1.00,0)
    };
    \addlegendentry{\shortstack[l]{Low-dimensional\\geometric features}}

    \end{axis}
    \end{tikzpicture}
    \caption{
    Density distributions of Spearman correlations between handcrafted geometric descriptors and graph-embedding dimensions for the face-wise Drawability-GNN.
    Correlations are computed before fusion with the handcrafted descriptor embedding and aggregated across folds and random seeds.
    }
    \label{fig:feature_to_graph_embedding_spearman_distribution_face_wise_prediction}
\end{figure}
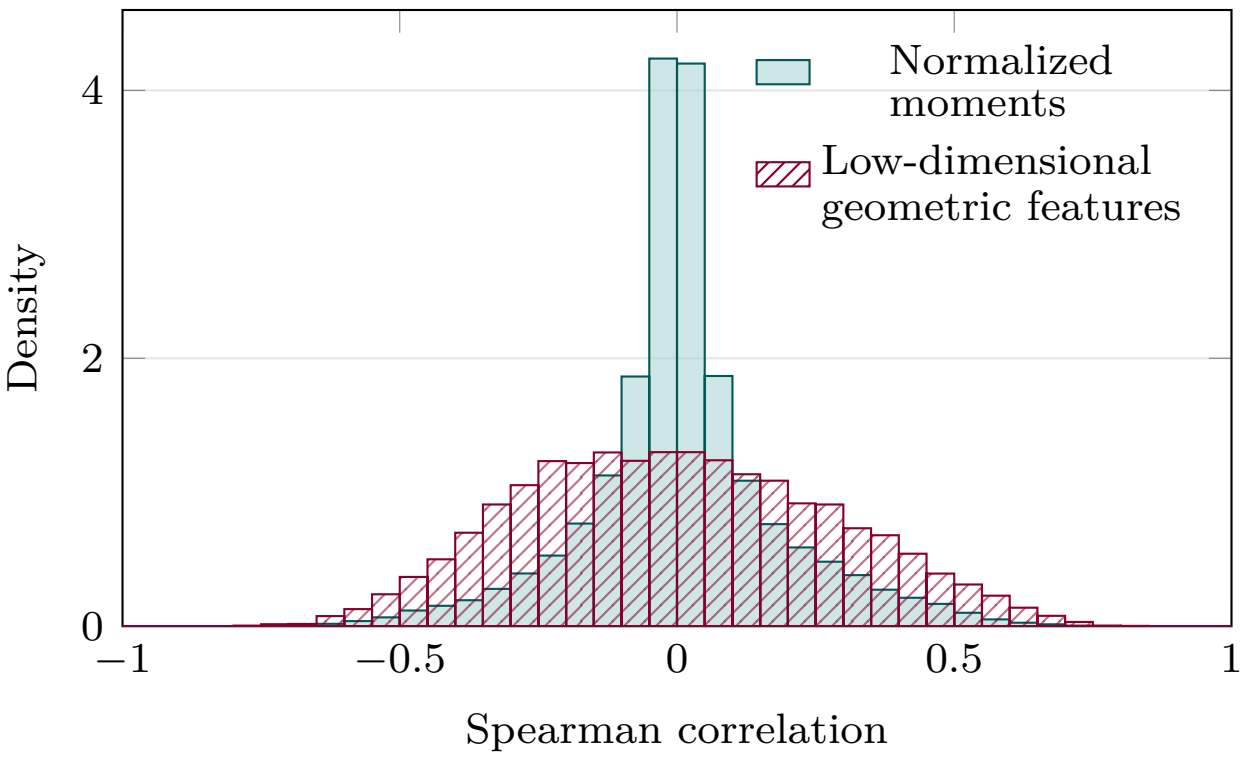

Figure~\ref{fig:feature_to_graph_embedding_spearman_distribution_face_wise_prediction} shows the correlation distribution for the face-wise Drawability-GNN.
Correlations with normalized moments are strongly concentrated around zero, indicating that most moment descriptors are only weakly associated with individual embedding dimensions.
Correlations with the low-dimensional geometric features are broader, suggesting that coarse global quantities such as scale, drawing depth, and proportions are more readily reflected in the pooled graph representation.

\begin{figure}[htbp]
    \centering
    \begin{tikzpicture}
    \begin{axis}[
        width=0.9\columnwidth,
        height=0.5\columnwidth,
        scale only axis,
        xlabel={Spearman correlation},
        ylabel={Density},
        xmin=-1,
        xmax=1,
        ymin=0,
        ymax=4.9,
        tick label style={font=\footnotesize},
        label style={font=\footnotesize},
        ymajorgrids=true,
        grid style={black!10},
        enlargelimits=false,
        legend style={
            font=\footnotesize,
            draw=none,
            fill=none,
            at={(0.98,0.98)},
            anchor=north east
        },
        legend image code/.code={
            \draw[#1] (0cm,0cm) rectangle (0.35cm,0.16cm);
        }
    ]

    \addplot[
    ybar interval,
    fill=teal!35,
    draw=teal!70!black,
    fill opacity=0.55
    ] coordinates {
        (-1.00,0.0)
        (-0.95,0.0)
        (-0.90,0.0)
        (-0.85,0.0)
        (-0.80,0.0)
        (-0.75,0.0)
        (-0.70,0.0017236285)
        (-0.65,0.0036934896)
        (-0.60,0.012557865)
        (-0.55,0.026839358)
        (-0.50,0.048754063)
        (-0.45,0.076085886)
        (-0.40,0.13419679)
        (-0.35,0.23810696)
        (-0.30,0.36713287)
        (-0.25,0.55697823)
        (-0.20,0.83571358)
        (-0.15,1.1668965)
        (-0.10,2.0156604)
        (-0.05,4.7128927)
        (0.00,4.6730031)
        (0.05,1.9169211)
        (0.10,1.1331626)
        (0.15,0.73131094)
        (0.20,0.49024919)
        (0.25,0.32625825)
        (0.30,0.22062445)
        (0.35,0.1319807)
        (0.40,0.081256771)
        (0.45,0.051955087)
        (0.50,0.025854427)
        (0.55,0.011572934)
        (0.60,0.0056633507)
        (0.65,0.0029547917)
        (0.70,0.0)
        (0.75,0.0)
        (0.80,0.0)
        (0.85,0.0)
        (0.90,0.0)
        (0.95,0.0)
        (1.00,0)
    };
    \addlegendentry{\shortstack[l]{Normalized\\moments}}

    \addplot[
        ybar interval,
        fill=purple!20,
        draw=purple!70!black,
        pattern=north east lines,
        pattern color=purple!70!black,
        fill opacity=0.55
    ] coordinates {
        (-1.00,0.0)
        (-0.95,0.0)
        (-0.90,0.0)
        (-0.85,0.0)
        (-0.80,0.0)
        (-0.75,0.0)
        (-0.70,0.010670081)
        (-0.65,0.014938114)
        (-0.60,0.046948357)
        (-0.55,0.081092616)
        (-0.50,0.1579172)
        (-0.45,0.34357661)
        (-0.40,0.46308152)
        (-0.35,0.71916347)
        (-0.30,0.95603927)
        (-0.25,1.188647)
        (-0.20,1.3508323)
        (-0.15,1.446863)
        (-0.10,1.5599659)
        (-0.05,1.6922749)
        (0.00,1.7755015)
        (0.05,1.6090482)
        (0.10,1.442595)
        (0.15,1.2974819)
        (0.20,1.1182245)
        (0.25,0.89842083)
        (0.30,0.66794708)
        (0.35,0.4737516)
        (0.40,0.28595817)
        (0.45,0.17925736)
        (0.50,0.10670081)
        (0.55,0.057618438)
        (0.60,0.042680324)
        (0.65,0.012804097)
        (0.70,0.0)
        (0.75,0.0)
        (0.80,0.0)
        (0.85,0.0)
        (0.90,0.0)
        (0.95,0.0)
        (1.00,0)
    };
    \addlegendentry{\shortstack[l]{Low-dimensional\\geometric features}}

    \end{axis}
    \end{tikzpicture}
    \caption{
    Density distributions of Spearman correlations between handcrafted geometric descriptors and graph-embedding dimensions for the global Drawability-GNN.
    Correlations are computed before fusion with the handcrafted descriptor embedding and aggregated across folds and random seeds.
    }
    \label{fig:feature_to_graph_embedding_spearman_distribution_global_prediction}
\end{figure}
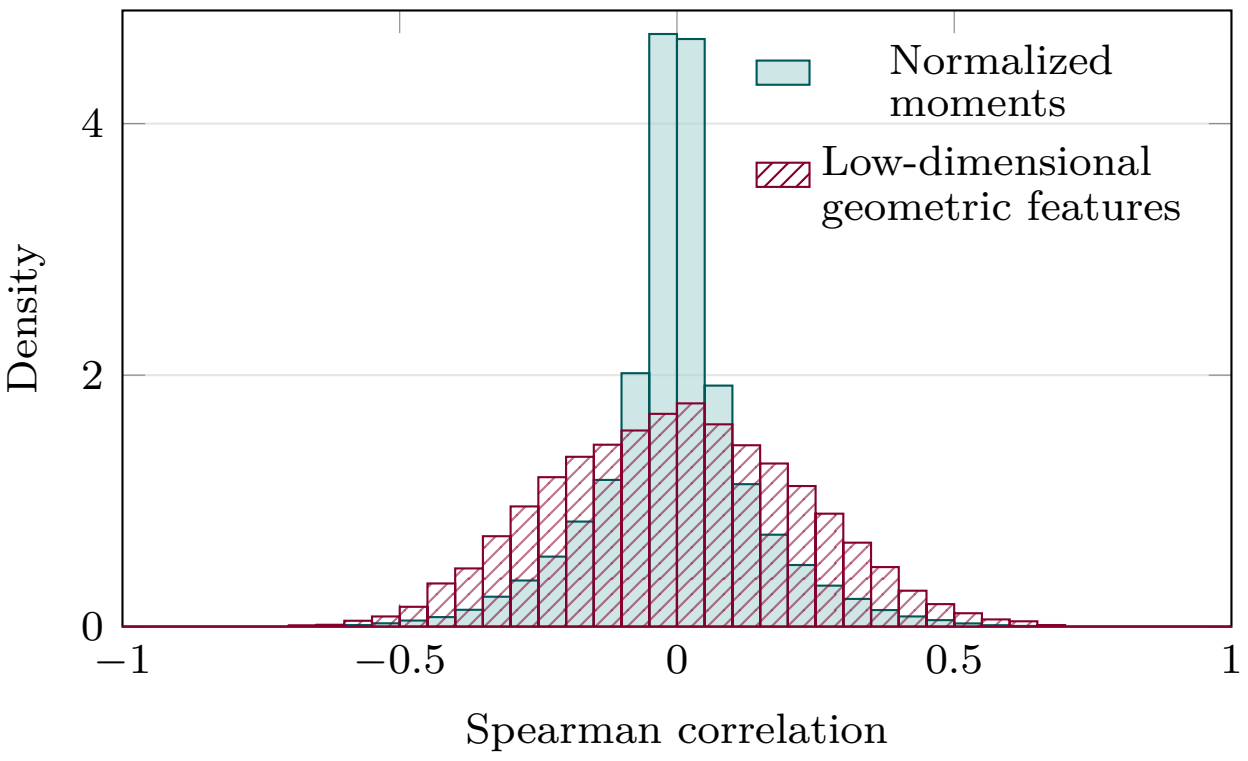

Figure~\ref{fig:feature_to_graph_embedding_spearman_distribution_global_prediction} shows the corresponding correlation distribution for the global Drawability-GNN.
The same qualitative pattern is observed: correlations with normalized moments remain concentrated around zero, whereas correlations with low-dimensional geometric features are broader.
Compared with the face-wise model, the global prediction model shows a slightly stronger concentration around zero, especially for normalized moments.

This suggests that the graph embedding learned under global supervision does not simply reproduce the handcrafted descriptors.
At the same time, the presence of moderate correlations for some embedding dimensions indicates that selected global geometric properties can emerge from aggregated local face features.
Overall, the near-zero-centered distributions suggest that the learned graph embedding does not simply duplicate the handcrafted descriptors under this correlation analysis, which is consistent with the use of explicit descriptor fusion.

\FloatBarrier

\section{Training and Evaluation Details}
\label{app:training_details}

This appendix summarizes the implementation and training configuration used for all experiments.
The cross-validation protocol and data-splitting strategy are described in Section~\ref{subsec:learning_task}.

\subsection{Implementation}

All models are implemented in PyTorch~\citep{paszke2019} using PyTorch Geometric~\citep{fey2019, fey2025} for graph-based learning.
All experiments are conducted on a single NVIDIA RTX 4000 Ada Generation GPU.

The UV-Net baseline is adapted from the original implementation of \citet{jayaraman2021}\footnote{\url{https://github.com/AutodeskAILab/UV-Net}}.
The task-specific classification heads are replaced with scalar regression heads.
In addition, the graph backend is re-implemented in PyTorch Geometric instead of the original Deep Graph Library (DGL)~\citep{wang2020} implementation to ensure consistency with the proposed model.
Unless otherwise stated, architectural hyperparameters follow the original UV-Net configuration.

\subsection{Training Configuration}

Models are trained on the normalized labels described in Section~\ref{subsec:drawability_measure}.
The normalization statistics are computed on the training set of each split and then applied to the corresponding validation and test sets.
For evaluation, predictions and targets are inverse-transformed to the original drawability scale prior to computing performance metrics.

Training is performed using the configuration summarized in Table~\ref{tab:training_configuration}.

\begin{table}[htbp]
    \centering
    \caption{Training configuration used for all model architectures and regression formulations.}
    \label{tab:training_configuration}
    \begin{threeparttable}
    \FitTable{%
\begin{tabular}{ll}
        \hline
        \textbf{Parameter} & \textbf{Value} \\
        \hline
        Loss function & Mean squared error (MSE) \\
        Optimizer & AdamW\tnote{a}\\
        Initial learning rate & $10^{-3}$ \\
        Weight decay & $4 \times 10^{-3}$ \\
        Learning-rate scheduler & ReduceLROnPlateau \\
        Scheduler factor & $0.5$ \\
        Scheduler patience & 25 epochs \\
        Maximum epochs & 500 \\
        Early stopping patience & 50 epochs \\
        Batch size & 64 \\
        Dropout probability\tnote{b} & $0.3$ \\
        \hline
    \end{tabular}
}
    \begin{tablenotes}
        \footnotesize
        \item[a] \citep{loshchilov2019} 
        \item[b] Dropout is applied in the Drawability-GNN prediction heads.
    \end{tablenotes}
    \end{threeparttable}
\end{table}

\par\noindent\begin{minipage}{\columnwidth}
\section{Mixed-Class Loss Curves}
\label{app:mixed_class_loss}

Figure~\ref{fig:loss_mixed_class} shows representative mixed-class training and validation loss curves for UV-Net and Drawability-GNN. The curves report mean squared error on normalized targets for the global and face-wise regression formulations. For both architectures, the validation losses broadly follow the training losses without a sustained late-epoch increase, suggesting no pronounced overfitting in the displayed runs.

\begin{inlinefigure}
    \centering

    \begin{minipage}[t]{0.90\linewidth}
        \centering
        \def\svgwidth{\linewidth}
        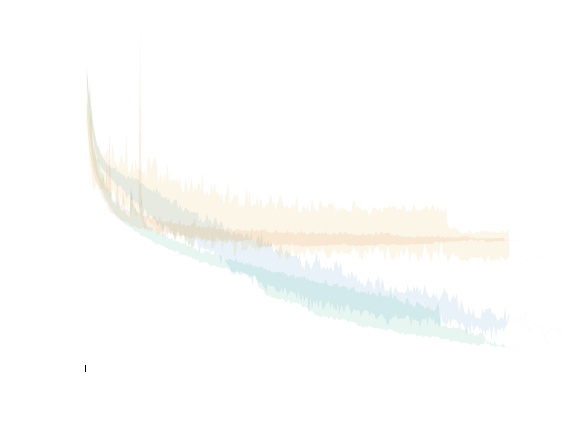

        \vspace{-0.3em}
        \footnotesize (a) UV-Net
    \end{minipage}

    \vspace{0.7em}

    \begin{minipage}[t]{0.90\linewidth}
        \centering
        \def\svgwidth{\linewidth}
        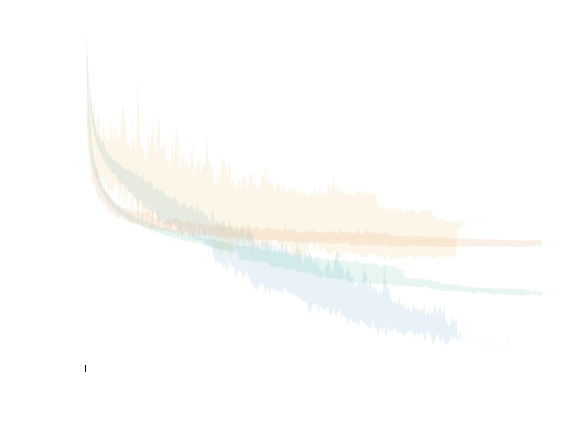

        \vspace{-0.3em}
        \footnotesize (b) Drawability-GNN
    \end{minipage}

    \caption{Representative mixed-class training and validation loss curves for the two model architectures. Loss values correspond to mean squared error on normalized targets. Shaded bands indicate variability across runs.}
    \label{fig:loss_mixed_class}
\end{inlinefigure}

\end{minipage}\par\medskip

\par\noindent\begin{minipage}{\columnwidth}
\section{Additional Dataset-Size Ablation Results}
\label{app:dataset_size_ablation}

Figure~\ref{fig:dataset_size_ablation_r2} reports the dataset-size ablation in terms of $R^2$.
It complements the RMSE analysis in Fig.~\ref{fig:dataset_size_ablation_rmse} by showing the same overall trend.

\begin{inlinefigure}
\centering

\pgfplotsset{
    datasetaxis/.style={
        scale only axis,
        width=0.74\linewidth,
        height=2.65cm,
        xmin=12,
        xmax=103,
        xtick={15,30,45,60,75,90,100},
        tick align=outside,
        tick style={black},
        axis line style={black},
        ymajorgrids=true,
        xmajorgrids=false,
        grid style={black!12},
        tick label style={font=\footnotesize},
        label style={font=\footnotesize},
        every axis plot/.append style={semithick},
    },
    dgnnstyle/.style={
        draw=orange!90!black,
        mark=square*,
        mark size=1.8pt,
        solid,
        mark options={
            fill=orange!90!black,
            draw=orange!90!black
        },
        error bars/y dir=both,
        error bars/y explicit,
        error bars/error bar style={
            draw=orange!90!black,
            semithick
        },
        error bars/error mark options={
            draw=orange!90!black,
            semithick,
            rotate=90,
            mark size=1.7pt
        },
    },
    uvnetstyle/.style={
        draw=blue!75!black,
        mark=*,
        mark size=1.8pt,
        solid,
        mark options={
            fill=blue!75!black,
            draw=blue!75!black
        },
        error bars/y dir=both,
        error bars/y explicit,
        error bars/error bar style={
            draw=blue!75!black,
            semithick
        },
        error bars/error mark options={
            draw=blue!75!black,
            semithick,
            rotate=90,
            mark size=1.7pt
        },
    },
}

\begin{tikzpicture}

\begin{groupplot}[
    group style={
        group size=1 by 2,
        vertical sep=0.75cm,
        x descriptions at=edge bottom,
    },
    datasetaxis,
    xlabel={Dataset size (\%)},
    legend columns=2,
    legend style={
        at={(0.5,1.18)},
        anchor=south,
        draw=none,
        font=\footnotesize,
        /tikz/every even column/.append style={
            column sep=1.0em
        },
    },
]

\nextgroupplot[
    ylabel={$R^2$},
    ymin=0.73,
    ymax=0.91,
    ytick={0.74,0.78,0.82,0.86,0.90},
]

\addplot[dgnnstyle]
coordinates {
    (15,0.878) +- (0,0.022)
    (30,0.840) +- (0,0.031)
    (45,0.779) +- (0,0.016)
    (60,0.793) +- (0,0.017)
    (75,0.828) +- (0,0.017)
    (90,0.863) +- (0,0.016)
    (100,0.871) +- (0,0.005)
};
\addlegendentry{Drawability-GNN}

\addplot[uvnetstyle]
coordinates {
    (15,0.835) +- (0,0.024)
    (30,0.838) +- (0,0.032)
    (45,0.781) +- (0,0.024)
    (60,0.797) +- (0,0.014)
    (75,0.838) +- (0,0.013)
    (90,0.862) +- (0,0.011)
    (100,0.869) +- (0,0.010)
};
\addlegendentry{UV-Net}

\nextgroupplot[
    ylabel={$R^2$},
    ymin=0.73,
    ymax=0.91,
    ytick={0.74,0.78,0.82,0.86,0.90},
]

\addplot[dgnnstyle]
coordinates {
    (15,0.824) +- (0,0.004)
    (30,0.860) +- (0,0.002)
    (45,0.876) +- (0,0.002)
    (60,0.884) +- (0,0.001)
    (75,0.891) +- (0,0.002)
    (90,0.897) +- (0,0.001)
    (100,0.900) +- (0,0.001)
};

\addplot[uvnetstyle]
coordinates {
    (15,0.747) +- (0,0.011)
    (30,0.813) +- (0,0.003)
    (45,0.848) +- (0,0.002)
    (60,0.863) +- (0,0.003)
    (75,0.875) +- (0,0.002)
    (90,0.885) +- (0,0.001)
    (100,0.889) +- (0,0.001)
};

\end{groupplot}

\node[
    anchor=south,
    font=\footnotesize
] at ([yshift=2pt]group c1r1.north) {(a) Global};

\node[
    anchor=south,
    font=\footnotesize
] at ([yshift=2pt]group c1r2.north) {(b) Face-wise};

\end{tikzpicture}

\caption{
Effect of training-set size on validation $R^2$ for
(a) global and (b) face-wise prediction.
This appendix figure complements
Fig.~\ref{fig:dataset_size_ablation_rmse} and reports the same runs and sampled
training subsets using the coefficient of determination.
Points show the mean over five cross-validation folds and five random
seeds; error bars indicate one standard deviation.
}
\label{fig:dataset_size_ablation_r2}

\end{inlinefigure}

\end{minipage}\par\medskip

\par\noindent\begin{minipage}{\columnwidth}
\section{Additional Multi-Task Weighting Results}
\label{app:lambda_sweep}

Figure~\ref{fig:lambda_sweep_r2} complements the RMSE analysis in Fig.~\ref{fig:lambda_sweep_rmse} by reporting the same multi-task weighting study in terms of $R^2$.

\begin{inlinefigure}
\centering

\pgfplotsset{
    lambdaaxis/.style={
        scale only axis,
        width=0.74\linewidth,
        height=2.65cm,
        xmin=0.08,
        xmax=0.92,
        xtick={0.1,0.2,0.3,0.4,0.5,0.6,0.7,0.8,0.9},
        tick align=outside,
        tick style={black},
        axis line style={black},
        ymajorgrids=true,
        xmajorgrids=false,
        grid style={black!12},
        tick label style={font=\footnotesize},
        label style={font=\footnotesize},
        every axis plot/.append style={semithick},
    },
    dgnnstyle/.style={
        draw=orange!90!black,
        mark=square*,
        mark size=1.8pt,
        solid,
        mark options={
            fill=orange!90!black,
            draw=orange!90!black
        },
        error bars/y dir=both,
        error bars/y explicit,
        error bars/error bar style={
            draw=orange!90!black,
            semithick
        },
        error bars/error mark options={
            draw=orange!90!black,
            semithick,
            rotate=90,
            mark size=1.7pt
        },
    },
    uvnetstyle/.style={
        draw=blue!75!black,
        mark=*,
        mark size=1.8pt,
        solid,
        mark options={
            fill=blue!75!black,
            draw=blue!75!black
        },
        error bars/y dir=both,
        error bars/y explicit,
        error bars/error bar style={
            draw=blue!75!black,
            semithick
        },
        error bars/error mark options={
            draw=blue!75!black,
            semithick,
            rotate=90,
            mark size=1.7pt
        },
    },
}

\begin{tikzpicture}

\begin{groupplot}[
    group style={
        group size=1 by 2,
        vertical sep=0.75cm,
        x descriptions at=edge bottom,
    },
    lambdaaxis,
    xlabel={Multi-task weighting parameter $\lambda$},
    legend columns=2,
    legend style={
        at={(0.5,1.18)},
        anchor=south,
        draw=none,
        font=\footnotesize,
        /tikz/every even column/.append style={
            column sep=1.0em
        },
    },
]

\nextgroupplot[
    ylabel={$R^2$},
    ymin=0.86,
    ymax=0.895,
    ytick={0.86,0.87,0.88,0.89},
]

\addplot[dgnnstyle]
coordinates {
    (0.1,0.877) +- (0,0.009)
    (0.2,0.880) +- (0,0.007)
    (0.3,0.877) +- (0,0.003)
    (0.4,0.876) +- (0,0.007)
    (0.5,0.880) +- (0,0.010)
    (0.6,0.879) +- (0,0.003)
    (0.7,0.884) +- (0,0.002)
    (0.8,0.882) +- (0,0.004)
    (0.9,0.877) +- (0,0.006)
};
\addlegendentry{Drawability-GNN}

\addplot[uvnetstyle]
coordinates {
    (0.1,0.878) +- (0,0.004)
    (0.2,0.881) +- (0,0.004)
    (0.3,0.882) +- (0,0.006)
    (0.4,0.884) +- (0,0.002)
    (0.5,0.886) +- (0,0.004)
    (0.6,0.887) +- (0,0.004)
    (0.7,0.887) +- (0,0.002)
    (0.8,0.887) +- (0,0.003)
    (0.9,0.883) +- (0,0.003)
};
\addlegendentry{UV-Net}

\nextgroupplot[
    ylabel={$R^2$},
    ymin=0.81,
    ymax=0.91,
    ytick={0.82,0.84,0.86,0.88,0.90},
]

\addplot[dgnnstyle]
coordinates {
    (0.1,0.870) +- (0,0.001)
    (0.2,0.882) +- (0,0.002)
    (0.3,0.889) +- (0,0.002)
    (0.4,0.893) +- (0,0.001)
    (0.5,0.896) +- (0,0.002)
    (0.6,0.897) +- (0,0.001)
    (0.7,0.898) +- (0,0.001)
    (0.8,0.899) +- (0,0.001)
    (0.9,0.901) +- (0,0.001)
};

\addplot[uvnetstyle]
coordinates {
    (0.1,0.829) +- (0,0.009)
    (0.2,0.866) +- (0,0.004)
    (0.3,0.875) +- (0,0.006)
    (0.4,0.882) +- (0,0.002)
    (0.5,0.886) +- (0,0.001)
    (0.6,0.887) +- (0,0.002)
    (0.7,0.888) +- (0,0.001)
    (0.8,0.890) +- (0,0.002)
    (0.9,0.891) +- (0,0.001)
};

\end{groupplot}

\node[
    anchor=south,
    font=\footnotesize
] at ([yshift=2pt]group c1r1.north) {(a) Global};

\node[
    anchor=south,
    font=\footnotesize
] at ([yshift=2pt]group c1r2.north) {(b) Face-wise};

\end{tikzpicture}

\caption{
Effect of the multi-task weighting parameter $\lambda$ on mixed-class
validation $R^2$ for (a) global and (b) face-wise prediction.
This appendix figure complements Fig.~\ref{fig:lambda_sweep_rmse}
and reports the same $\lambda$-sweep and runs using the coefficient of determination.
Points show the mean over five cross-validation folds and five random
seeds; error bars indicate one standard deviation.
}
\label{fig:lambda_sweep_r2}

\end{inlinefigure}
\end{minipage}\par\medskip

\clearpage
\onecolumn
\section{Global Geometric Feature Distributions}
\label{app:feature_distributions}

Figure~\ref{fig:feature_distributions} shows the normalized distributions of the global geometric descriptors used as input to the Drawability-GNN. The preprocessing steps are described in Section~\ref{subsec:geometric_features} and Section~\ref{subsec:geometric_moments}.

\begin{inlinefigure}
    \centering
    \includegraphics[width=\linewidth,height=0.78\textheight,keepaspectratio]{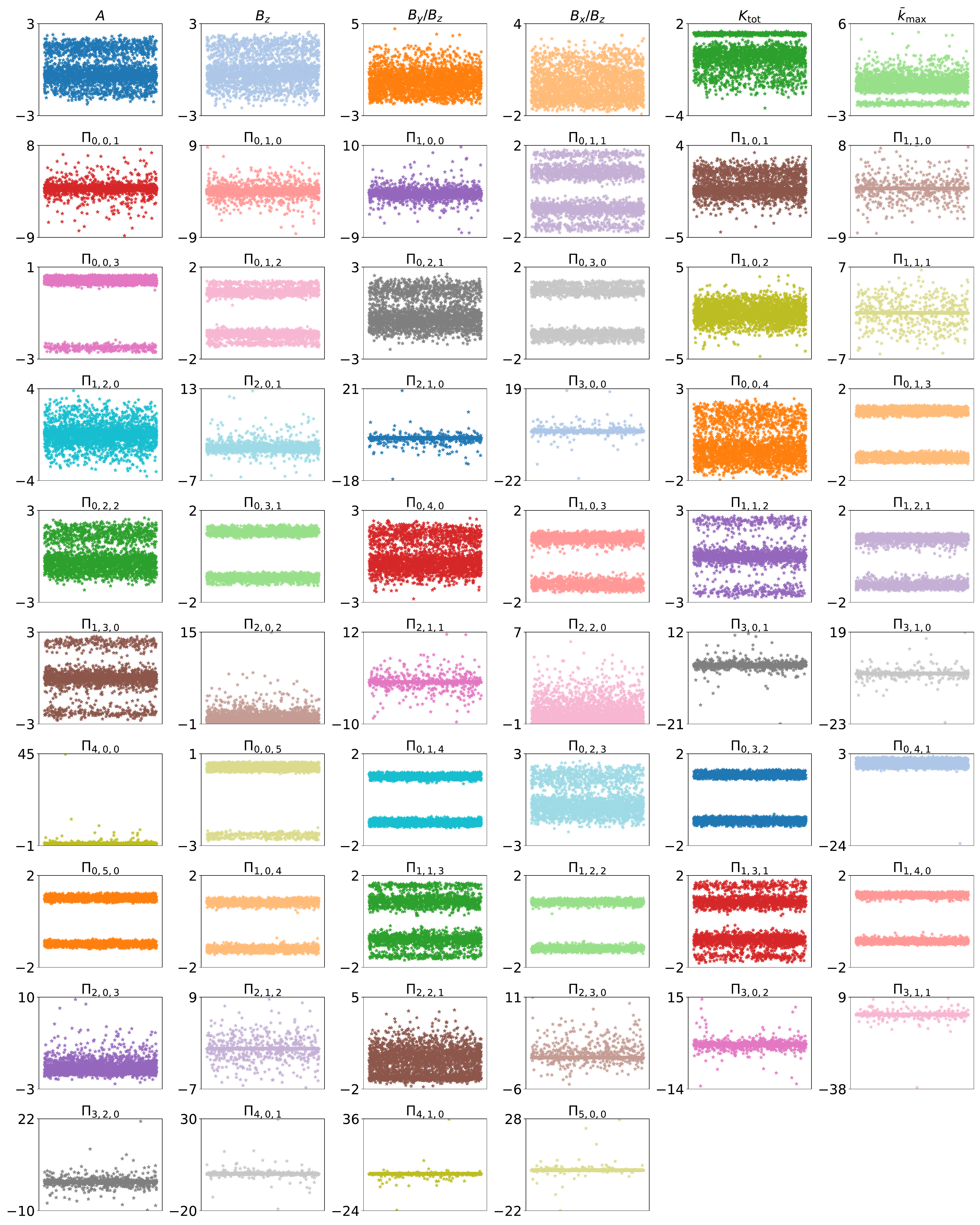}
    \caption{
    Normalized distributions of the global geometric descriptors used as model input.
    The figure includes the low-dimensional geometric features and normalized moment features described in Sections~\ref{subsec:geometric_features} and~\ref{subsec:geometric_moments}.
    For visualization, normalization is computed over the full valid dataset. During model training, all scaling parameters are estimated on the training set of each split.
    The horizontal axis represents random jitter and has no physical meaning.
    }
    \label{fig:feature_distributions}
\end{inlinefigure}


\clearpage
\twocolumn

\section*{CRediT authorship contribution statement}
\textbf{Philipp Stocker:} Conceptualization, Methodology, Data curation, Software, Formal analysis, Investigation, Validation, Visualization, Writing -- Original Draft, Writing -- Review \& Editing.
\textbf{Tobias Lehrer:} Writing -- Review \& Editing, Software.
\textbf{Fabian Duddeck:} Writing -- Review \& Editing, Supervision.
\textbf{Marcus Wagner:} Writing -- Review \& Editing, Supervision.

\section*{Declaration of interests}
The authors declare that they have no known competing financial interests or personal relationships that could have appeared to influence the work reported in this paper.

\section*{Declaration of generative AI and AI-assisted technologies in the manuscript preparation process}
During the preparation of this work, the authors used ChatGPT (OpenAI) in order to assist with improving phrasing and generating initial drafts for specific sections. After using this tool, the authors reviewed and edited the content as needed and take full responsibility for the content of the published article.

\section*{Funding}
This research did not receive any specific grant from funding agencies in the public, commercial, or not-for-profit sectors.

\section*{Data availability}
The data supporting the findings of this study are available from the corresponding author upon request.

\section*{Acknowledgments}
Open Access funding enabled and organized by Projekt DEAL.

\bibliographystyle{elsarticle-num-names}

\bibliography{bib_ref}

\end{document}

%% file: uchannel_samples_imagegrid.pdf_tex
\begingroup%
  \makeatletter%
  \providecommand\color[2][]{%
    \errmessage{(Inkscape) Color is used for the text in Inkscape, but the package 'color.sty' is not loaded}%
    \renewcommand\color[2][]{}%
  }%
  \providecommand\transparent[1]{%
    \errmessage{(Inkscape) Transparency is used (non-zero) for the text in Inkscape, but the package 'transparent.sty' is not loaded}%
    \renewcommand\transparent[1]{}%
  }%
  \providecommand\rotatebox[2]{#2}%
  \newcommand*\fsize{\dimexpr\f@size pt\relax}%
  \newcommand*\lineheight[1]{\fontsize{\fsize}{#1\fsize}\selectfont}%
  \ifx\svgwidth\undefined%
    \setlength{\unitlength}{1397.24147046bp}%
    \ifx\svgscale\undefined%
      \relax%
    \else%
      \setlength{\unitlength}{\unitlength * \real{\svgscale}}%
    \fi%
  \else%
    \setlength{\unitlength}{\svgwidth}%
  \fi%
  \global\let\svgwidth\undefined%
  \global\let\svgscale\undefined%
  \makeatother%
  \begin{picture}(1,0.71640491)%
    \lineheight{1}%
    \setlength\tabcolsep{0pt}%
    \put(0,0){\includegraphics[width=\unitlength,page=1]{uchannel_samples_imagegrid.pdf}}%
    \put(0.25905413,0.6912487){\color[rgb]{0,0,0}\makebox(0,0)[t]{\lineheight{1.25}\smash{\begin{tabular}[t]{c}\footnotesize \textit{U-Channel-1}\end{tabular}}}}%
    \put(0.74111872,0.69144792){\color[rgb]{0,0,0}\makebox(0,0)[t]{\lineheight{1.25}\smash{\begin{tabular}[t]{c}\footnotesize \textit{U-Channel-2}\end{tabular}}}}%
    \put(0.25916707,0.32497409){\color[rgb]{0,0,0}\makebox(0,0)[t]{\lineheight{1.25}\smash{\begin{tabular}[t]{c}\footnotesize \textit{U-Channel-3}\end{tabular}}}}%
    \put(0.74200326,0.32485767){\color[rgb]{0,0,0}\makebox(0,0)[t]{\lineheight{1.25}\smash{\begin{tabular}[t]{c}\footnotesize \textit{U-Channel-4}\end{tabular}}}}%
  \end{picture}%
\endgroup%

%% file: deep_drawing_schematic.pdf_tex
\begingroup%
  \makeatletter%
  \providecommand\color[2][]{%
    \errmessage{(Inkscape) Color is used for the text in Inkscape, but the package 'color.sty' is not loaded}%
    \renewcommand\color[2][]{}%
  }%
  \providecommand\transparent[1]{%
    \errmessage{(Inkscape) Transparency is used (non-zero) for the text in Inkscape, but the package 'transparent.sty' is not loaded}%
    \renewcommand\transparent[1]{}%
  }%
  \providecommand\rotatebox[2]{#2}%
  \newcommand*\fsize{\dimexpr\f@size pt\relax}%
  \newcommand*\lineheight[1]{\fontsize{\fsize}{#1\fsize}\selectfont}%
  \ifx\svgwidth\undefined%
    \setlength{\unitlength}{137.77385321bp}%
    \ifx\svgscale\undefined%
      \relax%
    \else%
      \setlength{\unitlength}{\unitlength * \real{\svgscale}}%
    \fi%
  \else%
    \setlength{\unitlength}{\svgwidth}%
  \fi%
  \global\let\svgwidth\undefined%
  \global\let\svgscale\undefined%
  \makeatother%
  \begin{picture}(1,0.7087785)%
    \lineheight{1}%
    \setlength\tabcolsep{0pt}%
    \put(0,0){\includegraphics[width=\unitlength,page=1]{deep_drawing_schematic.pdf}}%
    \put(0.16262626,0.34402104){\color[rgb]{0,0,0}\makebox(0,0)[lt]{\lineheight{1.25}\smash{\begin{tabular}[t]{l}3\end{tabular}}}}%
    \put(0.41466274,0.52806908){\color[rgb]{0,0,0}\makebox(0,0)[lt]{\lineheight{1.25}\smash{\begin{tabular}[t]{l}1\end{tabular}}}}%
    \put(0.40800459,0.1598871){\color[rgb]{0,0,0}\makebox(0,0)[lt]{\lineheight{1.25}\smash{\begin{tabular}[t]{l}4\end{tabular}}}}%
    \put(0.16222565,0.12099074){\color[rgb]{0,0,0}\makebox(0,0)[lt]{\lineheight{1.25}\smash{\begin{tabular}[t]{l}2\end{tabular}}}}%
  \end{picture}%
\endgroup%

%% file: formed_blank_side_by_side.pdf_tex
\begingroup%
  \makeatletter%
  \providecommand\color[2][]{%
    \errmessage{(Inkscape) Color is used for the text in Inkscape, but the package 'color.sty' is not loaded}%
    \renewcommand\color[2][]{}%
  }%
  \providecommand\transparent[1]{%
    \errmessage{(Inkscape) Transparency is used (non-zero) for the text in Inkscape, but the package 'transparent.sty' is not loaded}%
    \renewcommand\transparent[1]{}%
  }%
  \providecommand\rotatebox[2]{#2}%
  \newcommand*\fsize{\dimexpr\f@size pt\relax}%
  \newcommand*\lineheight[1]{\fontsize{\fsize}{#1\fsize}\selectfont}%
  \ifx\svgwidth\undefined%
    \setlength{\unitlength}{3189.17914924bp}%
    \ifx\svgscale\undefined%
      \relax%
    \else%
      \setlength{\unitlength}{\unitlength * \real{\svgscale}}%
    \fi%
  \else%
    \setlength{\unitlength}{\svgwidth}%
  \fi%
  \global\let\svgwidth\undefined%
  \global\let\svgscale\undefined%
  \makeatother%
  \begin{picture}(1,0.37359872)%
    \lineheight{1}%
    \setlength\tabcolsep{0pt}%
    \put(0,0){\includegraphics[width=\unitlength,page=1]{formed_blank_side_by_side.pdf}}%
  \end{picture}%
\endgroup%

%% file: face_ambiguity.pdf_tex
\begingroup%
  \makeatletter%
  \providecommand\color[2][]{%
    \errmessage{(Inkscape) Color is used for the text in Inkscape, but the package 'color.sty' is not loaded}%
    \renewcommand\color[2][]{}%
  }%
  \providecommand\transparent[1]{%
    \errmessage{(Inkscape) Transparency is used (non-zero) for the text in Inkscape, but the package 'transparent.sty' is not loaded}%
    \renewcommand\transparent[1]{}%
  }%
  \providecommand\rotatebox[2]{#2}%
  \newcommand*\fsize{\dimexpr\f@size pt\relax}%
  \newcommand*\lineheight[1]{\fontsize{\fsize}{#1\fsize}\selectfont}%
  \ifx\svgwidth\undefined%
    \setlength{\unitlength}{2877.43940699bp}%
    \ifx\svgscale\undefined%
      \relax%
    \else%
      \setlength{\unitlength}{\unitlength * \real{\svgscale}}%
    \fi%
  \else%
    \setlength{\unitlength}{\svgwidth}%
  \fi%
  \global\let\svgwidth\undefined%
  \global\let\svgscale\undefined%
  \makeatother%
  \begin{picture}(1,0.4074745)%
    \lineheight{1}%
    \setlength\tabcolsep{0pt}%
    \put(0,0){\includegraphics[width=\unitlength,page=1]{face_ambiguity.pdf}}%
    \put(0.15714678,0.02852751){\color[rgb]{0,0,0}\makebox(0,0)[t]{\lineheight{1.25}\smash{\begin{tabular}[t]{c}$|V| = 1$\\$|E| = 0$\end{tabular}}}}%
    \put(0.50256393,0.02852751){\color[rgb]{0,0,0}\makebox(0,0)[t]{\lineheight{1.25}\smash{\begin{tabular}[t]{c}$|V| = 5$\\$|E| = 4$\end{tabular}}}}%
    \put(0.86374393,0.02852799){\color[rgb]{0,0,0}\makebox(0,0)[t]{\lineheight{1.25}\smash{\begin{tabular}[t]{c}$|V| = 10$\\$|E| = 13$\end{tabular}}}}%
    \put(0,0){\includegraphics[width=\unitlength,page=2]{face_ambiguity.pdf}}%
  \end{picture}%
\endgroup%

%% file: architecture_regression_heads.pdf_tex
\begingroup%
  \makeatletter%
  \providecommand\color[2][]{%
    \errmessage{(Inkscape) Color is used for the text in Inkscape, but the package 'color.sty' is not loaded}%
    \renewcommand\color[2][]{}%
  }%
  \providecommand\transparent[1]{%
    \errmessage{(Inkscape) Transparency is used (non-zero) for the text in Inkscape, but the package 'transparent.sty' is not loaded}%
    \renewcommand\transparent[1]{}%
  }%
  \providecommand\rotatebox[2]{#2}%
  \newcommand*\fsize{\dimexpr\f@size pt\relax}%
  \newcommand*\lineheight[1]{\fontsize{\fsize}{#1\fsize}\selectfont}%
  \ifx\svgwidth\undefined%
    \setlength{\unitlength}{861.73228346bp}%
    \ifx\svgscale\undefined%
      \relax%
    \else%
      \setlength{\unitlength}{\unitlength * \real{\svgscale}}%
    \fi%
  \else%
    \setlength{\unitlength}{\svgwidth}%
  \fi%
  \global\let\svgwidth\undefined%
  \global\let\svgscale\undefined%
  \makeatother%
  \begin{picture}(1,0.36184213)%
    \lineheight{1}%
    \setlength\tabcolsep{0pt}%
    \put(0,0){\includegraphics[width=\unitlength,page=1]{architecture_regression_heads.pdf}}%
    \put(0.63910142,0.11647803){\color[rgb]{0,0,0}\makebox(0,0)[t]{\lineheight{1.25}\smash{\begin{tabular}[t]{c}GraphConv\end{tabular}}}}%
    \put(0.63849067,0.08746879){\color[rgb]{0,0,0}\makebox(0,0)[t]{\lineheight{1.25}\smash{\begin{tabular}[t]{c}ReLU\end{tabular}}}}%
    \put(0,0){\includegraphics[width=\unitlength,page=2]{architecture_regression_heads.pdf}}%
    \put(0.68470668,0.13952623){\color[rgb]{0,0,0}\makebox(0,0)[rt]{\lineheight{1.25}\smash{\begin{tabular}[t]{r}$3 \times$\end{tabular}}}}%
    \put(0,0){\includegraphics[width=\unitlength,page=3]{architecture_regression_heads.pdf}}%
    \put(0.71757406,0.25606359){\color[rgb]{0,0,0}\makebox(0,0)[rt]{\lineheight{1.25}\smash{\begin{tabular}[t]{r}GNN\end{tabular}}}}%
    \put(0.63822991,0.22123467){\color[rgb]{0,0,0}\makebox(0,0)[t]{\lineheight{1.25}\smash{\begin{tabular}[t]{c}Edge-aware\\Message\\Passing\end{tabular}}}}%
    \put(0,0){\includegraphics[width=\unitlength,page=4]{architecture_regression_heads.pdf}}%
    \put(0.8002886,0.29576438){\color[rgb]{0,0,0}\makebox(0,0)[t]{\lineheight{1.25}\smash{\begin{tabular}[t]{c}Linear\end{tabular}}}}%
    \put(0.80041323,0.27164132){\color[rgb]{0,0,0}\makebox(0,0)[t]{\lineheight{1.25}\smash{\begin{tabular}[t]{c}BatchNorm1d\end{tabular}}}}%
    \put(0.80047572,0.24881801){\color[rgb]{0,0,0}\makebox(0,0)[t]{\lineheight{1.25}\smash{\begin{tabular}[t]{c}ReLU\end{tabular}}}}%
    \put(0,0){\includegraphics[width=\unitlength,page=5]{architecture_regression_heads.pdf}}%
    \put(0.80057119,0.2276871){\color[rgb]{0,0,0}\makebox(0,0)[t]{\lineheight{1.25}\smash{\begin{tabular}[t]{c}Dropout\end{tabular}}}}%
    \put(0,0){\includegraphics[width=\unitlength,page=6]{architecture_regression_heads.pdf}}%
    \put(0.85409666,0.31145729){\color[rgb]{0,0,0}\makebox(0,0)[rt]{\lineheight{1.25}\smash{\begin{tabular}[t]{r}$3 \times$\end{tabular}}}}%
    \put(0.79988751,0.19180359){\color[rgb]{0,0,0}\makebox(0,0)[t]{\lineheight{1.25}\smash{\begin{tabular}[t]{c}$[|V|, 1]$\end{tabular}}}}%
    \put(0.85948251,0.32917599){\color[rgb]{0,0,0}\makebox(0,0)[rt]{\lineheight{1.25}\smash{\begin{tabular}[t]{r}Face-wise Head\end{tabular}}}}%
    \put(0,0){\includegraphics[width=\unitlength,page=7]{architecture_regression_heads.pdf}}%
    \put(0.85809306,0.1516821){\color[rgb]{0,0,0}\makebox(0,0)[rt]{\lineheight{1.25}\smash{\begin{tabular}[t]{r}Global Head\end{tabular}}}}%
    \put(0,0){\includegraphics[width=\unitlength,page=8]{architecture_regression_heads.pdf}}%
    \put(0.79831284,0.1161101){\color[rgb]{0,0,0}\makebox(0,0)[t]{\lineheight{1.25}\smash{\begin{tabular}[t]{c}Linear\end{tabular}}}}%
    \put(0.79843742,0.09198703){\color[rgb]{0,0,0}\makebox(0,0)[t]{\lineheight{1.25}\smash{\begin{tabular}[t]{c}BatchNorm1d\end{tabular}}}}%
    \put(0.79849991,0.06916372){\color[rgb]{0,0,0}\makebox(0,0)[t]{\lineheight{1.25}\smash{\begin{tabular}[t]{c}ReLU\end{tabular}}}}%
    \put(0,0){\includegraphics[width=\unitlength,page=9]{architecture_regression_heads.pdf}}%
    \put(0.79859538,0.04803281){\color[rgb]{0,0,0}\makebox(0,0)[t]{\lineheight{1.25}\smash{\begin{tabular}[t]{c}Dropout\end{tabular}}}}%
    \put(0,0){\includegraphics[width=\unitlength,page=10]{architecture_regression_heads.pdf}}%
    \put(0.85212095,0.13180301){\color[rgb]{0,0,0}\makebox(0,0)[rt]{\lineheight{1.25}\smash{\begin{tabular}[t]{r}$3 \times$\end{tabular}}}}%
    \put(0.79864959,0.01181158){\color[rgb]{0,0,0}\makebox(0,0)[t]{\lineheight{1.25}\smash{\begin{tabular}[t]{c}$[1]$\end{tabular}}}}%
    \put(0,0){\includegraphics[width=\unitlength,page=11]{architecture_regression_heads.pdf}}%
    \put(0.99873091,0.32987706){\color[rgb]{0,0,0}\makebox(0,0)[rt]{\lineheight{1.25}\smash{\begin{tabular}[t]{r}GfFW Head\end{tabular}}}}%
    \put(0,0){\includegraphics[width=\unitlength,page=12]{architecture_regression_heads.pdf}}%
    \put(0.94001088,0.27249656){\color[rgb]{0,0,0}\makebox(0,0)[t]{\lineheight{1.25}\smash{\begin{tabular}[t]{c}Non-learnable\\Aggregation\\\end{tabular}}}}%
    \put(0.93961093,0.23061937){\color[rgb]{0,0,0}\makebox(0,0)[t]{\lineheight{1.25}\smash{\begin{tabular}[t]{c}\tiny Element-weighted mean\end{tabular}}}}%
    \put(0.94007251,0.19143693){\color[rgb]{0,0,0}\makebox(0,0)[t]{\lineheight{1.25}\smash{\begin{tabular}[t]{c}$[1]$\end{tabular}}}}%
    \put(0.87540397,0.26462339){\color[rgb]{0.40784314,0.40784314,0.40784314}\rotatebox{89.780391}{\makebox(0,0)[lt]{\lineheight{1.25}\smash{\begin{tabular}[t]{l}\small Non-learnable\end{tabular}}}}}%
    \put(0,0){\includegraphics[width=\unitlength,page=13]{architecture_regression_heads.pdf}}%
    \put(0.38606937,0.30988522){\color[rgb]{0,0,0}\makebox(0,0)[t]{\lineheight{1.25}\smash{\begin{tabular}[t]{c}Conv1d\end{tabular}}}}%
    \put(0.38619398,0.28750299){\color[rgb]{0,0,0}\makebox(0,0)[t]{\lineheight{1.25}\smash{\begin{tabular}[t]{c}BatchNorm1d\end{tabular}}}}%
    \put(0.38625632,0.26642031){\color[rgb]{0,0,0}\makebox(0,0)[t]{\lineheight{1.25}\smash{\begin{tabular}[t]{c}LeakyReLU\end{tabular}}}}%
    \put(0,0){\includegraphics[width=\unitlength,page=14]{architecture_regression_heads.pdf}}%
    \put(0.46302771,0.34292773){\color[rgb]{0,0,0}\makebox(0,0)[rt]{\lineheight{1.25}\smash{\begin{tabular}[t]{r}Edge Encoder\end{tabular}}}}%
    \put(0.44041628,0.32494404){\color[rgb]{0,0,0}\makebox(0,0)[rt]{\lineheight{1.25}\smash{\begin{tabular}[t]{r}$3 \times$\end{tabular}}}}%
    \put(0,0){\includegraphics[width=\unitlength,page=15]{architecture_regression_heads.pdf}}%
    \put(0.38669059,0.088651){\color[rgb]{0,0,0}\makebox(0,0)[t]{\lineheight{1.25}\smash{\begin{tabular}[t]{c}Linear\end{tabular}}}}%
    \put(0.38681512,0.06452794){\color[rgb]{0,0,0}\makebox(0,0)[t]{\lineheight{1.25}\smash{\begin{tabular}[t]{c}BatchNorm1d\end{tabular}}}}%
    \put(0.38687766,0.04170463){\color[rgb]{0,0,0}\makebox(0,0)[t]{\lineheight{1.25}\smash{\begin{tabular}[t]{c}ReLU\end{tabular}}}}%
    \put(0,0){\includegraphics[width=\unitlength,page=16]{architecture_regression_heads.pdf}}%
    \put(0.38697308,0.02057372){\color[rgb]{0,0,0}\makebox(0,0)[t]{\lineheight{1.25}\smash{\begin{tabular}[t]{c}Dropout\end{tabular}}}}%
    \put(0,0){\includegraphics[width=\unitlength,page=17]{architecture_regression_heads.pdf}}%
    \put(0.44049915,0.10434392){\color[rgb]{0,0,0}\makebox(0,0)[rt]{\lineheight{1.25}\smash{\begin{tabular}[t]{r}$3 \times$\end{tabular}}}}%
    \put(0,0){\includegraphics[width=\unitlength,page=18]{architecture_regression_heads.pdf}}%
    \put(0.46283401,0.12209739){\color[rgb]{0,0,0}\makebox(0,0)[rt]{\lineheight{1.25}\smash{\begin{tabular}[t]{r}Global Encoder\end{tabular}}}}%
    \put(0.28611053,0.09304433){\color[rgb]{0,0,0}\makebox(0,0)[t]{\lineheight{1.25}\smash{\begin{tabular}[t]{c}\tiny $A$, $B_z$\end{tabular}}}}%
    \put(0.28601963,0.07477406){\color[rgb]{0,0,0}\makebox(0,0)[t]{\lineheight{1.25}\smash{\begin{tabular}[t]{c}\tiny $B_x/B_z$,\end{tabular}}}}%
    \put(0.28616065,0.05687985){\color[rgb]{0,0,0}\makebox(0,0)[t]{\lineheight{1.25}\smash{\begin{tabular}[t]{c}\tiny $B_y/B_z$,\end{tabular}}}}%
    \put(0.28605464,0.0385626){\color[rgb]{0,0,0}\makebox(0,0)[t]{\lineheight{1.25}\smash{\begin{tabular}[t]{c}\tiny $K_{\mathrm{tot}}$, $\bar{k}_{\max}$,\end{tabular}}}}%
    \put(0.2860059,0.02071531){\color[rgb]{0,0,0}\makebox(0,0)[t]{\lineheight{1.25}\smash{\begin{tabular}[t]{c}\tiny $\Pi_{pqr}$\end{tabular}}}}%
    \put(0,0){\includegraphics[width=\unitlength,page=19]{architecture_regression_heads.pdf}}%
    \put(0.386115,0.20126996){\color[rgb]{0,0,0}\makebox(0,0)[t]{\lineheight{1.25}\smash{\begin{tabular}[t]{c}Conv2d\end{tabular}}}}%
    \put(0.3862396,0.17888773){\color[rgb]{0,0,0}\makebox(0,0)[t]{\lineheight{1.25}\smash{\begin{tabular}[t]{c}BatchNorm2d\end{tabular}}}}%
    \put(0.38630194,0.15780505){\color[rgb]{0,0,0}\makebox(0,0)[t]{\lineheight{1.25}\smash{\begin{tabular}[t]{c}LeakyReLU\end{tabular}}}}%
    \put(0,0){\includegraphics[width=\unitlength,page=20]{architecture_regression_heads.pdf}}%
    \put(0.46307333,0.23431247){\color[rgb]{0,0,0}\makebox(0,0)[rt]{\lineheight{1.25}\smash{\begin{tabular}[t]{r}Surface Encoder\end{tabular}}}}%
    \put(0.44066132,0.21639527){\color[rgb]{0,0,0}\makebox(0,0)[rt]{\lineheight{1.25}\smash{\begin{tabular}[t]{r}$3 \times$\end{tabular}}}}%
    \put(0,0){\includegraphics[width=\unitlength,page=21]{architecture_regression_heads.pdf}}%
  \end{picture}%
\endgroup%

%% file: uvnet_loss.pdf_tex
\begingroup%
  \makeatletter%
  \providecommand\color[2][]{%
    \errmessage{(Inkscape) Color is used for the text in Inkscape, but the package 'color.sty' is not loaded}%
    \renewcommand\color[2][]{}%
  }%
  \providecommand\transparent[1]{%
    \errmessage{(Inkscape) Transparency is used (non-zero) for the text in Inkscape, but the package 'transparent.sty' is not loaded}%
    \renewcommand\transparent[1]{}%
  }%
  \providecommand\rotatebox[2]{#2}%
  \newcommand*\fsize{\dimexpr\f@size pt\relax}%
  \newcommand*\lineheight[1]{\fontsize{\fsize}{#1\fsize}\selectfont}%
  \ifx\svgwidth\undefined%
    \setlength{\unitlength}{278.74746704bp}%
    \ifx\svgscale\undefined%
      \relax%
    \else%
      \setlength{\unitlength}{\unitlength * \real{\svgscale}}%
    \fi%
  \else%
    \setlength{\unitlength}{\svgwidth}%
  \fi%
  \global\let\svgwidth\undefined%
  \global\let\svgscale\undefined%
  \makeatother%
  \begin{picture}(1,0.74202635)%
    \lineheight{1}%
    \setlength\tabcolsep{0pt}%
    \put(0,0){\includegraphics[width=\unitlength,page=1]{uvnet_loss.pdf}}%
    \put(0.14680991,0.07141769){\makebox(0,0)[t]{\lineheight{1.25}\smash{\begin{tabular}[t]{c}$0$\end{tabular}}}}%
    \put(0,0){\includegraphics[width=\unitlength,page=2]{uvnet_loss.pdf}}%
    \put(0.27767165,0.07141769){\makebox(0,0)[t]{\lineheight{1.25}\smash{\begin{tabular}[t]{c}$50$\end{tabular}}}}%
    \put(0,0){\includegraphics[width=\unitlength,page=3]{uvnet_loss.pdf}}%
    \put(0.40853339,0.07141769){\makebox(0,0)[t]{\lineheight{1.25}\smash{\begin{tabular}[t]{c}$100$\end{tabular}}}}%
    \put(0,0){\includegraphics[width=\unitlength,page=4]{uvnet_loss.pdf}}%
    \put(0.53939513,0.07141769){\makebox(0,0)[t]{\lineheight{1.25}\smash{\begin{tabular}[t]{c}$150$\end{tabular}}}}%
    \put(0,0){\includegraphics[width=\unitlength,page=5]{uvnet_loss.pdf}}%
    \put(0.67025684,0.07141769){\makebox(0,0)[t]{\lineheight{1.25}\smash{\begin{tabular}[t]{c}$200$\end{tabular}}}}%
    \put(0,0){\includegraphics[width=\unitlength,page=6]{uvnet_loss.pdf}}%
    \put(0.80111856,0.07141769){\makebox(0,0)[t]{\lineheight{1.25}\smash{\begin{tabular}[t]{c}$250$\end{tabular}}}}%
    \put(0,0){\includegraphics[width=\unitlength,page=7]{uvnet_loss.pdf}}%
    \put(0.93198027,0.07141769){\makebox(0,0)[t]{\lineheight{1.25}\smash{\begin{tabular}[t]{c}$300$\end{tabular}}}}%
    \put(0.55771575,0.03153389){\makebox(0,0)[t]{\lineheight{1.25}\smash{\begin{tabular}[t]{c}Epoch\end{tabular}}}}%
    \put(0,0){\includegraphics[width=\unitlength,page=8]{uvnet_loss.pdf}}%
    \put(0.04490175,0.29095809){\makebox(0,0)[lt]{\lineheight{1.25}\smash{\begin{tabular}[t]{l}$10^{-1}$\end{tabular}}}}%
    \put(0,0){\includegraphics[width=\unitlength,page=9]{uvnet_loss.pdf}}%
    \put(0.06057903,0.54642454){\makebox(0,0)[lt]{\lineheight{1.25}\smash{\begin{tabular}[t]{l}$10^0$\end{tabular}}}}%
    \put(0,0){\includegraphics[width=\unitlength,page=10]{uvnet_loss.pdf}}%
    \put(0.03022897,0.41535074){\rotatebox{90}{\makebox(0,0)[t]{\lineheight{1.25}\smash{\begin{tabular}[t]{c}Mean squared error\end{tabular}}}}}%
    \put(0,0){\includegraphics[width=\unitlength,page=11]{uvnet_loss.pdf}}%
    \put(0.62810268,0.67562048){\makebox(0,0)[lt]{\lineheight{1.25}\smash{\begin{tabular}[t]{l}Global train\end{tabular}}}}%
    \put(0,0){\includegraphics[width=\unitlength,page=12]{uvnet_loss.pdf}}%
    \put(0.62810268,0.6400983){\makebox(0,0)[lt]{\lineheight{1.25}\smash{\begin{tabular}[t]{l}Global validation\end{tabular}}}}%
    \put(0,0){\includegraphics[width=\unitlength,page=13]{uvnet_loss.pdf}}%
    \put(0.62810268,0.60457611){\makebox(0,0)[lt]{\lineheight{1.25}\smash{\begin{tabular}[t]{l}Face-wise train\end{tabular}}}}%
    \put(0,0){\includegraphics[width=\unitlength,page=14]{uvnet_loss.pdf}}%
    \put(0.62810268,0.56905393){\makebox(0,0)[lt]{\lineheight{1.25}\smash{\begin{tabular}[t]{l}Face-wise validation\end{tabular}}}}%
  \end{picture}%
\endgroup%

%% file: drawability_gnn_loss.pdf_tex
\begingroup%
  \makeatletter%
  \providecommand\color[2][]{%
    \errmessage{(Inkscape) Color is used for the text in Inkscape, but the package 'color.sty' is not loaded}%
    \renewcommand\color[2][]{}%
  }%
  \providecommand\transparent[1]{%
    \errmessage{(Inkscape) Transparency is used (non-zero) for the text in Inkscape, but the package 'transparent.sty' is not loaded}%
    \renewcommand\transparent[1]{}%
  }%
  \providecommand\rotatebox[2]{#2}%
  \newcommand*\fsize{\dimexpr\f@size pt\relax}%
  \newcommand*\lineheight[1]{\fontsize{\fsize}{#1\fsize}\selectfont}%
  \ifx\svgwidth\undefined%
    \setlength{\unitlength}{278.49591064bp}%
    \ifx\svgscale\undefined%
      \relax%
    \else%
      \setlength{\unitlength}{\unitlength * \real{\svgscale}}%
    \fi%
  \else%
    \setlength{\unitlength}{\svgwidth}%
  \fi%
  \global\let\svgwidth\undefined%
  \global\let\svgscale\undefined%
  \makeatother%
  \begin{picture}(1,0.7426966)%
    \lineheight{1}%
    \setlength\tabcolsep{0pt}%
    \put(0,0){\includegraphics[width=\unitlength,page=1]{drawability_gnn_loss.pdf}}%
    \put(0.14725993,0.0714822){\makebox(0,0)[t]{\lineheight{1.25}\smash{\begin{tabular}[t]{c}$0$\end{tabular}}}}%
    \put(0,0){\includegraphics[width=\unitlength,page=2]{drawability_gnn_loss.pdf}}%
    \put(0.26192696,0.0714822){\makebox(0,0)[t]{\lineheight{1.25}\smash{\begin{tabular}[t]{c}$50$\end{tabular}}}}%
    \put(0,0){\includegraphics[width=\unitlength,page=3]{drawability_gnn_loss.pdf}}%
    \put(0.37659398,0.0714822){\makebox(0,0)[t]{\lineheight{1.25}\smash{\begin{tabular}[t]{c}$100$\end{tabular}}}}%
    \put(0,0){\includegraphics[width=\unitlength,page=4]{drawability_gnn_loss.pdf}}%
    \put(0.491261,0.0714822){\makebox(0,0)[t]{\lineheight{1.25}\smash{\begin{tabular}[t]{c}$150$\end{tabular}}}}%
    \put(0,0){\includegraphics[width=\unitlength,page=5]{drawability_gnn_loss.pdf}}%
    \put(0.60592801,0.0714822){\makebox(0,0)[t]{\lineheight{1.25}\smash{\begin{tabular}[t]{c}$200$\end{tabular}}}}%
    \put(0,0){\includegraphics[width=\unitlength,page=6]{drawability_gnn_loss.pdf}}%
    \put(0.72059509,0.0714822){\makebox(0,0)[t]{\lineheight{1.25}\smash{\begin{tabular}[t]{c}$250$\end{tabular}}}}%
    \put(0,0){\includegraphics[width=\unitlength,page=7]{drawability_gnn_loss.pdf}}%
    \put(0.83526211,0.0714822){\makebox(0,0)[t]{\lineheight{1.25}\smash{\begin{tabular}[t]{c}$300$\end{tabular}}}}%
    \put(0,0){\includegraphics[width=\unitlength,page=8]{drawability_gnn_loss.pdf}}%
    \put(0.94992907,0.0714822){\makebox(0,0)[t]{\lineheight{1.25}\smash{\begin{tabular}[t]{c}$350$\end{tabular}}}}%
    \put(0.55776788,0.03156238){\makebox(0,0)[t]{\lineheight{1.25}\smash{\begin{tabular}[t]{c}Epoch\end{tabular}}}}%
    \put(0,0){\includegraphics[width=\unitlength,page=9]{drawability_gnn_loss.pdf}}%
    \put(0.05571446,0.29499561){\makebox(0,0)[lt]{\lineheight{1.25}\smash{\begin{tabular}[t]{l}$10^{-1}$\end{tabular}}}}%
    \put(0.06601982,0.59464377){\makebox(0,0)[lt]{\lineheight{1.25}\smash{\begin{tabular}[t]{l}$10^0$\end{tabular}}}}%
    \put(0,0){\includegraphics[width=\unitlength,page=10]{drawability_gnn_loss.pdf}}%
    \put(0.0464145,0.41572592){\rotatebox{90}{\makebox(0,0)[t]{\lineheight{1.25}\smash{\begin{tabular}[t]{c}Mean squared error\end{tabular}}}}}%
    \put(0,0){\includegraphics[width=\unitlength,page=11]{drawability_gnn_loss.pdf}}%
    \put(0.63321606,0.67623075){\makebox(0,0)[lt]{\lineheight{1.25}\smash{\begin{tabular}[t]{l}Global train\end{tabular}}}}%
    \put(0,0){\includegraphics[width=\unitlength,page=12]{drawability_gnn_loss.pdf}}%
    \put(0.63321606,0.64067648){\makebox(0,0)[lt]{\lineheight{1.25}\smash{\begin{tabular}[t]{l}Global validation\end{tabular}}}}%
    \put(0,0){\includegraphics[width=\unitlength,page=13]{drawability_gnn_loss.pdf}}%
    \put(0.63321606,0.6051222){\makebox(0,0)[lt]{\lineheight{1.25}\smash{\begin{tabular}[t]{l}Face-wise train\end{tabular}}}}%
    \put(0,0){\includegraphics[width=\unitlength,page=14]{drawability_gnn_loss.pdf}}%
    \put(0.63321606,0.56956794){\makebox(0,0)[lt]{\lineheight{1.25}\smash{\begin{tabular}[t]{l}Face-wise validation\end{tabular}}}}%
    \put(0,0){\includegraphics[width=\unitlength,page=15]{drawability_gnn_loss.pdf}}%
  \end{picture}%
\endgroup%